\documentclass[11pt,a4paper]{article}
\usepackage[T1]{fontenc}
\usepackage{lmodern,amsmath,amssymb,amsthm,mathtools,bm,microtype}
\usepackage{mathrsfs}
\usepackage[margin=28mm]{geometry}
\usepackage{tikz,float,needspace}
\usetikzlibrary{arrows.meta}
\usepackage{pgfplots}
\pgfplotsset{compat=1.18}
\usepackage[colorlinks=true,linkcolor=blue!42!black,citecolor=blue!42!black,urlcolor=blue!42!black]{hyperref}
\hypersetup{bookmarksnumbered=true,bookmarksdepth=3,pdftitle={The Tail Wags the Graviton: Breakup, Exchange, and Einstein Amplitudes in Matrix Theory},pdfauthor={Mai Qi}}
\numberwithin{equation}{section}
\newtheorem{prop}{Proposition}[section]
\newtheorem{thm}[prop]{Theorem}
\newtheorem{lem}[prop]{Lemma}
\newtheorem{cor}[prop]{Corollary}
\newcommand{\R}{\mathbb R}
\newcommand{\Tr}{\operatorname{Tr}}
\newcommand{\dd}{\mathrm d}
\newcommand{\ii}{\mathrm i}

\newcommand{\spin}{\operatorname{Spin}}

\newcommand{\one}{\mathbf{1}}
\newcommand{\arref}[1]{\href{https://arxiv.org/abs/#1}{arXiv:#1}}
\title{\bfseries The Tail Wags the Graviton: Breakup, Exchange, and Einstein Amplitudes in Matrix Theory}
\author{Mai Qi\\[4pt]
\small University of Cambridge, Cambridge, United Kingdom\\[-1pt]
\small University of California, Santa Barbara, California, USA\\[-1pt]
\small\href{mailto:maiqi@ucsb.edu}{\nolinkurl{maiqi@ucsb.edu}}}
\date{}
\begin{document}
\maketitle

\begin{abstract}
A graviton carrying two units of longitudinal momentum in Matrix theory is the zero-energy bound state of two D0-branes, with a quadrupole tail fixed by the three-graviton coupling. Although the branes are rarely far apart, a density impulse reveals the tail at low energy, where radial repulsion suppresses the compact response. In a smooth tide the compact deformation subsides at switch-off, so the tail determines the outgoing wave of the released pair to leading order in Hilbert norm. Suitably spaced pulses can dissociate the graviton with probability arbitrarily close to one under any positive bound on peak curvature. When another graviton supplies the recoil, it can scatter from either constituent. In scattering of three free gravitons, selecting nearly comoving pairs in transverse quadrupole states at both ends isolates the finite-deflection elastic amplitude between the two-unit graviton and a one-unit graviton, including constituent exchange. For an incident bound pair, high angular momentum suppresses further close encounters on selected packets of three outgoing gravitons at finite angles. Their leading low-energy amplitude reproduces the eleven-dimensional five-graviton Einstein tree with its absolute normalization. A relative phase invisible in the incident momentum and spin distributions can switch the leading signal between two coherent outgoing modes.
\end{abstract}
\clearpage
\tableofcontents
\clearpage

\section{Introduction}\label{sec:intro}

A graviton carrying two units of longitudinal momentum in eleven-dimensional supergravity appears in the Banks--Fischler--Shenker--Susskind (BFSS) matrix model~\cite{BFSS} as two D0-branes bound at threshold. In isolation this dimer has no real phase space to decay, but an applied field or a collision can supply the recoil that lets the constituents escape. The threshold wavefunction has a quadrupole tail that falls as the inverse ninth power of the brane separation, so even a long-wavelength probe can resolve the branes when they lie a wavelength apart. As the wavelength grows, however, the probability of finding them there tends to zero. For a state bound below threshold such separations would ordinarily be exponentially rare, whereas for this graviton their probability falls only as a power of the wavelength. Predicting breakup from this tail therefore requires control of the much more probable configurations at small separation.

The normalization of the tail can be found without solving the bound-state equation in the interior. Herderschee and Maldacena obtained the protected three-graviton vertex from a supersymmetric index~\cite{HM}, and Michel, Scheinpflug and Yin related the vertex on its complex mass shell to the tail of the normalized bound state~\cite{MSY}. Sanjurjo and Zikopoulos compared this normalization with a low-energy phase-shift determination under a short-range assumption~\cite[Sec.~III]{SZ}. Calculations of protected single-minus amplitudes on a plane wave~\cite{GLMS} and of graviton emission from two colliding D0-branes~\cite{DM} provide points of comparison for real breakup, in which both escaping constituents carry positive shares of one incoming graviton's longitudinal momentum. We show when the tail determines their outgoing wave in a prescribed field and how a collision that releases them can reproduce the five-graviton Einstein amplitude at real momenta.

The simplest probe is an impulse that transfers transverse momentum \(q\) through the longitudinal momentum density~\cite{VRcurr}. At Jacobi separation \(x\) the branes lie at \(\pm x/\sqrt{2}\) relative to their center. A transfer to one brane thus gives the relative wave a phase opposite to that from a transfer to the other, and the two phases can differ by order one at distances of order \(1/|q|\). For transfers and final relative momenta of order \(k\), the tail contributes at order \(k^{9/2}\) to the amplitude on a normalized packet, while the disturbance in a fixed ball can have norm of order \(k^2\). As the branes separate, their connecting modes become costly to excite. Even with these modes in their narrowing ground state, the radial motion encounters a repulsive inverse-square barrier. Low-energy continuum states consequently have too little weight at small separations for the compact disturbance to contribute at the \(k^{9/2}\) scale. The leading breakup wave thus probes the quadrupole tail at separations of order a wavelength and retains the relative phase of the two possible transfers. In momentum space the two transfers shift the final relative momentum \(p\) by \(\pm q/\sqrt{2}\). Subtracting the coupling of the intact dimer leaves the quadrupoles at the two shifted momenta minus twice the unshifted quadrupole. At single-constituent recoil the shifted momenta are perpendicular, and this combination has a direction-independent spin sum.

Over the duration \(k^{-2}\) of a smooth pulse, branes a distance \(k^{-1}\) apart have time to move appreciably even in a weak field. A curvature of order \(k^4\) then gives a tidal energy comparable to their relative kinetic energy. The compact pair can undergo a larger deformation during the pulse, but for smooth trace-free curvature its contribution at switch-off falls below the leading breakup amplitude. Propagating the tail in the applied field then gives the entire leading outgoing wave in Hilbert norm. A second pulse, however, acts on the daughters already released as well as on the surviving dimer. We choose pulses that restore the positions and momenta in two driven directions at switch-off, leaving the daughters free to escape in the other seven. With suitable waiting times a finite train dissociates the graviton with probability arbitrarily close to one under any prescribed positive bound on peak curvature.

When another graviton supplies the recoil, it can meet a constituent after the split. It may even bind to one of the daughters, leaving the other to escape. A detector then sees a dimer and a single graviton in the exit, the same particles as in elastic scattering without exchange.\footnote{The bound-fragment channels at finite rank are constructed for BFSS in Ref.~\cite{QiPieces} and for the related models with four or eight supercharges in Ref.~\cite{QiSame}.}

We can measure this elastic amplitude in an experiment that begins and ends with three free gravitons. If two outgoing gravitons have nearly equal velocities, their relative motion resolves the dimer tail long after the third has escaped. A quadrupole transverse to the third graviton's motion overlaps the tail and vanishes along the directions in which that graviton could meet either member of the pair. With the same selection in the entrance, we take the relative momentum within each pair to zero while keeping the collision momentum fixed. After dividing out the two known tail factors, the connected six-graviton amplitude gives the elastic amplitude at finite deflection, including repeated scattering.

After taking these pair limits, we can lower the collision energy to determine how direct scattering and constituent exchange contribute to the same deflection. A spin trace weighted by fermion parity isolates exchange because it requires sixteen relative Majorana fermions and the direct interaction contains at most eight. A transition between opposite extreme graviton spin weights detects both contributions, supplying the angular information that the parity trace misses.

For breakup at finite angles we start with the bound pair and a one-unit graviton and detect three outgoing gravitons with comparable relative momenta. Since any two can scatter again, we prepare the incident wave with large orbital angular momentum in three mutually orthogonal planes. The nine transverse dimensions let us choose each plane perpendicular to the central momentum of a different outgoing graviton. Rotating that graviton's momentum in the chosen plane while holding the relative momentum of the other two fixed preserves the distance to the center of the spherical receiver. Its response to a rotation of all three momenta in that plane therefore comes entirely from the relative motion of the pair. Because the spins can absorb only a bounded amount of angular momentum, conservation forces every measured pair into a high partial wave and suppresses further close encounters. On the way in, the dimer can be as large as its distance from the projectile, but even at these separations its bound-state equation controls the commutator of internal matrices that enters the leading correction to treating it as one block.

Let \(f_k\) and \(g_k\) be normalized incident and outgoing packets of the selected shapes, with their momenta scaled by \(k\) at fixed outgoing angles and energy shares. We choose the packet openings to exclude a real intermediate split and an unchanged projectile. For these packets the breakup component \(S_{111,21}\) of the BFSS scattering operator satisfies
\begin{equation}
 \langle g_k,S_{111,21}f_k\rangle
   = k^{27/2}\mathcal A_{\rm E}(g,f)+o(k^{27/2}),\qquad k\downarrow0 .
 \label{eq:intro-breakup}
\end{equation}
Here \(\mathcal A_{\rm E}(g,f)\) is the eleven-dimensional five-graviton Einstein tree on the same packet profiles \(f,g\), including its absolute normalization (Theorem~\ref{th:finite-angle}). The contact term and each single pole have bounded angular degree in at least one pair and hence zero overlap with the selected modes. What survives is the double-pole amplitude for splitting the dimer and scattering a constituent from the projectile. On these packets the rank-three matrix Hamiltonian thus reproduces the Einstein prediction for the leading amplitude of a real collision that redistributes longitudinal momentum from \((2,1)\) to \((1,1,1)\). Two suitably oriented outgoing modes sample different angular dependences of this amplitude. We can therefore choose incident waves on disjoint momentum caps whose amplitudes add in one mode and cancel in the other. Reversing their relative sign interchanges the two leading signals while leaving the incident momentum and spin distributions unchanged.

After fixing the dimer normalization in Section~\ref{sec:particle}, we follow the emitted pair through an impulse or a smooth tide in Section~\ref{sec:applied}. Section~\ref{sec:pairs} extracts elastic scattering from nearly comoving pairs, and Section~\ref{sec:projectile} treats breakup into three resolved gravitons, including the distinction between a coherent mode measurement and an inclusive count. Section~\ref{sec:discussion} considers what the measured amplitudes determine and how the comparison might extend to higher rank. The appendices give the threshold, propagation and collision estimates used in these experiments.

\section{The threshold graviton}\label{sec:particle}

We work on the gauge-invariant Hilbert space with the free transverse center of mass removed, in units where \(\hbar=1\) and a single D0-brane (a singleton) has unit mass. In a trace-orthonormal Hermitian basis \(T_a\) with \([T_a,T_b]=\ii f_{abc}T_c\), the internal Hamiltonian and real fermions obey
\[
 H_N=-\tfrac12\Delta+
 \tfrac14\sum_{i,j}\Tr([X_i,X_j]^\dagger[X_i,X_j])
 +\tfrac{\ii}{2}f_{abc}X_i^a\theta^b\gamma_i\theta^c,\qquad
 \{\theta^a_\alpha,\theta^b_\beta\}=\delta^{ab}\delta_{\alpha\beta},
\]
where the \(\gamma_i\) are real symmetric generators of the nine-dimensional Clifford algebra. The sixteen supercharges obey \(\{Q_\alpha,Q_\beta\}=2\delta_{\alpha\beta}H_N\) on physical states, so each of them annihilates any state of zero energy. At rank two the normalized internal state of zero energy, \(b_2\), is unique up to phase~\cite[Thm.~1.1]{Zero}, so rotations preserve the line it spans. Since \(\spin(9)\) has no nontrivial one-dimensional representations, the internal state is a singlet and the free center-of-mass fermions carry the external supergraviton polarizations.

At rank two we take \(T_a=\sigma_a/\sqrt2\), so the positions of the separated D0-branes relative to their center of mass are \(\pm x/\sqrt2\) and their relative Hamiltonian at infinity is \(h=-\Delta_x/2\) in the Jacobi coordinate \(x\). Exchanging the branes reverses \(x\), so the spatial wave is even for any exchange-symmetric relative spin state. We normalize these waves on the full cover \(\mathbb R^9\) with measure \(\dd^9x\), including the identical-particle symmetry factor when we identify them with physical states. The corresponding momentum measure is \(\dd^9p/(2\pi)^9\) for the Fourier transform \(\widetilde f(p)=\int e^{-\ii p\cdot x}f(x)\dd^9x\).

In the open channel the off-diagonal modes connecting the separating D0-branes occupy their ground state. Projecting \(b_2\) onto this ground state leaves a traceless symmetric fermion tensor with leading wave \(A_{11}a(x)\), where
\begin{equation}
 a_{ij}(x)=|x|^{-9}Q_{ij}(\hat x),\qquad Q_{ij}(n)=n_i n_j-\delta_{ij}/9 .
 \label{eq:tail}
\end{equation}
The relative spin belongs to the \(\mathbf{44}\) of \(\spin(9)\) and couples to the orbital quadrupole in \eqref{eq:tail} to form a singlet~\cite{FGHHY}. To match this tail to the two-D0 pole, we extend \(a\) as the traceless Hessian of \(|x|^{-7}/63\). Since \(-\Delta|x|^{-7}=7|S^8|\delta_0\), the Fourier transform of this Hessian is \(-|S^8|Q(\hat p)/9\). Amputation of the bound-state propagator multiplies this tensor by \(-p^2/2\), turning its angular dependence into a quadratic polynomial. Subtracting the tail outside a fixed ball leaves an integrable remainder, whose Fourier transform is continuous at zero. Restoring the Hessian extension adds a smooth correction there. Both values at zero vanish, since a rotation-invariant traceless symmetric tensor must be zero (Appendix~\ref{app:tail}). The quadratic coefficient thus comes entirely from the tail and is fixed by factorization at the two-D0 pole~\cite[Sec.~IV.2, Eqs.~(27)--(30)]{MSY}. Choosing the corresponding dimer phase gives
\begin{equation}
 g_3=2^{3/4}\pi^2,\qquad A_{11}=\frac{18g_3}{|S^8|}
 =\frac{945}{2^{13/4}\pi^2},\qquad |S^8|=\frac{32\pi^4}{105}.
 \label{eq:fixedtail}
\end{equation}
Since an isolated threshold dimer has no real decay phase space, the coupling \(g_3\) is read from the normalized protected vertex on its complex mass shell~\cite[Sec.~3.4]{HM}.

At large matrix radius \(\rho=(\sum_i\Tr(X_i^2))^{1/2}\), let \(J\) insert the normalized transverse oscillator vacuum with its physical density. We compare the tail embedded by \(J\) with the matrix bound state, and \(J\) itself with the outgoing two-singleton wave operator \(\Omega=\Omega^+_{11}\). For the dilations \(D_k f(x)=k^{9/2}f(kx)\) and any smooth radial cutoff \(\chi\) supported in a compact annulus away from zero, the comparison as \(k\downarrow0\) gives
\begin{align}
 \|k^{-9/2}\chi(k\rho)b_2-A_{11}JD_k(\chi a)\|&\longrightarrow0,\qquad
 \|\one_{R<\rho<2R}b_2\|\le C R^{-9/2}\quad(R\ge1),\label{eq:T}\\
 \|(\Omega-J)D_k f\|&\longrightarrow0 \qquad (f\in L^2_{\rm rel}).
 \label{eq:C}
\end{align}
Equation~\eqref{eq:T} controls the entire matrix state on the shell, including normal excitations, while Eq.~\eqref{eq:C} identifies a slowly moving pair there with the particles eventually measured at infinity. Both comparisons depend on how the normalized angular wave narrows around the commuting directions. For fixed orbital degree \(l\), compressing the Hamiltonian to the corrected angular ground space gives the radial operator in the measure \(\dd\rho\),
\[
 -\frac12\partial_\rho^2+
 \frac{6+l(l+7)/2}{\rho^2}+O(\rho^{-7/2}).
\]
Supersymmetry cancels the leading oscillator energy, but the angular energy still contributes \(-3/\rho^2\) in addition to the orbital term. Differentiating the narrowing wave in the radial kinetic energy costs \(+9/\rho^2\), leaving a repulsive \(6/\rho^2\) even at zero orbital degree. In the singlet, where \(l=2\), the resulting potential is \(15/\rho^2\) to leading order. Its decaying zero-energy solution \(\rho^{-5}\) gives the \(|x|^{-9}\) tail in nine-dimensional measure, leaving just the coefficient to be fixed by the pole. The continuum estimates also require control where the two branes are close. Appendix~\ref{app:tail} extends the bound through this compact region using the gap above the normal ground space and local compactness after projecting out the bound state.

\section{Breakup in an applied field}\label{sec:applied}

A probe with characteristic momentum \(k\) can resolve the two constituents at separations of order \(k^{-1}\). With the outgoing pair normalization of Section~\ref{sec:particle} we can compare a density impulse, which samples their positions at one instant, with a smooth tide of duration \(k^{-2}\), during which the constituents move appreciably.

\subsection{The continuum wave after a density impulse}\label{sec:density}

A Fourier component of the longitudinal momentum density can transfer the same transverse momentum \(q\) to either D0-brane. At large separation the relative phases of the two alternatives depend on the brane positions, so their interference can reveal the wavefunction of the escaping pair. For this to work, the compact part of the dimer must make a smaller contribution in the measured energy band.

Let \(X^i\) be the traceless rank-two matrices in the rest frame of the dimer. The moments of \(T^{++}\) are the symmetrized traces of the corresponding matrix coordinates divided by the light-front compactification radius~\cite[Sec.~3.1]{VRcurr}. Contracting every index with \(q\) reduces these traces to powers of one matrix, giving the dimensionless insertion
\begin{equation}
 M(q)=\Tr_2 e^{\ii q\cdot X}-2 .
 \label{eq:density-source}
\end{equation}
Subtracting the constant leaves every matrix element from the normalized dimer \(b_2\) to the continuum unchanged. In linear response the temporal Fourier component of a weak source at the absorbed energy multiplies each transition amplitude, so we quote the spectral weights per unit squared source impulse.

Write \(q=kd\) and let \(kp\) be the final relative momentum in unit Jacobi coordinates. Since the constituent positions relative to their center are \(\pm x/\sqrt2\), a transfer to either brane shifts the relative momentum by \(+kd_*\) or \(-kd_*\), with \(d_*=d/\sqrt2\). We use the full-cover Fourier measure \(\dd\mu(p)=\dd^9p/(2\pi)^9\) for the symmetric relative wave and the outgoing wave operator \(\Omega\) of Section~\ref{sec:particle}.

\Needspace{14\baselineskip}
\begin{thm}[Density response on a momentum band]\label{th:density}
Fix \(d\ne0\) and a compact annulus \(0<p_-\le |p|\le p_+<\infty\) in scaled relative momentum. As \(k\downarrow0\), the continuum coefficient on this annulus satisfies
\begin{align}
 \big[\Omega^\dagger M(kd)b_2\big]^{\wedge}(kp)
 &\longrightarrow {\cal F}_d(p)
 \quad\text{in }L^2(\dd\mu),\nonumber\\
 {\cal F}_d(p)&=-2g_3\big[
 Q(\widehat{p+d_*})+Q(\widehat{p-d_*})-2Q(\hat p)\big],
 \qquad Q_{ij}(n)=n_i n_j-\delta_{ij}/9 .
 \label{eq:density-wave}
\end{align}
For a fixed normalized profile \(f\) supported in the annulus, the corresponding rescaled packet has amplitude
\(k^{9/2}\langle f,{\cal F}_d\rangle+o(k^{9/2})\).
For an orthogonal projection \(P\) onto any spin and momentum acceptance in the annulus, the spectral weight is \(k^9\|P{\cal F}_d\|^2+o(k^9)\).
\end{thm}

The subtraction in \eqref{eq:density-source} removes the coupling of the intact particle and makes the scaled source locally integrable near \(kx=0\). Even after subtraction the disturbance on a fixed inner ball can have norm of order \(k^2\). The repulsive inverse-square potential of Section~\ref{sec:particle} limits the weight of low-energy continuum states there. Projecting onto their energy band gives the quadratic term a further factor \(O(k^{2+\sigma})\) for \(1/2<\sigma<1\), so the compact contribution is \(O(k^{4+\sigma})=o(k^{9/2})\). Appendix~\ref{app:density} gives the weighted estimate and extends the comparison to a growing inner ball. At the remaining separations of order \(k^{-1}\), the embedded free pair agrees in norm with the outgoing channel, so we can Fourier transform the calibrated tail multiplied by \(2[\cos(d_*\cdot kx)-1]\). The result is the three-term difference in \eqref{eq:density-wave} for every daughter polarization on the annulus. The isolated points where a shifted momentum vanishes have zero measure.

\subsection{The spectrum at constituent recoil}

\begin{figure}[tbp]
\centering
\begin{minipage}[c]{.39\linewidth}
\centering
\begin{tikzpicture}[scale=1.35,>=Latex,font=\small]
\coordinate (o) at (0,0);
\coordinate (p) at (1.25,0);
\coordinate (u) at (1.875,1.08253);
\coordinate (v) at (.625,-1.08253);
\draw[gray!65,dashed] (v)--(u);
\draw[->,thick] (o)--(p) node[right] {\(p\)};
\draw[->,very thick,blue!55!black] (o)--(u) node[above] {\(p+d_*\)};
\draw[->,very thick,orange!65!black] (o)--(v) node[below] {\(p-d_*\)};
\draw[gray] (.156,.090)--(.246,-.066)--(.090,-.156);
\fill (o) circle (1pt);
\end{tikzpicture}
\end{minipage}\hfill
\begin{minipage}[c]{.59\linewidth}
\centering
\begin{tikzpicture}
\begin{axis}[width=\linewidth,height=4.75cm,xmin=-1,xmax=1,ymin=0,ymax=1.9,
  xlabel={\(\hat p\cdot\hat d\)},ylabel={\(\|{\cal F}_d\|^2/(8|g_3|^2)\)},
  xtick={-1,0,1},ytick={0,1},tick label style={font=\small},
  label style={font=\small},axis lines=left,
  legend style={at={(.5,1.02)},anchor=south,draw=none,font=\scriptsize},
  legend columns=3,domain=-1:1,samples=81,no markers]
\addplot[thick,blue!55!black,dashed] {4*(1-x^2)/((1+0.75^2)^2-4*0.75^2*x^2)};
\addlegendentry{\(r=3/4\)}
\addplot[very thick,black] {1};
\addlegendentry{\(r=1\)}
\addplot[thick,orange!65!black,dashdotted] {4*(1-x^2)/((1+1.25^2)^2-4*1.25^2*x^2)};
\addlegendentry{\(r=5/4\)}
\end{axis}
\end{tikzpicture}
\end{minipage}
\caption{The density response on three relative momentum shells, \(r=|p|/|d_*|\). At single-constituent recoil the shifted momenta are perpendicular (left), and the spin-summed angular response is constant (right). At the two isolated collinear points of the matched shell the formula is understood through angular bins.}\label{fig:recoil}
\end{figure}
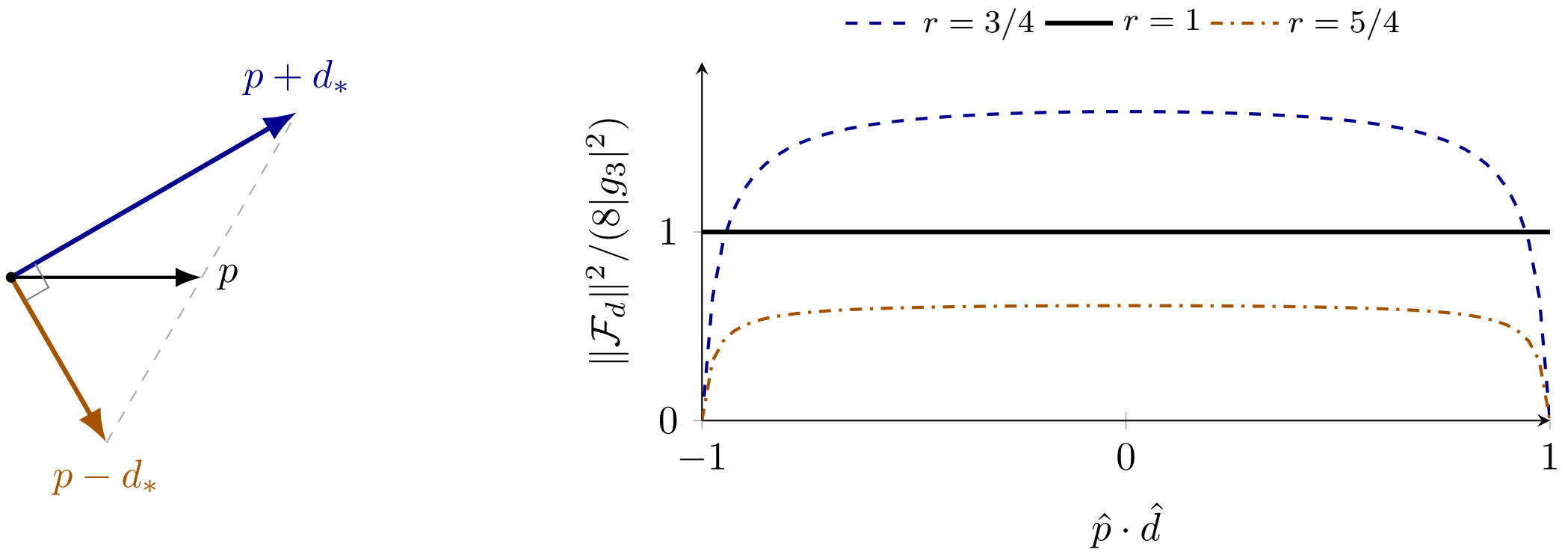

At \(|p|=|d_*|\) the vectors \(p+d_*\) and \(p-d_*\) are orthogonal. For a noncollinear pair their rank-one projectors therefore sum to the identity on the plane of \(p\) and \(d_*\). Subtracting twice the projector onto \(p\) gives eigenvalues \(1,-1\) on that plane, so the spin sum of \eqref{eq:density-wave} equals \(8|g_3|^2\) independently of direction. More generally, writing \(A=|d_*|\), \(P_0=|p|\) and \(c=\hat p\cdot\hat d\), contraction of the three projectors gives
\begin{equation}
 \|{\cal F}_d(p)\|^2=
 32|g_3|^2\frac{A^4(1-c^2)}
 {(P_0^2+A^2)^2-4P_0^2 A^2c^2}.
 \label{eq:density-norm}
\end{equation}
The cancellation of the trace terms in \eqref{eq:density-wave} reduces the calculation to \(\operatorname{tr}(P_vP_w)=(\hat v\cdot\hat w)^2\). The leading density response on each such band lies in the symmetric traceless \(\mathbf{44}\). Figure~\ref{fig:recoil} compares the constant spin sum at matched recoil with its angular dependence on either side.

Including the center-of-mass recoil, the energy absorbed by a dimer initially at rest is \(\omega=|q|^2/4+k^2|p|^2/2\). At \(|p|=|d_*|\) this is \(|q|^2/2\), the recoil energy of one free constituent of unit mass. Let \(S(Q_0,\omega)\dd\omega\) be the continuum spectral measure of \eqref{eq:density-source}, with \(Q_0=|q|\) and a unit energy delta function. A detector with fractional energy resolution \(\eta\) averages this measure over a bin. Taking the transfer small before narrowing the bin gives a mean per unit energy of order \(Q_0^7\) with coefficient \(1/(840\pi)\),
\begin{equation}
 \lim_{\eta\downarrow0}\lim_{Q_0\downarrow0}
 \frac{1}{2\eta Q_0^9}
 \int_{(1/2-\eta)Q_0^2}^{(1/2+\eta)Q_0^2}
          S(Q_0,\omega)\,\dd\omega
 =\frac{1}{840\pi}.
 \label{eq:density-recoil}
\end{equation}
With \(k=Q_0\) and \(|d|=1\), the dimensionless energy \(w=\omega/Q_0^2=1/4+P_0^2/2\) has radial measure \(P_0^7\dd w\). For fixed \(0<\eta<1/4\) the measured shell lies in a compact annulus, where the norm limit gives its complete spectral weight. The angular integrand is bounded by \eqref{eq:density-wave} even near the two collinear directions. Shrinking the energy window afterwards therefore gives
\(
 8|g_3|^2 |S^8|\,2^{-7/2}/(2\pi)^9=1/(840\pi).
\)

A detector of finite energy resolution measures the shape as well as the height of the response. Denote the limiting density of \(Q_0^{-9}S(Q_0,\omega)\dd\omega\) in \(w>1/4\) by \({\cal S}(w)\). With \(r=\sqrt{4w-1}\), the outgoing momentum in units of its value at constituent recoil, angular integration of \eqref{eq:density-norm} gives
\begin{equation}
 \frac{{\cal S}(w)}{{\cal S}(1/2)}
 =\frac{35r^5}{32}\int_{-1}^1
 \frac{(1-c^2)^4}{1-c^2+(r-r^{-1})^2/4}\,\dd c .
 \label{eq:density-shape}
\end{equation}
The power of \(1-c^2\) in the numerator includes the nine-dimensional polar measure \((1-c^2)^3\dd c\), whose integral is \(32/35\). Since the denominator is invariant under \(r\mapsto1/r\), the densities at \(r\) and \(1/r\) differ by the factor \(r^{10}\). Integrating \eqref{eq:density-shape} over the finite recoil window \(15/32<w<17/32\), for example, gives a continuum weight of \(2.38790\times10^{-5}\,Q_0^9+o(Q_0^9)\).

\subsection{A finite tidal pulse}\label{sec:wave}

A density impulse samples the pair at one instant. If the field persists for a time of order \(k^{-2}\), the relative motion at separation \(k^{-1}\) accumulates an appreciable phase, and even a curvature of order \(k^4\) gives a tidal energy comparable to the kinetic energy \(k^2\). For a smooth real symmetric matrix \(K(s)\) of trace zero, supported in \(0<s<S\), the prescribed Hamiltonian in BFSS time \(t\) is
\begin{equation}
 H_2+k^4 F_{K(k^2t)},\qquad F_T=\tfrac12 T_{ij}\Tr X^iX^j .
 \label{eq:driven}
\end{equation}
The quadratic tide in \eqref{eq:driven} is the flux-free plane-wave coupling in fixed Brinkmann axes~\cite[Sec.~3.2]{Iizuka}. Its trace vanishes by the transverse vacuum Einstein equation. The field is prescribed at all transverse positions, and its quadratic form allows the center of mass to separate exactly. In the tail variables \(y=kx\) and \(s=k^2t\), a pair at fixed \(y\) therefore evolves with the relative potential \(V(s,y)=y^tK(s)y/2\). We denote the unitary propagator of \(h+V(s)\) by \(U(s,s')\).

\begin{thm}[One smooth tide]\label{th:pulse}
If the incident state is the normalized dimer, its state \(\psi_k\) at switch-off obeys
\begin{align}
 u_K&=-\ii\int_0^S U(S,s)V(s)a\,\dd s,\label{eq:uk}\\
 \psi_k&=b_2+k^{9/2}A_{11}\Omega D_k u_K+o(k^{9/2})
      \quad\text{in Hilbert norm}.\label{eq:whole}
\end{align}
The integral is the norm limit after cutting off its source away from \(y=0\) and infinity. The probability of two escaping daughters is
\begin{equation}
 P_{\rm wave}(k;K)=|A_{11}|^2 k^9\|u_K\|^2+o(k^9).
 \label{eq:waveP}
\end{equation}
\end{thm}

Only a fraction of order \(k^9\) of the incident probability lies at separations of order \(k^{-1}\). The tidal potential is weaker in the compact region, but so much of the dimer lies there that its deformation during the pulse can exceed the outgoing wave in \eqref{eq:whole}.

Subtracting the unperturbed dimer \(b_2\) from the microscopic evolution leaves the source \(k^2 F_{K(s)}b_2\) in scaled time. Outside radius \(D/k\), Eq.~\eqref{eq:T} bounds its time integral in norm by \(C k^{9/2}D^{-5/2}\). On the annulus \(\delta<k\rho<D\), the normal coordinates have width \(O(\rho^{-1/2})\), so replacing the matrix quadrupole by the free one costs a vanishing error. There the source divided by \(k^{9/2}\) converges in the physical vacuum to \(A_{11}V(s)a\), and the driven propagators agree in the limit on each fixed annular packet (Appendix~\ref{app:wave}).

Inside the ball \(\rho<2\delta/k\), the traceless curvature puts the source in the \(\mathbf{44}\) of total rotations. Applying the scaled resolvent \(G=k^2(H_2+k^2)^{-1}\) to the inner source gives a deformation that follows the field. A second term with \(G^2\) accounts for the changing field, so the approximate deformation depends on the curvature and its first time derivative and vanishes when the pulse switches off. The inverse-square estimate in the \(\mathbf{44}\) bounds the integrated error by \(C[k^{9/2}\delta^{\sigma-1/2}+k^{4+\sigma}]\) for \(1/2<\sigma<1\). Taking \(k\to0\) before removing the scaled cutoffs gives the norm expansion \eqref{eq:whole}.

Because \(\Omega\) is isometric and its range is orthogonal to \(b_2\), the squared norm of the outgoing term gives the probability \eqref{eq:waveP}. A detector with fixed orthogonal projection \(E\) in scaled spin and momentum variables thus accepts a fraction tending to \(\|E u_K\|^2/\|u_K\|^2\) of the dissociated pairs whenever \(u_K\ne0\). Appendix~\ref{app:gravity-check} compares one polarized component of the wave with the cubic Einstein vertex on the same vacuum tide.

\subsection{Dissociation by a sequence of weak pulses}

One weak pulse releases a fraction of order \(k^9\) when \(u_K\ne0\). A sequence can act repeatedly on the surviving dimer, but each new pulse also acts on the daughters that earlier pulses released.

\begin{cor}[Dissociation at arbitrarily small curvature]\label{cor:pulse-train}
For every \(\varepsilon>0\) and every peak curvature \(K_{\max}>0\), there is a finite train of smooth, compactly supported trace-free pulses, separated by free intervals, for which the normalized incident dimer dissociates with probability greater than \(1-\varepsilon\). The physical curvature has norm below \(K_{\max}\) throughout. The daughters are measured after the final pulse.
\end{cor}

We confine the tide to two transverse directions, leaving the daughters free to escape in the other seven. In the driven plane we choose a cycle that restores every classical position and momentum. Since the Hamiltonian is quadratic, its quantum propagator in that plane is the identity up to a sign, which a second cycle removes. Although the dimer tail is harmonic away from the origin in all nine coordinates, one of its polarizations has a nonzero Laplacian in the seven undriven directions. A packet far out along one of those directions detects the resulting dispersion and hence has nonzero overlap with \(u_K\) for this pulse (Appendix~\ref{app:cyclic-pulse}). One pulse then puts probability \(p\sim |A_{11}|^2\|u_K\|^2k^9>0\) into the two-particle channel, while Theorem~\ref{th:pulse} bounds the probability \(q_0\) outside that channel and the surviving dimer by \(o(k^9)\).

During a long free interval the released daughters escape in the seven undriven directions, so at fixed \(k\) the next pulse acts on them by a known free propagation. Interference between the surviving dimer and the orthogonal remainder can also affect the yield. By averaging over each waiting time we can choose successive intervals for which this interference is small (Appendix~\ref{app:repeat}). After \(m\) pulses the resulting probability outside the two-particle channel is bounded by
\[
       (1-p-q_0)^m+\frac{q_0}{p+q_0}
\]
up to any prescribed positive error. We first make \(k\) small enough that both \(k^4\sup_s\|K(s)\|\) and the second term meet their respective bounds. At this fixed \(k\), a finite \(m\) makes the first term as small as required. The waiting times can depend on the desired probability and curvature.

\Needspace{7\baselineskip}

\section{A nearly comoving pair in a hard collision}\label{sec:pairs}

When a third graviton carries the recoil, it can replace a constituent in the outgoing dimer. The elastic amplitude includes both ways of forming that dimer. We can measure their sum with three free gravitons at each end because two that emerge at nearly equal velocities continue to resolve the dimer tail after the third has escaped. We prepare a nearly comoving pair in the entrance as well and select a quadrupole transverse to the spectator motion at each end. As the relative momenta within both pairs tend to zero at fixed collision momentum between dimer and singleton, the connected six-graviton transition measures the elastic amplitude, including constituent exchange.

\subsection{Selecting the outgoing pair}

We denote the channels of three singletons and of a dimer and singleton by \(A=(1,1,1)\) and \(B=(2,1)\), respectively, and write \(T=S-I\) on the complete rank-three channel space. On commuting configurations the Jacobi coordinates \(x=(X_1-X_2)/\sqrt{2}\) and \(Y=(X_1+X_2-2X_3)/\sqrt{6}\) separate the relative motion within the first pair from its motion relative to the spectator. The detector selects a momentum \(p\) of order \(\epsilon\) conjugate to \(x\), while keeping the momentum \(q\) conjugate to \(Y\) in a compact annulus away from zero. For the soft momentum we use a real, smooth radial profile \(F\) with compact support in \(0<r<\infty\), unit norm and nonzero mean in the radial measure,
\[
 \dd\nu(r)=\frac{|S^8|r^8\,\dd r}{(2\pi)^9},\qquad
 \int |F|^2\,\dd\nu=1,\qquad \mu_F=\int F\,\dd\nu\ne0 .
\]
The detector must retain overlap with the dimer tail while suppressing configurations in which the spectator meets either member of the pair. We therefore keep the part of the quadrupole transverse to the hard direction \(n=q/|q|\), using the projection \(\Pi_n\) onto traceless symmetric tensors in \(n^\perp\), extended by zero along \(n\). For a smooth unit binary packet \(g\), including its spin indices, the detector for one choice of pair is
\begin{equation}
 V_n(u)=\frac{\Pi_n Q(u)}{\sqrt{70/99}},\qquad
 G_\epsilon(p,q)=\epsilon^{-9/2}F(|p|/\epsilon)V_{\hat q}(\hat p)\,g(q).
 \label{eq:realpairprobe}
\end{equation}
The spherical average of \(Q\otimes Q\) is \(2/99\) times the identity on the pair spin space \(\mathbf{44}\). There are \(8\cdot9/2-1=35\) independent traceless symmetric tensors in the eight transverse directions, so \(\|\Pi_n Q\|^2\) and \(Q:\Pi_n Q\) both have mean \(70/99\). This mean fixes the normalization in Eq.~\eqref{eq:realpairprobe} and the detector's angular overlap with the tail. For sufficiently small \(\epsilon\) the three choices of pair have disjoint momentum supports, so their sum with the physical exchange actions is normalized by \(1/\sqrt3\).

Near a collision of the spectator with either member of the pair, \(x=\pm\sqrt3\,Y+z\), where \(z\) measures the short separation. The hard packet travels along \(Y=tq\), while each spin component of the orbital quadrupole has the form \(\hat x^tL(q)\hat x\) with \(L(q)q=0\) and \(\operatorname{tr}L(q)=0\). Transversality makes the leading quadrupole of order \(|z/Y|^2\) near this trajectory, but a first dispersive correction of order \(1/|t|\) would still be too large to integrate in time. The tensor in this correction is proportional to \(\Delta_q L\), whose contraction on the collision ray vanishes as well. Indeed, differentiating transversality gives
\begin{equation}
 q^t(\Delta_q L)q=2\operatorname{tr} L=0 .
 \label{eq:realpair-first-spread}
\end{equation}
The correction therefore gains a further power of \(1/|t|\) near the unintended collision. After removal of the common hard dispersive factor, the bound there is \(C(1+|z|)^2\langle t\rangle^{-2}\), which is integrable in time. At fixed time the soft quadrupole vanishes locally as \(\epsilon\downarrow0\), so the contribution from the unintended collision tends to zero.

\begin{prop}[Selecting one pair]\label{prop:realsplit}
For each fixed incoming channel state \(a\), as \(\epsilon\downarrow0\) at fixed hard band,
\begin{equation}
 \epsilon^{-9/2}\langle G_\epsilon,(Ta)_A\rangle
       \longrightarrow \langle b_G,(Ta)_B\rangle,\qquad
 b_G=2g_3\mu_F\sqrt{70/99}\;g .
 \label{eq:realpairrow}
\end{equation}
\end{prop}

Only the flux through a large sphere in the selected separation \(x\) survives. At times of order \(\epsilon^{-2}\) in the past and future, the spectator has moved far away in \(Y\), while the flux in \(x\) still samples the overlap of the free quadrupole with the dimer tail. The future flux measures the outgoing binary component \((Sa)_B\) and the past flux the incoming component \(a_B\), with the same tail coefficient and opposite orientations. The integrated flux thus measures \((Ta)_B\), including rescattering. Appendix~\ref{app:pairs} evaluates the flux using the calibrated tail, the three-singleton comparison of Appendix~\ref{app:cartanproof}, and the channel decomposition of Ref.~\cite{QiPieces}.

\subsection{An elastic amplitude from six external gravitons}

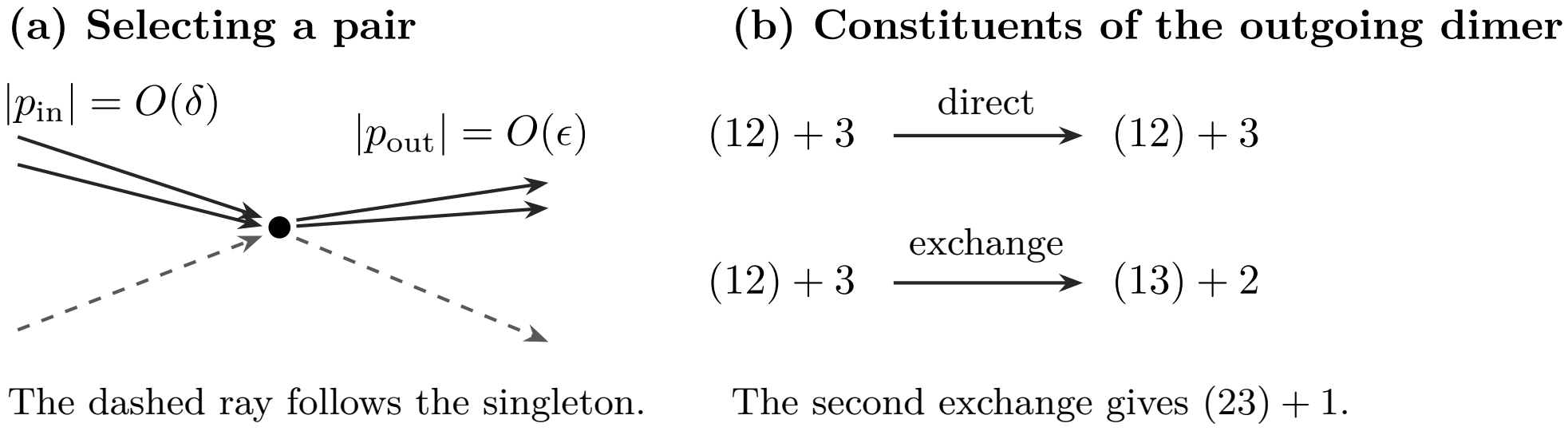
\begin{figure}[tbp]
\centering
\begin{tikzpicture}[x=1cm,y=1cm,>=Stealth,font=\small,
 pair/.style={draw=black!85,thick,-{Stealth[length=2mm]}},
 third/.style={draw=black!65,thick,dashed,-{Stealth[length=2mm]}}]
 \begin{scope}
 \node[anchor=west,font=\small\bfseries] at (0,2.55) {(a) Selecting a pair};
 \draw[pair] (0.22,1.65)--(2.25,0.98);
 \draw[pair] (0.22,1.42)--(2.25,0.91);
 \draw[third] (0.22,0.05)--(2.25,0.83);
 \draw[pair] (2.53,0.96)--(4.62,1.27);
 \draw[pair] (2.53,0.91)--(4.62,1.06);
 \draw[third] (2.53,0.81)--(4.62,-0.05);
 \fill (2.39,0.90) circle (2.6pt);
 \node[above] at (1.00,1.61) {\(\lvert p_{\rm in}\rvert=O(\delta)\)};
 \node[above] at (3.98,1.36) {\(\lvert p_{\rm out}\rvert=O(\epsilon)\)};
 \node[anchor=west,font=\footnotesize] at (0,-0.57) {The dashed ray follows the singleton.};
 \end{scope}
 \begin{scope}[xshift=6.00cm]
 \node[anchor=west,font=\small\bfseries] at (0,2.55) {(b) Constituents of the outgoing dimer};
 \node[anchor=east] at (1.30,1.66) {\((12)+3\)};
 \draw[pair] (1.48,1.66)--(3.05,1.66);
 \node[above,font=\footnotesize] at (2.25,1.70) {direct};
 \node[anchor=west] at (3.15,1.66) {\((12)+3\)};
 \node[anchor=east] at (1.30,0.44) {\((12)+3\)};
 \draw[pair] (1.48,0.44)--(3.05,0.44);
 \node[above,font=\footnotesize] at (2.25,0.48) {exchange};
 \node[anchor=west] at (3.15,0.44) {\((13)+2\)};
 \node[anchor=west,font=\footnotesize] at (0,-0.57) {The second exchange gives \((23)+1\).};
 \end{scope}
\end{tikzpicture}
\caption{The selected pair has a small relative momentum at either end while the singleton undergoes finite deflection. The binary amplitude thereby measured includes processes in which the outgoing dimer keeps its two constituents and processes in which it acquires the incident singleton. The labels distinguish assignments inside the symmetrized amplitude.}
\label{fig:pair-channels}
\end{figure}

With the same quadrupole selection in the entrance, the experiment begins and ends with three free gravitons. For the entrance we use an independent packet \(H_\delta\) built from the radial profile \(F_H\) and binary packet \(h\), so that \(b_H=2g_3\mu_{F_H}\sqrt{70/99}\,h\). We write \(F_G\) for the outgoing radial profile. At \(p=0\) the three physical momenta are \(q/\sqrt6,q/\sqrt6,-2q/\sqrt6\). Thus narrow incoming and outgoing hard caps separated from both coincidence and antipodal coincidence force each singleton to change momentum, whichever pair the detector selects. A free spectator would keep its momentum, so an independently scattering pair has zero overlap with this detector. Figure~\ref{fig:pair-channels} shows how constituent exchange enters the binary amplitude that remains.

\begin{thm}[Factorization on the incoming and outgoing pairs]\label{thm:two-real-pairs}
At fixed positive hard band, the two successive soft-pair limits give
\begin{equation}
 \lim_{\delta\downarrow0}\delta^{-9/2}
 \lim_{\epsilon\downarrow0}\epsilon^{-9/2}
 \langle G_\epsilon,T_{AA}H_\delta\rangle
       =\langle b_G,T_{BB}b_H\rangle .
 \label{eq:two-real-pairs}
\end{equation}
The reverse order gives the same amplitude. If every possible spectator momentum transfer is bounded away from zero on the limiting hard supports, the measurement is connected and the limit also holds at comparable resolutions,
\begin{equation}
 \lim_{\substack{\epsilon,\delta\downarrow0\\ \epsilon/\delta\to c_0}}
 (\epsilon\delta)^{-9/2}\langle G_\epsilon,T_{AA}H_\delta\rangle
       =\langle b_G,T_{BB}b_H\rangle,\qquad 0<c_0<\infty .
 \label{eq:simultaneous-six}
\end{equation}
\end{thm}

Unitarity gives \(T(-S^\dagger v)=T^\dagger v\). Applying Proposition~\ref{prop:realsplit} to \(-S^\dagger v\) and taking adjoints thus selects the incoming pair and gives the successive limits in Eq.~\eqref{eq:two-real-pairs}. When the resolutions decrease together, however, the packet tested at either end changes during the other limit. Appendix~\ref{app:simultaneous-pairs} estimates the two time integrals together, using the hard momentum transfer to suppress direct overlap of the three-singleton packets. Helling et al.~\cite{HPSW} studied small momentum transfers between incoming and outgoing gravitons in the eikonal region of the same six-particle energy surface. Here only the relative momentum within each selected pair has to be small, leaving the hard deflection angle finite.

Write \(P_{\rm el}=|\langle g,T_{BB}h\rangle|^2\) and \(P_6=|\langle G_\epsilon,T_{AA}H_\delta\rangle|^2\). For a nonzero elastic signal, in either limit of Theorem~\ref{thm:two-real-pairs} with its stated supports,
\begin{equation}
 \frac{P_6}{\epsilon^9\delta^9P_{\rm el}}
       \ \longrightarrow\ (2|g_3|)^4|\mu_{F_G}\mu_{F_H}|^2
          \left(\frac{70}{99}\right)^2 .
 \label{eq:pair-hard-cancellation}
\end{equation}
Equation~\eqref{eq:pair-hard-cancellation} converts a separately measured elastic probability into an absolute six-graviton probability at the same deflection. Two spin outcomes at one deflection share an orbital amplitude by supersymmetry, so we can compare their probabilities even when that amplitude is unknown. Holding the transported spin fixed across two deflections then measures how the orbital amplitude varies with angle.

\subsection{Two spin outcomes at the same deflection}\label{sec:elastic-spin}

At fixed energy and deflection the free center fermions supply a spin reference for the relative motion. In matched parity bases of the center and relative spin spaces, the two orthogonal unit states we measure are
\[
 e=256^{-1/2}\sum_{j=1}^{256}|j\rangle_C|j\rangle_R,\qquad
 e_\Gamma=(1\otimes\Gamma)e,\qquad \Gamma=(-1)^{F_R}.
\]
Both states have even total fermion parity and use coherent polarizations of the supergraviton multiplet. At hard momentum direction \(n\) the asymptotic relative supercharges \(d_\alpha\), divided by \(|q|\), are an orthogonal transform of sixteen fixed Clifford generators \(\theta_\alpha\). We choose the charge frame \(U(n)\) in which \(d_\alpha/|q|=U(n)\theta_\alpha U(n)^\dagger\). Because the elastic block intertwines the supercharges, in these frames it commutes with every \(\theta_\alpha\). The relative spin representation is irreducible, so the elastic block acts only on the orbital wave.

With a reference direction \(n_0\) in the incident cap, the relative spin is transported from \(n_0\) to \(n\) by \(W(n)=U(n)U(n_0)^\dagger\). Preparing \((1\otimes W(n))e\) on the incident orbital envelope \(h\) then gives \((1\otimes W(n'))e\) times a common outgoing orbital wave. Projecting onto \(e\) takes the normalized trace of the rotation in eight fermion planes, whereas projecting onto \(e_\Gamma\) inserts fermion parity in that trace. For a deflection through angle \(\theta\) from \(n_0\) these traces give \(\cos^8(\theta/2)\) and \(\sin^8(\theta/2)\), respectively, up to a fixed phase. The corresponding amplitude weights (Appendix~\ref{app:elastic-spin}) are
\[
 w_\pm(c)=\left(\frac{1\pm c}{2}\right)^4,\qquad c=n'\cdot n_0 .
\]

\begin{cor}[Two spin receivers]\label{cor:elastic-spin}
On a common outgoing cap with smooth envelope \(g\), use \(w_-g/\|w_-g\|\) as the orbital receiver for \(e\) and \(w_+g/\|w_+g\|\) for \(e_\Gamma\). The elastic probabilities \(P_+\) for \(e\) and \(P_-\) for \(e_\Gamma\) obey
\begin{equation}
 P_-\|w_+g\|^2=P_+\|w_-g\|^2,\qquad
 \frac{P_-}{P_+}=\frac{\|w_-g\|^2}{\|w_+g\|^2}
 \quad(P_+>0).
 \label{eq:elastic-spin-ratio}
\end{equation}
The corresponding leading six-graviton probabilities obey the same identity when the two receivers have identical soft profiles and the limits are taken as in Theorem~\ref{thm:two-real-pairs}.
\end{cor}

The choice of receivers makes both amplitudes integrate the same orbital wave against \(w_+w_-g\). At \(90^\circ\), an envelope with \(|g|^2\) invariant under reflection across \(n_0^\perp\) gives equal probabilities even at finite width. Within one degree of \(60^\circ\) the ratio for a nonzero signal lies between \(1.1022\times10^{-4}\) and \(2.1008\times10^{-4}\), rounded outwards. As the cap shrinks about a direction at angle \(\theta\) to \(n_0\), the ratio tends to \(\tan^{16}(\theta/2)\), equal to \(1/6561\) at \(60^\circ\). This conclusion holds throughout the chosen positive hard band.

\subsection{The same spin at two deflections}\label{sec:two-deflections}

The charge identities relate spin outcomes at fixed deflection. Comparing the same spin at two deflections also requires the strength of the elastic interaction, which we can compute at low hard energy. We first take the soft-pair limits at a fixed nonzero hard band. Only then do we dilate the two binary momenta by \(k\downarrow0\), keeping their directions \(n,n'\) in smooth separated caps.

\begin{prop}[Angular dependence of the low-energy elastic amplitude]\label{prop:hard-deflections}
For equal unit spin vectors in the transported incoming and outgoing charge frames, the leading elastic packet amplitude has a common radial factor and angular kernel
\begin{equation}
 K(c)=\frac{1}{1-c}+\frac{1}{5/4+c}
      =\frac{9}{(1-c)(5+4c)},\qquad c=n'\cdot n .
 \label{eq:pairs-elastic-angle}
\end{equation}
The kernel contributes to the packet amplitude at order \(k^9\), with an \(o(k^9)\) remainder after pairing with the fixed smooth packets.
\end{prop}

When the dimer keeps its constituents, the first denominator is proportional to the squared momentum transfer \(|n'-n|^2\). When it captures the singleton, the relative momenta inside the two dimers are proportional to \(n'+n/2\) and \(n+n'/2\). Both vectors have squared length \(5/4+c\), giving the second denominator.

The direct interaction contains at most eight relative Majoranas. A trace with fermion parity inserted requires sixteen and hence isolates exchange, whereas a transition from graviton spin weight \(-2\) to \(+2\) needs only eight and detects both processes. For either measurement we can bound the error from repeated interactions below the leading signal on orbital harmonics of degree at least four. The parity trace on these harmonics determines all but the four lowest moments of the weighted scalar kernel \((1-c)^4 K(c)\). The four-unit change in spin weight shifts the orbital degrees in this second measurement, giving four independent high-degree tests of the missing moments (Appendix~\ref{app:elastic-angular}). We can therefore recover the leading kernel for any fixed smooth packets on separated caps.

We compare deflections of \(60^\circ\) and \(90^\circ\) with the same incident beam and two outgoing orbital envelopes related by a rotation. We use nonnegative hard envelopes with overlapping radial support, identical soft profiles of nonzero overlap in the two arms, and the same unit spin in the transported frames. If the incident and outgoing caps have radius at most one degree, \(K\) is positive and increasing in \(c\) on both angular ranges. Its extrema on those ranges then bound the probability ratio \(P_{6,60}/P_{6,90}\) after the soft-pair and low-energy limits. The lower and upper bounds are
\begin{equation}
 \left[\frac{K(\cos62^\circ)}{K(\cos88^\circ)}\right]^2
 \quad\text{and}\quad
 \left[\frac{K(\cos58^\circ)}{K(\cos92^\circ)}\right]^2 ,
 \label{eq:pairsangularbounds}
\end{equation}
approximately \(1.84789\) and \(2.25879\). Subsequently narrowing the caps gives \(K(1/2)^2/K(0)^2=100/49\). This comparison measures the two paths in Fig.~\ref{fig:pair-channels} through their sum in a single elastic amplitude.

\section{Breakup into three resolved gravitons}\label{sec:projectile}

When three outgoing gravitons have distinct velocities, the measured momenta enter the amplitude through both the split and the subsequent exchange. In a given assignment one constituent retains its momentum from the split while the projectile exchanges momentum with the other. Since the three gravitons are identical, the assignments contribute coherently to the outgoing amplitude. We select the angular momentum of the incident wave so that a further close encounter contributes less to the measured amplitude than these two stages.

\subsection{The five-graviton amplitude at finite energy shares}\label{sec:collision}

We take the incident and outgoing momenta to zero together at fixed outgoing angles and energy shares. In the transverse center-of-mass frame the incoming dimer and singleton have momenta \(P,-P\), and the outgoing momenta \(a,b,c\) sum to zero. The Jacobi momentum \(y=\sqrt{3/2}\,P\) in the entrance gives free energy \(|y|^2/2\). In the exit we write \(X=(x_i,y_i)\), where \(x_i\) is the relative momentum of the pair complementary to graviton \(i\) and \(y_i\) is its spectator momentum, giving free energy \(|X|^2/2\). For unit packets in the fixed scaled variables the corresponding physical packets are
\[
 f_k(y)=k^{-9/2}f(y/k),\qquad g_k(X)=k^{-9}g(X/k).
\]
The radial profiles have compact support at overlapping positive energies, and the outgoing momenta form noncollinear triangles. A constituent that leaves an on-shell split with the dimer velocity has momentum \(P/2\), while a projectile that emerges unchanged has momentum \(-P\). Keeping the outgoing momentum magnitudes away from \(|P|/2\) and \(|P|\) excludes both configurations for every direction of incidence. Each detector selects one normalized outgoing wave with a specified product of graviton polarizations, symmetrized in momentum and spin together.

A spherical detector can resolve the angular motion within each pair if the spectator motion leaves its profile invariant. In nine transverse dimensions we choose three mutually orthogonal rotation planes \(V_a,V_b,V_c\), each perpendicular to its spectator momentum at the center \(X_*\) of the labeled packet. We take its profile to be
\begin{equation}
  g_*(X)=C_\delta\, w\!\left(|X-X_*|^2/\delta^2\right),
  \qquad \operatorname{proj}_{V_i}y_{i*}=0\quad (i=a,b,c).
  \label{eq:spherical-receiver}
\end{equation}
Here \(w\) is a nonnegative smooth bump narrow enough that the six permuted centers have disjoint openings. Since a rotation of \(y_i\) alone in \(V_i\) fixes \(y_{i*}\), it preserves the distance to the center and hence the entire bump. The response to a simultaneous rotation of \(x_i,y_i\) in that plane thus comes entirely from the relative motion in \(x_i\). The same argument applies to a spherical angular bump on an energy sphere multiplied by a radial profile.

We exclude orbital weights \(|m_i|\le L+10\) from the incident wave in each plane, taking \(L>12\) large enough for the derivatives in Appendix~\ref{app:collision}. A single graviton spin has weights of magnitude at most two, so the difference between the total spin weights of the two incident and three outgoing gravitons has magnitude at most ten. Conservation of total angular momentum then restricts the measured orbital weights to \(|m_i|>L\) in all three planes. For the joint orbital projection \(\Pi\) onto these weights we have the exact identity
\begin{equation}
 \langle g_k,S_{111,21}f_k\rangle
       =\langle (\Pi g)_k,S_{111,21}f_k\rangle ,
 \label{eq:torus-identity}
\end{equation}
which also holds for the gravity tree. On each labeled bump the projection in \(V_i\) acts on \(x_i\) alone. Since a pair harmonic of degree \(l\) has only weights \(|m_i|\le l\), and rotations in the other two planes preserve \(l\), the projection selects high orbital degree in \emph{every} pair, a property shared by all the permuted copies in \(\Pi g\). The high degrees suppress close encounters in the measured amplitude even though the physical receiver retains its spherical profile.

\begin{thm}[Finite-angle breakup]\label{th:finite-angle}
Let \(f,g\) be normalized incident and outgoing packets prepared as above with fixed shapes, openings and polarizations. On their compact common energy shells assume that the momentum ratios \(|j|/|P|\), \(j=a,b,c\), stay a positive distance from both \(1/2\) and \(1\). With the phase of the normalized dimer fixed as in Eq.~\eqref{eq:fixedtail}, the transition from the dimer and singleton to three singletons satisfies
\begin{equation}
 \langle g_k,S_{111,21}f_k\rangle
       =k^{27/2}\mathcal A_{\rm E}(g,f)+o(k^{27/2}),\qquad k\downarrow0 .
 \label{eq:controlled-collision}
\end{equation}
Writing \(S=I-2\pi\ii\delta(E_f-E_i)\mathcal T\) to factor out the energy delta function, we obtain the coefficient from the eleven-dimensional five-graviton Einstein tree on the same packets,
\begin{equation}
 \mathcal A_{\rm E}(g,f)=-2\pi\ii
 \int\frac{\dd^{18}X\,\dd^9y}{(2\pi)^{27}}\,
   \overline{g(X)}\,\delta\!\left(\frac{|X|^2-|y|^2}{2}\right)
   \mathcal T_{\rm E}(X,y)f(y) .
 \label{eq:collision-E}
\end{equation}
Spin indices are contracted in the transverse light-front frame, with a symmetric wave on the full labeled cover. The same formula holds for smooth packets in these kinematics with incident orbital degree at least four and outgoing degree at least \(L\) in every pair.
\end{thm}

In Eq.~\eqref{eq:controlled-collision} the two powers of momentum in the Einstein tree cancel the inverse two powers from the energy delta function. The normalized packet measures then leave \(k^{(9+18)/2}=k^{27/2}\). At this scale we must account for configurations in which the incoming dimer is already as large as its separation from the projectile.

Let \(Y_i\) be the dimer's internal matrices and \(R\) its distance from the projectile. The off-diagonal modes connecting the two blocks contribute \(R^{1/2}B(Z)\) at leading order to the supercharge acting on the entrance state, where \(Z_i=Y_i/R\). When the \(Z_i\) commute, the modes joining the projectile to one constituent decouple from those joining it to the other. Each oscillator supercharge annihilates its own vacuum, so \(B(Z)\) vanishes there. In adjoint color coordinates the commuting configurations are the \(9\)-by-\(3\) arrays of rank at most one. An analytic coefficient vanishing on this locus is a sum of two-by-two minors with analytic coefficients (Appendix~\ref{app:binary-charge}). Each minor is proportional to a component of \([Y_i,Y_j]/R^2\), so the leading term carries an internal commutator divided by \(R^{3/2}\), which we can bound using the dimer's bound-state equation.

At scaled time \(\tau=k^2t\), propagating this estimate through the encounter gives an incoming wave with error \(o(k^{9/2})\langle\tau\rangle^{1/2}\) (Appendix~\ref{app:incident-dimer}). We pair that error with the outgoing wave, whose high pair degrees make the time integral of its propagation error \(O(k^9)\) even with the weight \(\langle\tau\rangle^{1/2}\). Their product gives the \(o(k^{27/2})\) error required in Eq.~\eqref{eq:controlled-collision}.

The surviving contribution comes from the two-singleton force acting on the calibrated tail. For the assignment in which \(b\) retains its momentum from the split and \(c\) is the outgoing projectile, the two propagators have denominators proportional to \((P-2b)^2\) and \((P+c)^2\). Where both vanish on the complex energy shell, the calculated amplitude and the Einstein tree have the same residue, the normalized splitting cubic times the residue of the two-singleton force. Appendix~\ref{app:two-propagators} shows that the difference of the two polynomial numerators, which vanishes on this common cut, is a sum of multiples of the two denominators on shell. Dividing by their product leaves only single poles and contact terms of bounded degree in at least one pair angle. The angular projection removes these terms, so the residue fixes the leading amplitude, including its absolute normalization, between the real packets in Eq.~\eqref{eq:controlled-collision}.

\subsection{Two coherent modes and an inclusive count}\label{sec:phase-control}

For an explicit pair of receivers we take two equilateral triangles with the same energy shares, one perpendicular to the incident ray and the other tilted through an angle \(\theta\) with \(\sin\theta=9/(8\sqrt2)\). Spherical receivers \(g_1,g_2\) of equal, sufficiently small fixed opening about these triangles admit common rotation planes and the same product spin preparation. The two orientations nevertheless give independent amplitudes as the incident wave varies in any open cap. Each orientation has a common cut of its split and exchange poles with a nonzero graviton residue, while the other orientation is regular there. This difference survives both the incident angular selection and smearing over the finite receiver widths (Appendix~\ref{app:two-detectors}).

We can therefore prescribe both receiver amplitudes on each of two disjoint incident subcaps. With the same radial factor and spins, take waves \(F_A,F_B\) supported in the respective subcaps to give the amplitude pairs \((1,1)\) and \((1,-1)\). We vary their relative phase in the normalized beam
\begin{equation}
 f_\phi=\frac{F_A+e^{\ii\phi}F_B}{N},\qquad
 N^2=\|F_A\|^2+\|F_B\|^2 .
 \label{eq:incident-phase}
\end{equation}
The incident momentum and spin probabilities are independent of \(\phi\) because the two momentum supports are disjoint.

\begin{cor}[Phase control at fixed resolution]\label{cor:phase-control}
For the normalized beam \eqref{eq:incident-phase}, the probabilities in the two coherent outgoing modes satisfy
\begin{align}
 P_1(k,\phi)&=\frac{4k^{27}}{N^2}\cos^2(\phi/2)+o(k^{27}),\nonumber\\
 P_2(k,\phi)&=\frac{4k^{27}}{N^2}\sin^2(\phi/2)+o(k^{27}).
 \label{eq:collision-fringes}
\end{align}
The two errors are uniform in \(\phi\).
\end{cor}

\begin{figure}[tbp]
\centering
\begin{minipage}[c]{0.45\linewidth}\centering
\begin{tikzpicture}[x=1.64cm,y=1.64cm,font=\small]
 \draw[->,black!50] (-.88,0)--(1.22,0) node[right] {\(A_-\)};
 \draw[->,black!50] (0,-1.08)--(0,1.09) node[above] {\(e\)};
 \draw[blue!58!black,line width=.85pt] (1,0)--(-.5,.8660254)--(-.5,-.8660254)--cycle;
 \draw[orange!73!black,line width=1.05pt,dashed] (.60596,0)--(-.30298,.8660254)--(-.30298,-.8660254)--cycle;
 \foreach \x/\y in {1/0,-.5/.8660254,-.5/-.8660254}
    \fill[blue!58!black] (\x,\y) circle (1.6pt);
 \foreach \x/\y in {.60596/0,-.30298/.8660254,-.30298/-.8660254}
    \draw[orange!73!black,fill=white,line width=.9pt] (\x,\y) circle (1.65pt);
 \node[above] at (1,.02) {\(a\)};
 \node[above left,inner sep=1pt] at (-.5,.8660254) {\(b\)};
 \node[below left,inner sep=1pt] at (-.5,-.8660254) {\(c\)};
\end{tikzpicture}
\end{minipage}\hfill
\begin{minipage}[c]{0.53\linewidth}\centering
\begin{tikzpicture}
\begin{axis}[width=.94\linewidth,height=4.45cm,scale only axis=false,
  xmin=0,xmax=6.2831853,ymin=-.04,ymax=1.05,
  xtick={0,3.14159265,6.2831853},xticklabels={\(0\),\(\pi\),\(2\pi\)},
  ytick={0,.5,1},yticklabels={\(0\),\(1/2\),\(1\)},
  axis lines=left,tick label style={font=\small},label style={font=\small},
  xlabel={incident phase \(\phi\)},ylabel={scaled probability},
  samples=81,domain=0:6.2831853]
 \addplot[blue!58!black,line width=1.15pt]{cos(deg(x/2))^2};
 \addplot[orange!73!black,line width=1.15pt,dashed]{sin(deg(x/2))^2};
\end{axis}
\end{tikzpicture}
\end{minipage}
\caption{The left panel shows the three outgoing momenta in each arm projected onto the plane of the perpendicular receiver \(g_1\) (solid, filled vertices). The horizontal unit vector \(A_-\) points toward vertex \(a\) of the solid triangle, and the vertical direction \(e\) is the axis of tilt. In units of the common momentum magnitude the filled vertices have coordinates \((\cos\varphi_j,\sin\varphi_j)\), with \(\varphi_j=0,2\pi/3,4\pi/3\). Tilting \(g_2\) about \(e\) multiplies its horizontal coordinates by \(\cos\theta\) (dashed, open vertices). The curves show \(N^2\lim_{k\to0}k^{-27}P_j(k,\phi)/4\) in \(g_1\) (solid) and \(g_2\) (dashed). A shift by \(\pi\) exchanges their leading probabilities.}
\label{fig:phase-switch}
\end{figure}
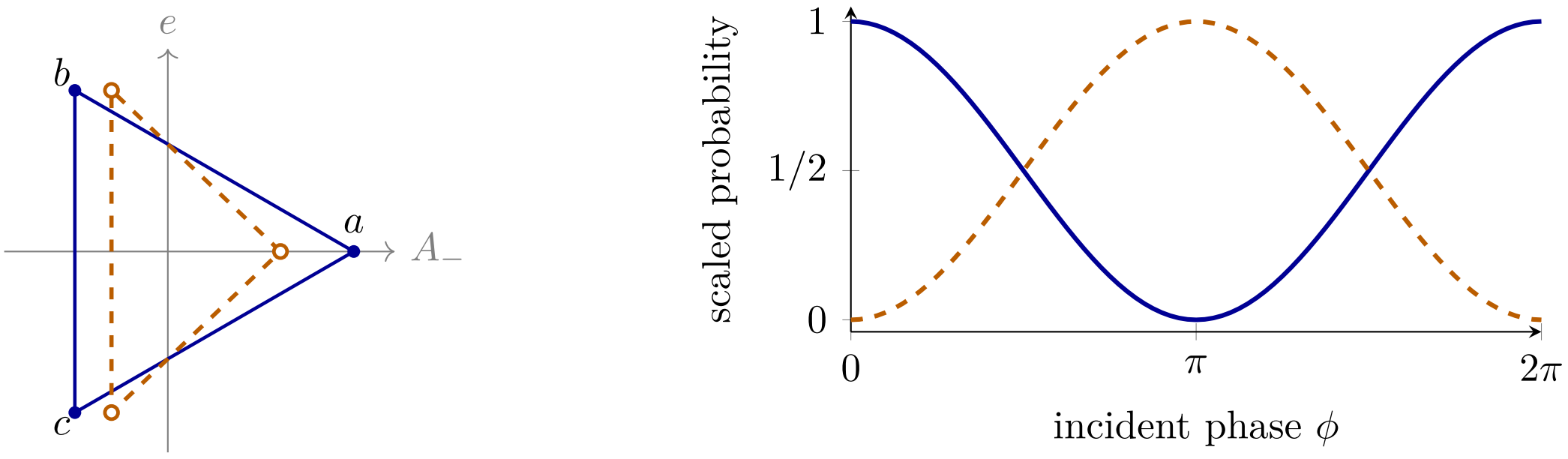

The two incident waves add in \(g_1\) with amplitude proportional to \(1+e^{\ii\phi}\) and in \(g_2\) with amplitude proportional to \(1-e^{\ii\phi}\). Each error enters with a coefficient of modulus \(1/N\), so their sum stays \(o(k^{27/2})\) uniformly in \(\phi\). The common rate cancels from the normalized count difference, giving \((P_1-P_2)/(P_1+P_2)\to\cos\phi\) as \(k\to0\). Figure~\ref{fig:phase-switch} shows how the leading probability moves between the two receivers over one cycle. Phase control of reaction products is familiar from molecular collisions~\cite{DTB}. Here the calibrated three-graviton coupling and the two-singleton interaction also determine the absolute fringe scale for specified packets, whose norms fix \(N\) in the construction of Appendix~\ref{app:two-detectors}.

The equilateral triangles describe two particular receivers. Within the spectator constraints of Eq.~\eqref{eq:spherical-receiver}, two energy shares and two relative tilts can vary independently, and one fixed incident preparation gives a nonzero leading amplitude throughout a neighborhood in this family (Appendix~\ref{app:two-detectors}).

At a dark setting in Fig.~\ref{fig:phase-switch} the leading amplitude cancels in the selected mode, while a counter covering the same aperture accepts other momentum and spin waves as well. For this inclusive measurement we seek one incident wave that gives a positive signal in every open aperture.

\Needspace{7\baselineskip}
\begin{cor}[Inclusive counts in outgoing apertures]\label{cor:inclusive}
For any open incident cap and a compact positive-energy band with a radial profile positive in its interior, there is one normalized, polarized incident wave \(f\) in that cap such that
\begin{equation}
 \liminf_{k\downarrow0}k^{-27}
      \|\mathbf1_{kU}S_{111,21}f_k\|^2\ \ge\ c_U(f)>0
 \label{eq:all-aperture}
\end{equation}
for every open aperture \(U\) of noncollinear outgoing momenta at positive energy shares in the interior of the occupied band. On the identical-particle space an aperture accepts all permutations of the specified outgoing momenta on the labeled cover. The coefficient may depend on the aperture.
\end{cor}

For each member of a countable basis of apertures, choose a smooth high-degree outgoing mode supported there with a nonzero tree amplitude for some incident profile. The amplitude in each mode is a continuous linear functional of the profile, so Baire's theorem gives one profile outside all their kernels (Appendix~\ref{app:inclusive}). For this preparation, which can differ from the phase-controlled beam, every open aperture contains one of the chosen modes, whose probability bounds the inclusive count from below.

\Needspace{9\baselineskip}

\section{Discussion}\label{sec:discussion}

The three-graviton coupling fixes the amplitude to find the two constituents of a rank-two graviton far apart, even though the isolated particle has no phase space for decay. In a smooth tide this information and the applied curvature determine the outgoing wave of the released pair to leading order at switch-off. In a collision the projectile can meet a constituent again after the split, and the reach of the prediction depends on the outgoing channel. When the exit contains a threshold dimer, the sixteen relative supercharges constrain all elastic polarizations to share one orbital kernel. Two spin measurements then recover its leading angular dependence even on separated caps without an orbital cutoff. When all three gravitons escape, selecting high orbital angular momentum in every pair suppresses further close encounters and removes the contact and single-pole terms of the Einstein tree. The protected splitting vertex and the long-range two-singleton force fix the surviving double-pole residues, so on these packets rank-three BFSS reproduces the absolutely normalized eleven-dimensional five-graviton tree at leading order in the low-energy limit.

With this angular selection, changing the relative phase of two incident packets can reverse the ordering of the counts at the two receivers in Fig.~\ref{fig:phase-switch}. Suppose instead that we translate an incident beam by a prescribed transverse impact parameter. The displacement fixes a phase across its momentum components, and without the angular selection of Section~\ref{sec:collision} lower pair harmonics can contribute in both receivers. Appendix~\ref{app:ambiguity} constructs rational amplitudes that give opposite orderings for sufficiently narrow packets, although they agree on the measured harmonics, on the ordinary pole residues and to any prescribed finite order at the real soft-pair boundaries. The additional poles of these amplitudes lie at complex momenta, so inferring the ordering from analyticity would require bounds from the BFSS Hamiltonian on both the allowed singularities and the terms regular at the ordinary poles. A direct calculation could instead bound the lower harmonics for the same beam in each receiver.

At rank four one could send a singleton onto a rank-three graviton and measure an outgoing dimer and two singletons at distinct velocities. The relevant tail is the amplitude to find an intact dimer far from the third constituent inside the incident graviton. That dimer can survive the collision, but a different pair can also bind and reach the same detector. Predicting the exclusive count requires following both contributions into the measured channel. The sequence \((3m,m)\to(2m,m,m)\) keeps the longitudinal momentum fractions fixed and probes the \((2m,m)\) tail of the incoming rank-\(3m\) graviton. For fixed packet shapes and detector openings with a nonzero leading signal, does the prediction from this tail and the long-range interaction have a relative error that vanishes at low energy uniformly in \(m\)?

\section*{Acknowledgments}
\addcontentsline{toc}{section}{Acknowledgments}
Tidal breakup estimates and the comparison of finite-angle breakup with the five-graviton Einstein tree drew on contributions from GPT-6.2 Astra; GPT-6.2 Astra and Gemini-4 Neon were used to assist with writing and editing the manuscript.

\clearpage
\appendix
\addtocontents{toc}{\protect\vspace{.45em}\protect\noindent\protect\textbf{Appendices}\protect\par}
\addtocontents{toc}{\protect\setcounter{tocdepth}{1}}

\section{The rank-two bound state at threshold}\label{app:ranktwo}

Both the density impulse and the prescribed tide deform the compact dimer. To determine how much of that deformation can emerge as a slow pair, we need the bound-state tail in the full matrix norm, a Hardy bound on the continuum, and the identification of the slow wave with the outgoing daughters. We derive all three from the radial Hamiltonian. The constants may depend on a fixed finite set of total angular types.

\subsection{The radial Hamiltonian in the dimer channel}

The ordinary radial coordinate of the physical matrix configuration is
\(\rho=(\sum_i\Tr[(X^i)^2])^{1/2}\). Conjugating by \(\rho^{13}\) in the
27 Cartesian coordinates leaves the radial measure \(\dd\rho\) and gives
\[
 H_2=-\tfrac12\partial_\rho^2+\mathcal A(\rho),\qquad
 \mathcal A(\rho)=\rho^{-2}(-\Delta_{S^{26}}/2+78)
                    +\rho^4 V_{\rm sph}+\rho B_{\rm sph}.
\]
The radial conjugation contributes \(26\cdot24/8=78\) to the angular operator. A second kinetic contribution comes from the angular wave itself, which narrows toward the commuting locus as \(\rho\) increases. Supersymmetry cancels the leading fast energy, but the radial derivative of this narrowing wave still costs energy of order \(\rho^{-2}\). Konechny obtained the leading free Hamiltonian in Cartan coordinates by a Born--Oppenheimer calculation~\cite{Konechny}. For the tail and Hardy estimates we need the coefficient in the physical radius \(\rho\).

\paragraph{Kinetic energy on the angular sphere.}
In a tube about the commuting locus write
\(X_i=x_iT_3+q_i^1T_1+q_i^2T_2\), with \(T_a=\sigma_a/\sqrt2\),
\(s=|x|\), \(n=x/s\), and \(n\cdot q^a=0\).
The sixteen real entries of \(q\) are the normal coordinates. Set
\(z=q/\rho\), \(a=1-|z|^2\), and regard the components of \(z\)
in an orthonormal frame of \(n^\perp\) as an \(8\)-by-\(2\) matrix \(Z\).
The Cartesian volume on this slice contains a factor \(2s^2\det(1-q^tq/s^2)\) from the two gauge directions. Differentiating the transverse condition in the rank-two tangent equations of Ref.~\cite[Eqs.~(A.3)--(A.5)]{QiPieces} gives, up to a common rotation of the two color axes,
\(B=0\), \(C=-\sqrt2 q\), \(E=-q^t/s\), and \(A=\sqrt2s\,1\).
The gauge factor is the determinant of the Schur complement \(A-EC\).
Changing variables gives \(\dd s\,\dd^{16}q=(\rho^{16}/\sqrt a)\dd\rho\,\dd^{16}z\). Combining this Jacobian with the gauge factor and the ordinary polar factor \(s^8\) gives the angular density
\[
 J=a^{9/2}\det M,\qquad M=1-Z^tZ/a,\qquad
 F=\log J=-11|z|^2/2+O(|z|^4)
\]
up to a constant. We use these expressions only inside a fixed tube
where \(M\) is uniformly invertible.

Let \(D_n\) differentiate at fixed components of the normal coordinates
with their orthogonal frame connection, and let \(\mathsf G\) be the two
skew-adjoint fermionic gauge generators in the omitted directions. After
flattening \(J\), the angular kinetic form including the radial scalar is
\begin{align}
 t_\rho[f]&=\frac1{2\rho^2}
 \int\!\left[(\partial_zf)^*(1-zz^t)\partial_z f
       +a^{-1}|D_n f+Z\mathcal L f|^2+|\mathcal L f|^2\right]
       \nonumber\\[-2pt]&\hspace{2em}+\int(78/\rho^2+\Phi_J)|f|^2,\nonumber\\
 \mathcal L f&=(2a)^{-1/2}M^{-1}
     [\mathsf G f+\sqrt{2/a}\,Z^tD_nf],\nonumber\\
 \rho^2\Phi_J&=\tfrac14\mathrm{div}_z[(1-zz^t)\nabla_z F]
              +\tfrac18(\nabla_z F)^t(1-zz^t)\nabla_z F .
 \label{eq:ranktwo-angularmetric}
\end{align}
The matrix \(1-zz^t\) acts on the sixteen normal coordinates and comes from the Euclidean line element in \((s,q)\). The two remaining squares arise when we express the longitudinal covector \((A-EC)^{-t}(\mathsf G-C^tD_x)\) of Ref.~\cite[Eq.~(A.5)]{QiPieces} in angular coordinates. It becomes \(\mathcal L/\rho\), leaving \((D_n+Z\mathcal L)/s\) for the slow tangential covector. Transverse frame rotations leave \(F\) invariant, so conjugating by the half-density contributes only \(\Phi_J\), whose leading term is \(-44/\rho^2\).

\paragraph{The oscillator and its inverse-square correction.}
Put \(\zeta=\rho^{3/2}z\), \(\tau=\rho^{-3/2}\), and
\(\lambda=(\theta^1-\ii\theta^2)/\sqrt2\), where the three sets of
Majoranas obey \(\{\theta^a_\alpha,\theta^b_\beta\}
=\delta^{ab}\delta_{\alpha\beta}\). Write \(\chi=\theta^3\).
The scaled fast Hamiltonian is
\[
 K_f=-\tfrac12\Delta_\zeta+|\zeta|^2+B_f,\qquad
 B_f=-\sqrt2\lambda^\dagger\gamma(n)\lambda .
\]
The fast ground state combines a Gaussian \(g\) of frequency \(\sqrt2\) with the filled determinant of the eight positive eigenspinors of \(\gamma(n)\). The two ground energies cancel. As \(n\) varies, the determinant admits a \(\spin(9)\)-equivariant unit section because its \(\spin(8)\) stabilizer has determinant one on the occupied space. In this frame the Berry one-form vanishes by the zero trace of the spin-rotation generator on that space, and the normal connection annihilates the radial Gaussian. The physical Weyl action is the gauge action on the product of this line and the slow Clifford factor, as in Ref.~\cite[Appendix A]{QiPieces}.

In scaled measure, \(\mathcal A(\rho)/\rho=K_f+\tau V_1+\tau^2 V_2
+O(\tau^3)\) on Gaussian polynomials of fixed angular type. The operators
through this order are
\begin{align}
 V_1&=\ii\sqrt2\sum_{I=1}^8
       (\zeta_I^1\theta^2-\zeta_I^2\theta^1)\gamma_I\chi ,
       \nonumber\\
 V_2&=78+\tfrac12\mathrm{div}_\zeta(\zeta\zeta^t\nabla_\zeta)-44
        -\tfrac12\Delta_n^\nabla
        +\tfrac14(\Gamma_1^2+\Gamma_2^2)
        +W_4(\zeta)-|\zeta|^4-\tfrac12|\zeta|^2 B_f .
 \label{eq:ranktwo-angularcoeff}
\end{align}
Up to a common rotation of the two color axes, the Hermitian fermionic gauge generators are
\(\Gamma_1=-\ii\sqrt2\,\theta^2\cdot\chi\) and \(\Gamma_2=\ii\sqrt2\,\theta^1\cdot\chi\). The two quartics in \eqref{eq:ranktwo-angularcoeff} come from the exact commutator potential \(s^2|q|^2+W_4(q)\), where
\(W_4(q)=|q^1|^2|q^2|^2-(q^1\cdot q^2)^2\). Expressing \(s^2|q|^2=\rho^4(|z|^2-|z|^4)\) in physical radial coordinates produces the negative quartic. Expanding the fermionic term \(s B_f=\rho\sqrt a B_f\) gives the last term of \(V_2\). The two horizontal squares in \eqref{eq:ranktwo-angularmetric} contribute the angular Laplacian and the positive gauge square at this order, since their higher terms carry at least one factor of \(z\).

We evaluate the scalar part of \(V_2\) in the fast vacuum, where the sixteen normal entries have covariance \(1/(2\sqrt2)\). Their Gaussian moments are \(\langle|\zeta|^2\rangle=8/\sqrt2\) and \(\langle|\zeta|^4\rangle=36\). Summing over the 28 unordered pairs of transverse axes gives \(\langle W_4\rangle=7\), while the vertical divergence contributes \(-\|\zeta\cdot\nabla g\|^2/2=-36\). In a unit tangent direction to \(S^8\), the derivative \(\gamma_I/2\) of the occupied projector gives the Slater determinant metric \(\Tr[(\gamma_I/2)^2]/2=2\). The eight tangent directions thus contribute eight to the kinetic energy.

The fermionic contractions give both the gauge term and the effect of \(V_1\). In each fast color \(\langle\theta^a_\alpha\theta^a_\beta\rangle=\delta_{\alpha\beta}/2\), so the gauge square has expectation four. Using \(\sum_\alpha\chi_\alpha^2=8\) and \(\gamma_I^t\gamma_I=1\) in the same contraction gives \(\langle V_1^2\rangle=32\sqrt2\) times the slow identity. The excitation created by \(V_1\) consists of one normal boson and one fast fermion of combined energy \(2\sqrt2\). Dividing by this excitation energy in second-order perturbation theory contributes \(-16\) to the ground energy. Together with the orbital kinetic energy of a degree-\(l\) harmonic, the angular coefficient is
\[
 \tfrac12 l(l+7)
  +(78-36-44)+(8+4)+(7-36+32)-16
 =\tfrac12 l(l+7)-3 .
\]

\paragraph{The corrected angular wave and its radial energy.}
Let \(P_f\) project onto the ground space of \(K_f\), including the entire
slow spin space, and put \(Q_f=1-P_f\). For each ground angular column
\(Z_0\) add \(\tau Z_1+\tau^2Z_2\), where
\[
 Z_1=-K_{f,Q}^{-1}Q_fV_1Z_0,\qquad
 Z_2=-K_{f,Q}^{-1}Q_f(V_2Z_0+V_1Z_1).
\]
The gap \(\sqrt2\) of \(K_f\) on \(Q_f\) makes the inverse well defined, and the number operator preserves the finite Gaussian-polynomial spaces in which we construct these columns. In a fixed smaller tube the coefficients omitted from \eqref{eq:ranktwo-angularcoeff} have bounded Taylor remainders. Each additional power of \(z\) gives \(\tau\zeta\), and the finitely many \(D_n\) derivatives act on smooth angular coefficients. We cut off at fixed \(|z|\) after applying the inverse, so the cutoff error and its derivatives are exponentially small in \(\rho^3\). Restoring the factor of \(\rho\) bounds the residual by \(C\rho\tau^3=C\rho^{-7/2}\), with one extra inverse power per radial derivative.

Within a fixed finite sum of total \(\spin(9)\) representations we retain every allowed ground multiple. There are only finitely many, since the slow spin module is finite dimensional and a scalar orbital harmonic has highest weight \(l\) in its first component. After orthogonalizing the columns we choose parallel gauge for their radial connection, writing \(\Phi\) for the resulting frame and \(\Phi_0\) for its normalized ground part. The ground radial connection vanishes, and the first correction has odd boson parity. The remaining connection is therefore \(O(\rho^{-4})\), so parallel transport from infinity changes the frame by \(O(\rho^{-3})\).

The radial derivative still has a component perpendicular to the frame. At fixed \(z\) it differentiates the leading Gaussian to \((3/2\rho)(8-\sqrt2|\zeta|^2)g_\rho\). Since the variance of \(\sqrt2|\zeta|^2\) is eight, \(\Phi'^*\Phi'=18\rho^{-2}\one+O(\rho^{-7/2})\). Half of this squared norm adds \(9\rho^{-2}\) to the angular energy. Acting on \(\Phi u\) with \(-\partial_\rho^2/2+\mathcal A\) gives
\begin{align}
 \Phi^*H_2\Phi&=h_l+O(\rho^{-7/2}),&
 h_l&=-\tfrac12\partial_\rho^2+
       [6+l(l+7)/2]\rho^{-2},\nonumber\\
 Q_\perp H_2\Phi&=a_1\partial_\rho+a_0,&
 a_1&=-Q_\perp \Phi',\quad a_0=Q_\perp (\mathcal A\Phi-\Phi''/2),
 \label{eq:radial}\\
 (\|a_1\|,\|a_0\|)&=(O(\rho^{-1}),O(\rho^{-2})),&
 \|\Phi-\Phi_0\|&=O(\rho^{-3/2}).\nonumber
\end{align}
Here \(Q_\perp=1-\Phi\Phi^*\). The first line is diagonal over the allowed orbital degrees \(l\) up
to the stated finite matrix error. Derivatives of its error and of
\(a_0,a_1\) gain an inverse radius. The physical normal width is
\(O(\rho^{-1/2})\), hence \(\rho-s=O(\rho^{-2})\) in oscillator norm.
The relative change in the density and Gaussian on replacing \(\rho\)
by \(s\) is \(O(\rho^{-3})\). These estimates identify the leading polar
column with the Cartesian channel insertion on smooth dilated data.

\paragraph{The rest of the angular spectrum.}
It remains to control an arbitrary section orthogonal to \(\Phi\).
In a fixed tube \(|z|<\delta\), drop the nonnegative horizontal squares
in \eqref{eq:ranktwo-angularmetric}. Denote by \(H_b\) the unscaled
bosonic normal oscillator and by \(H_f=\rho K_f\) the full one.
Compared with \(H_f\), the loss in the vertical kinetic energy and
quadratic potential is at most \(C\delta^2 H_b\).
The longitudinal fermion correction has norm \(C\rho|z|^2\), and
the mixed one is bounded by
\(C\rho |z|\le\epsilon\rho^4|z|^2+C_\epsilon\rho^{-2}\).
The density potential costs \(C_\delta\rho^{-2}\).
Since \(H_f\ge\sqrt2\rho\) on the fast complement there and
\(H_b\le H_f+8\sqrt2\rho\), the total loss can be absorbed on that
complement by choosing \(\delta,\epsilon\) small and \(\rho\) large.

A smooth squared partition of unity compares the tube estimate with the exterior of the tube. We take its inner function to be the cutoff in \(\Phi_0\). For \(v\perp\Phi_0\), the ground projection of the inner piece vanishes, since its coefficients are precisely the inner products of \(v\) with the cut columns in the allowed angular types. On the outer piece, the three squared singular values \(\lambda_i\) of the unit matrix coordinate sum to one and give \(V_{\rm sph}=\sum_{i<j}\lambda_i\lambda_j\ge c_\delta>0\). The quartic energy there dominates the fermionic term of order \(\rho\), while localizing the angular kinetic energy costs only \(O(\rho^{-2})\).

These two estimates give a gap perpendicular to the bare frame. For a vector orthogonal to the corrected \(\Phi\), the projection on the bare frame costs \(O(\rho^{-2})\) in the angular energy bound, since \(\mathcal A\Phi_0=O(\rho^{-1/2})\) and \(\Phi-\Phi_0=O(\rho^{-3/2})\). Including the radial kinetic energy gives
\[
 q_2[v]\ge c\|\rho^{1/2}v\|^2+\tfrac12\|v'\|^2
 \qquad (v\perp\Phi\text{ pointwise in the exterior}).
\]
Here \(q_2\) is the closed quadratic form of \(H_2\).
The identities first hold on smooth sections of compact radial support.
The smooth finite frame has bounded derivatives there and finite angular
energy, so the estimate extends to the exterior form domain by closure.

\subsection{Tail extraction and the global Hardy estimate}\label{app:tail}

In a rotational singlet, only the orbital harmonic \(l=2\) can couple to the slow spin representation \(\mathbf{44}\oplus\mathbf{84}\oplus\mathbf{128}\) to give a scalar. The resulting angular section \(Q\) in \eqref{eq:tail} also appears in the formal large-distance analysis of Fr\"ohlich et al.~\cite{FGHHY}. For a transition amplitude we must bound the error in this asymptotic description in the full matrix Hilbert space. In the exterior form the gap on the complement allows us to absorb the cross term from \eqref{eq:radial} by Cauchy's inequality at a cost \(C\rho^{-3}|u'|^2+C\rho^{-5}|u|^2\). After absorbing this cost, the singlet has radial potential \(15\rho^{-2}+O(\rho^{-7/2})\) and kinetic coefficient \(1/2-O(\rho^{-3})\).

The radial potential is strong enough to give the zero mode a fourth moment. For a capped weight \(w\) growing as \(\rho^5\) beyond a fixed interior switch, the zero-energy equation gives \(q_2[w b_2]=\||\nabla w|b_2\|^2/2\). The cost \(5^2/2\) of differentiating the weight is strictly below the potential coefficient \(15\), leaving room for the switch. Removing the cap proves \(\langle\rho\rangle^4 b_2\in L^2\).

Write \(\|f\|_j=\|\rho^j f\|_{L^2(\dd\rho)}\) in the exterior. With this fourth moment on the right, the same identity controls the ground-channel derivative, \(\|u'\|_5<\infty\). It follows from the coefficient bounds in \eqref{eq:radial} that the source in the complementary equation \(H_\perp v=-(a_1\partial_\rho+a_0)u\) has finite norm with weight \(\rho^6\). We test this equation against \(w^2v\), now with a capped weight tending to \(\rho^{13/2}\). Half the growing gap absorbs the source by Cauchy's inequality, and the \(O(\rho^{-2})\) cost of the weight's logarithmic derivative can also be absorbed. Thus \(\|v\|_7+\|v'\|_{13/2}<\infty\), which controls the error \(F\) in the low equation \(h_2^{\rm rad}u=F\), \(h_2^{\rm rad}=-\partial_\rho^2/2+15/\rho^2\). Explicitly,
\[
 F=-O(\rho^{-7/2})u-(a_1\partial_\rho+a_0)^*v .
\]
The adjoint differentiates both \(a_1\) and \(v\). Their weighted bounds give \(\|F\|_{15/2}<\infty\).

The two zero-energy radial solutions are \(\rho^{-5}\) and \(\rho^6\). A particular solution is
\[
 -\frac{2}{11}\rho^{-5}\int_\rho^\infty t^6F(t)\dd t
 +\frac{2}{11}\rho^6\int_\rho^\infty t^{-5}F(t)\dd t .
\]
For \(m>9/2\) the particular solution has norm at weight \(m\) bounded by \(C_m\|F\|_{m+2}\) because the substitution \(t=\rho e^\xi\) gives integrable exponential kernels of rates \(m-9/2\) and \(m+13/2\) on \(\xi>0\). Taking \(m=5\) controls the remainder, while square integrability excludes the growing homogeneous solution, leaving a multiple of \(\rho^{-5}\Phi_0\) with a remainder of finite fifth moment. Returning to nine-dimensional measure gives the annular limit and shell bound in \eqref{eq:T}. The decaying solution still has a free coefficient, which we now relate to the pole used in Section~\ref{sec:particle}.

For that comparison extend the exterior slow wave smoothly through a fixed inner ball, preserving its tensor transformation under rotations. Its difference from an exterior cutoff of \(A_{11}a\) has finite fifth moment in \(L^2(\R^9)\), so it lies in \(L^1\) by Cauchy--Schwarz. Its Fourier transform is continuous and its value at zero is an invariant traceless symmetric tensor, hence zero. Replacing the cutoff tail by the traceless distributional Hessian of the Newton kernel changes the Fourier transform by a smooth function with the same zero at the origin. The leading directional limit of the transform is consequently
\[
  \widetilde\varphi_{ij}(p)=-\frac{|S^8|}{9}\,A_{11}
                 Q_{ij}(\widehat p)+o(1).
\]

For the amputation we identify the free radius \(s=|x|\) with the parameter \(\rho\) of the normalized radial frame. In this comparison the exterior wave is \(s^{-4}u(s)Q(\hat x)\) up to the fixed angular normalization. The radii in the physical chart differ by \(O(\rho^{-2})\) in the normal vacuum, so the frame bounds following \eqref{eq:radial} and the weighted remainder give the same leading tail in the two identifications.

The corresponding exterior source is \(-h\varphi=-s^{-4}F(s)Q(\hat x)\) with the same angular normalization. It has finite absolute second spatial moment, since \(\|F\|_{15/2}<\infty\) implies \(\int^\infty s^6 |F(s)|\dd s<\infty\). Its transform thus has a quadratic Taylor coefficient at real momentum zero. A smooth change of the interior extension adds \(p^2\) times a smooth transform vanishing at zero in this spin sector, so this coefficient is independent of the extension. It is the polynomial coefficient we compare with the quadratic vertex from complex mass-shell factorization in Refs.~\cite{MSY,SZ}.

\paragraph{The compact part of the dimer.}
For each finite angular type the smallest diagonal coefficient in \eqref{eq:radial} is at least six. Beyond a sufficiently large radius we therefore have \(q_2[\xi]\ge3\|\rho^{-1}\xi\|^2+c\|\rho^{1/2}(1-\Phi\Phi^*)\xi\|^2\). Suppose the weighted bound failed globally on the orthogonal complement of the zero eigenspace. We could then choose vectors of unit \(\|\langle\rho\rangle^{-1}\cdot\|\) norm with energy tending to zero. A radial partition with a fixed interior switch bounds their exterior weighted norms by the energy and a fixed local norm. Some weighted norm must remain in the interior, where elliptic compactness gives a nonzero local limit. By Cauchy--Schwarz in the nonnegative form this limit solves the zero-energy equation weakly.

So far the limit lies in \(L^2_{-1}\). Testing its equation with an exterior weight tending to \(\rho\), for instance \(\rho/(1+\delta\rho)^2\), promotes it to \(L^2\) because the exterior Hardy coefficient exceeds the weight cost \(1/2\). At fixed \(\delta\) we may remove the outer cutoff using \(L^2_{-1}\), and the compact shell errors remain bounded as \(\delta\downarrow0\). The normalizable kernel has finite first moment, so its orthogonality to the sequence passes to the limit. The contradiction proves the global reduced Hardy inequality. In the quadrupole sector it holds on the entire space, since the unique normalizable zero state is a singlet~\cite{Zero}.

\subsection{Momenta and commutators on a dimer shell}\label{app:shell-words}

A distant projectile couples to the internal momenta and commutators of the dimer. Their norms on a state can be much smaller than their supremum on its supporting shell. The positive bosonic Hamiltonian controls both kinds of insertion, including on the deformed states that enter the scattering calculation.

\begin{lem}\label{lem:shell-words}
Let \(p_i=-\ii\partial_i\) denote the Cartesian internal momenta and \(F_A\) the real components of the matrix commutators divided by \(\ii\). Write \(U_j\) for any product of \(j\) such factors, in their stated order, and \(U_0=1\). Take two concentric shells about \(\rho=d\), \(d\ge1\), with a fixed buffer between their relative widths. Throughout the larger shell suppose \(H_2u=f\), with \(\|u\|\le A_d\) and \(\|U_jf\|\le C_j d^{1+j/2}A_d\) for \(0\le j<h\). On the smaller shell,
\[
                   \|U_h u\|\le C_h d^{h/2} A_d .
\]
The constant may depend on the two relative widths and on \(h\).
\end{lem}

\begin{proof}
Write \(H_2=H_{\rm b}+B_{\rm f}\), with \(H_{\rm b}=p^2/2+\sum_A c_AF_A^2\), \(c_A>0\), and \(B_{\rm f}\) linear in the coordinates. A commutator with one factor can be computed before passing to the gauge quotient,
\[
 [H_{\rm b},p_i]=2\ii\sum_A c_A F_A\partial_iF_A,\qquad
 [H_{\rm b},F_A]=-\ii\sum_i(\partial_iF_A)p_i-\tfrac12\Delta F_A .
\]
Each first derivative of \(F_A\) is linear in the coordinates and hence \(O(d)\) on the shell. Passing another momentum through this coefficient leaves a constant and removes one factor from the product. The same counting applies when we move \(B_{\rm f}\) left through a product. Assuming the bounds through order \(j\), we thus obtain \(\|H_{\rm b}U_j u\|\le C d^{1+j/2} A_d\) on the current shell, with \(U_j f\) controlled by the forcing hypothesis.

To gain one more factor, let \(\chi\) be a real cutoff equal to one on the next smaller shell, with \(|\nabla\chi|\le C/d\). Testing the equation on \(\chi^2U_j u\) bounds the positive form of \(H_{\rm b}\) on \(\chi U_j u\) by \(C d^{j+1}A_d^2\), including the localization cost \(\||\nabla\chi|U_j u\|^2/2\). The squares in this form control each possible additional momentum or commutator on the smaller shell. Iteration through \(h\) nested cutoffs gives the claimed order. We work in the Cartesian form on all color and fermion components, since individual factors can leave the physical space. Interior elliptic regularity, or smoothing on a slightly larger shell, justifies these tests for a distributional solution with the stated forcing norms.
\end{proof}

For the bound state the forcing vanishes and Eq.~\eqref{eq:T} gives \(A_d=C d^{-9/2}\). The inhomogeneous applications in the collision proofs require a separate estimate of their forcing on the larger shell.

\subsection{Identifying the slow pairs at infinity}

To compare the vacuum insertion \(J\) with the outgoing wave operator \(\Omega\) in Eq.~\eqref{eq:C}, we first restrict the matrix evolution to the energy band of the dilated free packet. For a finite set of total angular types, write \(\Pi_k=\one_{(0,C k^2]}(H_2)\) for the corresponding energy projection. The global reduced Hardy bound gives \(\|\langle\rho\rangle^{-1}\Pi_k\|=O(k)\). The same bound controls the errors from a fixed radial switch by \(O(k^2)\) in the quadratic form, so the exterior gap gives
\[
 \|\one_{\rho>R_0}\rho^{1/2}(1-\Phi\Phi^*)\Pi_k\|\le C' k .
\]

Consider a smooth free packet with energy below \(C\), finitely many angular types, and momentum in an annulus away from zero. After inserting its dilate into the radially switched frame, we apply \(\Pi_k\) to the error in the comparison evolution and integrate from time zero to the outgoing endpoint. The low diagonal in \eqref{eq:radial} contributes a weight \(\rho^{-7/2}\). For the off-diagonal term the projected gap bound gives \(C k(\rho^{-3/2}|\partial_\rho u|+\rho^{-5/2}|u|)\) in norm, including the derivative of the radial Jacobian in Euclidean coordinates. Derivatives of the switch are confined to a fixed shell. For a Euclidean packet \(g\) as above and \(1<\alpha<9/2\), the time integral of each exterior weight scales according to
\[
 \int_0^\infty\||x|^{-\alpha}e^{-\ii h t}D_k g\|\dd t
 =k^{\alpha-2}\int_0^\infty\||x|^{-\alpha}e^{-\ii h\tau}g\|\dd\tau .
\]
Local square integrability of the weight controls the integral at finite time. At large time the momentum support stays away from zero, so integration by parts gives rapid decay inside a small velocity cone, while the exterior weight gains \(\tau^{-\alpha}\). The time integral on the right is therefore finite. Each spatial derivative on the dilated packet supplies a factor \(k\), so every exterior contribution integrates to \(O(k^{3/2})\) and the compact-switch errors also tend to zero.

For each fixed \(k\), the radial frame agrees asymptotically with the usual channel identification, giving the outgoing endpoint \(\Omega D_k g\). On the dilated initial data we may replace \(\Phi\) by \(J\) using the \(O(\rho^{-3/2})\) frame difference and the vacuum width. We have thus shown \(\Pi_k JD_k g-\Omega D_k g\to0\). Since \(\Omega D_k g\) already lies in \(\Pi_k\), this fixes its inner product with \(JD_k g\). The two unprojected norms tend to \(\|g\|\), so the unprojected difference also converges to zero in norm. Density gives \eqref{eq:C}.

\section{Response to an external field}\label{app:external}

\subsection{The density source in a low-energy band}\label{app:density}

On a compact set the density insertion in \eqref{eq:density-source} starts at order \(k^2\), so its full norm gives too little decay for Theorem~\ref{th:density}. Only the portion at energies of order \(k^2\) can reach the measured band. We use the radial estimates of Appendix~\ref{app:ranktwo} on the finite rotation types of the constant, quadratic and quartic terms and bound the higher-order remainder directly in norm.

\subsubsection{The cost of projecting the inner source onto the continuum}

Write \(H=H_2\), \(W=\langle\rho\rangle\) and \(P_b=|b_2\rangle\langle b_2|\). Let \(\Pi_k=\one_{(0,Ck^2]}(H)\), with \(C\) larger than the maximum scaled relative energy in the measured band. For any fixed finite sum of angular types, including the singlet, we claim
\begin{equation}
 \|\Pi_k f\|\le C_\sigma k^{2+\sigma}\|W^{2+\sigma} f\|,
 \qquad \tfrac12<\sigma<1 .
 \label{eq:density-spectral}
\end{equation}
The constants may depend on the finite sum and on \(C\). The singlet matters here because the trace part of the quadratic term in the density can overlap the bound state. Raising that one eigenvalue removes the obstruction to a Hardy bound. With \(\widehat H=H+P_b\), we apply the reduced estimate of Appendix~\ref{app:ranktwo} to \((1-P_b)u\) and estimate \(P_bu\) separately. The resulting form bound \(\widehat H\ge cW^{-2}\) on the chosen types gives, by the resolvent equation, \(\|W^{-1}u\|\le C\|Wf\|\) for \(u=(\widehat H+\lambda)^{-1}f\), \(\lambda>0\).

To gain the additional powers of \(W\), we use the stronger exterior bound \(3\rho^{-2}\) for the local Hamiltonian \(H\), from \eqref{eq:radial} and the normal gap. Take a real radial weight \(w\) equal to \(\rho^{1+\sigma}(1+\epsilon\rho)^{-2-2\sigma}\) outside a fixed ball and switched off inside. Integration by parts in the Cartesian matrix coordinates gives
\begin{equation}
 q_2[wu]+\lambda\|wu\|^2
 =\Re\langle w^2u,f-P_bu\rangle
       +\tfrac12\||\nabla w|u\|^2 .
 \label{eq:density-localization}
\end{equation}
The derivatives on the fixed switch cost \(O(\|W^{-1}u\|^2)\). Outside it the logarithmic derivative has magnitude at most \((1+\sigma)/\rho\), and \((1+\sigma)^2/2<3\), so the exterior form absorbs the last term with room to spare. The two source terms are bounded by a constant times \(\|\rho^{-1}wu\|\) times
\[
 \|W^{2+\sigma}f\|
 +|\langle b_2,u\rangle|\,\|W^{2+\sigma}b_2\| .
\]
The second source term is controlled because \(\|W^{2+\sigma}b_2\|\) is finite by \eqref{eq:T} and \(\langle b_2,u\rangle=(1+\lambda)^{-1}\langle b_2,f\rangle\). For fixed \(\epsilon\) both \(w\) and its derivative decay at infinity, so the computation is justified with bounded smooth weights and an outer cutoff in the form domain. Removing the cap and adding the bounded interior gives \(\|W^\sigma u\|\le C_\sigma\|W^{2+\sigma}f\|\) uniformly in \(\lambda\).

Inverse form ordering followed by the L\"owner--Heinz inequality for powers \(0<\sigma<1\) gives
\(\|\widehat H^{-\sigma/2}v\|\le C_\sigma\|W^\sigma v\|\).
Applying this bound to the massive resolvent of \(f\) and sending \(\lambda\downarrow0\) in its spectral representation gives
\(\|\widehat H^{-1-\sigma/2}f\|\le C_\sigma\|W^{2+\sigma}f\|\).
For \(Ck^2<1\) the spectral projections of \(H\) and \(\widehat H\) on \((0,Ck^2]\) coincide. Restricting the last bound to this interval proves \eqref{eq:density-spectral}.

Choose a radial cutoff \(\chi_\delta\), equal to one at \(k\rho\le\delta\) and zero at \(k\rho\ge2\delta\), with \(0<\delta<1/4\). The eigenvalues of \(d\cdot X\) are opposite at every configuration. Its trace exponential minus two thus has only even powers, and on the support of \(\chi_\delta\) the remainder after its quadratic and quartic terms is \(O_d((k\rho)^6)\). Write \(f_j\) for the product of the degree-\(j\) term, the cutoff, and \(b_2\). Since \(b_2\) is a rotation singlet and \(d\) is a vector, the rotations of \(f_j\) span a quotient of the finite symmetric tensor power of degree \(j\). All radial cutoffs preserve these representations.

On each dyadic shell \(\rho\asymp R\ge1\), the bound-state norm is at most \(C R^{-9/2}\) by \eqref{eq:T}. Since \(j+2+\sigma-9/2>0\) for \(j=2,4\), the largest shell inside the cutoff gives the bound
\begin{equation}
 \|W^{2+\sigma} f_j\|
 \le C k^j\big[1+(\delta/k)^{j+2+\sigma-9/2}\big].
 \label{eq:density-taylor}
\end{equation}
The Taylor remainder has ordinary norm at most \(C(k^6+k^{9/2}\delta^{3/2})\) on the same shells, which permits us to keep all of its rotation types. Multiplying \eqref{eq:density-taylor} by the spectral factor in \eqref{eq:density-spectral} now gives
\begin{equation}
 \limsup_{k\downarrow0}k^{-9/2}
    \|\Pi_k\chi_\delta M(kd)b_2\|
 \le C_d\big(\delta^{\sigma-1/2}+\delta^{3/2}\big).
 \label{eq:density-inner}
\end{equation}
The least gain comes from the quadratic term, whose contribution vanishes with the inner radius because \(\sigma-1/2>0\).

\subsubsection{From a separated pair to the emitted wave}

At the opposite end, \(\|M(kd)\|\le4\) pointwise. The shells with \(k\rho>L\) therefore have total norm \(O(k^{9/2}L^{-9/2})\) for \(L>2\). On the remaining annulus let \(\chi_{\delta,L}\) be a smooth cutoff completing the two end cutoffs to one. Define the fixed relative wave
\begin{equation}
 u_{\delta,L}(z)=
 \chi_{\delta,L}(|z|)\,2[\cos(d_*\cdot z)-1]\,
 A_{11}|z|^{-9}Q(\hat z),
 \qquad z=kx .
 \label{eq:density-annulus}
\end{equation}
Here the unscaled physical cutoff is \(\chi_{\delta,L}(k\rho)\). Equations~\eqref{eq:T} and \eqref{eq:C} use the same normalized embedding \(J\) of a free pair. For fixed \(\delta,L\), they give
\begin{equation}
 \chi_{\delta,L}(k\rho)M(kd)b_2
   = k^{9/2}J D_k u_{\delta,L}+o_{\delta,L}(k^{9/2})
      \quad\text{in physical norm}.
 \label{eq:density-identify}
\end{equation}
Two errors enter this identification. In the normalized oscillator the root mean square displacement from the commuting pair is \(O(|x|^{-1/2})\). Duhamel's formula for the matrix exponentials bounds the error of the commuting phases by \(C_d k\) times this displacement. The same displacement bounds \(\rho-|x|\), so a smooth cutoff at \(k\rho\) has the same limit as the cutoff at \(k|x|\). Both errors multiply a bound-state shell of norm \(O_{\delta,L}(k^{9/2})\), where the faster-decaying part of the dimer has smaller norm.

By \eqref{eq:C} we can replace \(J D_k u_{\delta,L}\) with \(\Omega D_k u_{\delta,L}\) in \eqref{eq:density-identify} at its stated accuracy. Applying \(\Omega^\dagger\), undoing the unitary dilation \(D_k\), and dividing by \(k^{9/2}\) leaves \(u_{\delta,L}+o_{\delta,L}(1)\). In momentum space these operations give exactly the coefficient on the left of \eqref{eq:density-wave}. Intertwining with the free energy bounds the contribution of the compact region on the measured band by \eqref{eq:density-inner}.

For the cutoff removal in the Fourier transform of \eqref{eq:density-annulus}, the two ends require different norms. Beyond \(L\) the position-space tail has \(L^2\) norm \(O(L^{-9/2})\). Near zero the quadratic zero of the cosine difference makes the omitted wave \(O(|z|^{-7})\). Its \(L^1\) norm is \(O(\delta^2)\), hence its Fourier transform is uniformly \(O(\delta^2)\) on the measured band of finite volume. We may thus take \(k\downarrow0\) with \(\delta,L\) fixed before sending \(\delta\downarrow0\) and \(L\to\infty\).

In the convention of Section~\ref{sec:particle}, the distributional Fourier transform of \(A_{11}|z|^{-9}Q(\hat z)\) is \(-2g_3Q(\hat p)\). The cosine difference annihilates any contact term proportional to \(\delta_0(z)\) and takes this transform into the second difference of \eqref{eq:density-wave}. The cutoff bounds establish convergence in norm over the entire measured band.

\subsection{Evolution through one tidal pulse}\label{app:wave}

Write \(A=H_2/k^2\), \(G=(1+A)^{-1}\), \(Z=k\rho\) and \(B_s=k^2 F_{K(s)}\). The tidal potential in the scaled generator \(A+B_s\) can have either sign. We control the evolution with the positive form \(1+D^2+Z^2\), where \(D\) is one physical self-adjoint supercharge divided by \(k\), normalized by \(D^2=A\). Only its derivative part, a constant Clifford contraction of \(-\ii\nabla/k\), contributes to commutators with scalar coordinate multipliers. In particular, \([D,B_s]\) and \([D,Z^2]\) are multipliers bounded by \(C Z\) on the pulse interval, so the rate of change of the comparison energy along a regularized solution is bounded by a constant times that energy.

The comparison form defines an operator with compact resolvent by local compactness and confinement at infinity. Its finite-rank spectral projections give regularized generators that conserve norm and satisfy the same energy bound. A weak limit lies in the form domain with time derivative in its dual, since the generator is bounded between these spaces. The form-domain norm identity then gives conservation of the Hilbert norm and uniqueness. Reversal of time and density extend this evolution to a unitary propagator.

\subsubsection{Propagation of a fixed annular source}

Intertwining by \(\Omega\) and \eqref{eq:C} give \(GJD_k f-JD_k(1+h)^{-1}f\to0\) for each fixed \(f\). For \(g\) smooth and compactly supported away from the origin choose a radial cutoff \(\eta(Z)\) equal to one on a slightly larger annulus and set
\[
 {\cal J}_k g=G\eta(Z) JD_k(1+h)g .
\]
The resolvent identity gives both \({\cal J}_kg-JD_k g\to0\) and \(A{\cal J}_k g-JD_k hg\to0\) in norm. It remains to compare the tidal terms, \(B_s{\cal J}_kg-JD_k V(s)g\to0\). On bounded sets in \(Z\), the multiplier \(B_s\) is bounded, so we can replace \({\cal J}_kg\) by \(JD_k g\), on which the narrowing normal vacuum yields \(V(s)\). For the unbounded part of the quadratic multiplier we use the scalar localization identity
\[
 q_2[w u]+k^2\|w u\|^2
 =\Re\langle w^2u,(H_2+k^2)u\rangle+\tfrac12\||\nabla w|u\|^2 .
\]
For \(u={\cal J}_k g\), its source has bounded \(Z\) support. Take a capped \(w=\exp(\epsilon Z)\) outside that support. Since \(|\nabla Z|=k\), positivity of \(q_2\) absorbs the last term for small fixed \(\epsilon\). The resulting uniform exponential bound suffices for multiplication by \(Z^2\).

For a Schwartz solution \(g(s)\) of the limiting quadratic evolution, use fixed smooth cutoffs near zero and infinity and apply this comparison to the cut-off trajectory and its time derivative. The time-dependent family on a bounded interval is compact in each Schwartz seminorm. The inner cutoff in \(h\) costs \(O(\delta^{9/2-2})\) in norm at radius \(\delta\), and the outer error tends to zero by Schwartz decay. Quadratic evolution preserves these seminorm bounds on every finite time interval, including a focus. Duhamel's formula, followed by removal of both cutoffs and density, proves convergence of the propagators on identified fixed data. The same argument under the time integral applies to the middle annulus of the source in Theorem~\ref{th:pulse}.

\subsubsection{Why the compact source leaves a smaller outgoing wave}

It suffices by linearity of the source to consider one component \(v(s)F_T b_2\), keeping the full drive \(B_s\) in the propagator. Let \(W=\langle\rho\rangle\). Two consequences of the Hardy bounds are
\begin{equation}
 \|W^\sigma(H_2+\lambda)^{-1} f\|\le C\|W^{2+\sigma} f\|,\qquad
 \|H_2^{-1-\sigma/2}f\|\le C\|W^{2+\sigma}f\| ,
 \label{eq:massiveHardy}
\end{equation}
on the quadrupole sector, uniformly for \(\lambda>0\) in the first estimate. In this sector \(P_b=0\), so the weighted resolvent and fractional inverse bounds established after Eq.~\eqref{eq:density-localization} apply directly to \(H_2\).

Put \(\phi=k^2\chi(Z/\delta)F_T b_2\), with \(\chi\) supported within twice the unit ball. The shell estimate gives \(\|\one_{\rho\sim R}F_Tb_2\|\le C R^{-5/2}\). Dyadic summation up to \(2\delta/k\) therefore gives
\[
 \|W^{2+\sigma}\phi\|\le C k^2[1+(\delta/k)^{\sigma-1/2}].
\]
Since \(G=k^2(H_2+k^2)^{-1}\), \eqref{eq:massiveHardy} and the scalar bound \((1+x)^{-2}\le x^{-1-\sigma/2}\) imply
\begin{equation}
 \|G^2\phi\|+\|Z^\sigma G\phi\|\le C e_k,\qquad
 e_k=k^{9/2}\delta^{\sigma-1/2}+k^{4+\sigma}.
 \label{eq:ek}
\end{equation}
The quadratic tidal interaction requires the stronger moments \(\|Z^2G\phi\|+\|Z^2G^2\phi\|\le C e_k\). Equation~\eqref{eq:ek} suffices for \(Z\le1\). For \(Z>1\), choose \(\delta<1/8\) and switch on the exponential weight above between \(Z=1/2\) and \(Z=1\). The exterior equation for \(G\phi\) has no source, and its norm on the switch is \(O(e_k)\), giving the same bound in the exponentially weighted exterior norm. The exterior source for \(G^2\phi\) is \(k^2G\phi\). Using the bound just obtained at a smaller exponential rate gives the second quadratic moment.

A first resolvent follows the compact deformation while the source \(v\phi\) is on. A second compensates for the time dependence of \(v\) in the approximate solution
\[
 \zeta(s)=-vG\phi-(v+\ii v')G^2\phi .
\]
Both coefficients vanish before and after the pulse. Using \(AG=1-G\), we find that the residual \((\ii\partial_s-A-B_s)\zeta-v\phi\) equals
\[
 -(v+2\ii v'-v'')G^2\phi+vB_sG\phi+(v+\ii v')B_sG^2\phi .
\]
The integrated norm of the residual is \(O(e_k)\) by \eqref{eq:ek} and the quadratic moments. Since \(\zeta\) vanishes at switch-off, unitarity bounds the actual exit wave due to the compact source by \(O(e_k)\), even when the virtual deformation was larger during the pulse.

The same estimate gives a meaning to the singular free source in Eq.~\eqref{eq:uk}. In the preceding argument we can take \(k=1\), \(H_2=h\) and the homogeneous weight \(W=|y|\). The nine-dimensional free Hardy constant is \(49/8\) for \(h\), so the weighted proof can be made on all radii, first with inner and outer truncations. For a source restricted to \(\epsilon<|y|<2\delta\), the norm \(\||y|^{2+\sigma}V(s)a\|\) is \(O(\delta^{\sigma-1/2})\) uniformly in \(\epsilon\). The two-resolvent deformation then gives a Cauchy bound of this size for the outgoing waves in \eqref{eq:uk}. In distributions the same limit is the ordinary integral there, since \(V(s)a=O(|y|^{-7})\) is locally integrable in nine dimensions.

\subsection{The cubic vertex on the plane-wave background}\label{app:gravity-check}

We can check one spin component of the emitted wave directly against the cubic graviton amplitude. Take a parent with polarization \(w_0^{\otimes2}\), \(w_0=(e_3+\ii e_4)/\sqrt2\), and project onto the normalized symmetric daughter pair with polarizations \(w_0^{\otimes2},\bar z^{\otimes2}\), where \(z=(e_5+\ii e_6)/\sqrt2\). Up to a common phase the projection of \(Q(n)\) onto these polarizations is
\begin{equation}
 W(n)=\frac{\sqrt2}{4}(z\cdot n)^2 ,
 \label{eq:spinW}
\end{equation}
where the numerical factor follows by grading the eight complex fermion creators under rotations in the \(w_0\)-plane. The highest-charge graviton is the vacuum, while a traceless tensor with both indices in spectator directions has four creators. Under the equal-mass change from center and relative fermions to daughter fermions, each relative creator has coefficient \(-1/\sqrt2\) on the second daughter. Leaving the first daughter in its vacuum gives \(z^tQ(n)z/4=(z\cdot n)^2/4\), since \(z^tz=0\). Symmetrizing the two orthogonal assignments gives the remaining factor \(\sqrt2\). We use a longitudinal period \(2\pi R_-\) and define the length \(\ell\) by \(G_{11}=2\pi^4\ell^9\).

Adamo, Casali, Mason and Nekovar derived the cubic graviton vertex and the graviton modes on vacuum sandwich waves~\cite[Secs.~3.3 and 4.3]{ACMN}. For a field confined to the \(12\)-plane, both \(w_0\) and \(\bar z\) lie in spectator directions. The shear term of each external graviton mode then drops out of this contraction, and the spatial derivatives in the vertex act along spectators. The local light-front cubic consequently has symbol proportional to \((z\cdot p)^2\) in relative momentum \(p\).

For daughter fractions \(\xi,1-\xi\), the only nonzero transverse polarization product is \(w_0\cdot\bar w_0=1\), and contracting the remaining momentum with the lift of \(z\) gives \(z\cdot p/(1-\xi)\). The normalization follows from the forward stress-tensor matrix element \(2k_\mu k_\nu\) of a transmitted hard polarization. With \(\kappa_g^2=32\pi G_{11}\), the Einstein coupling \(-\kappa_g h^{\mu\nu}T_{\mu\nu}/2\) assigns \(\kappa_g(e\cdot k)^2\) to the remaining polarization \(e\otimes e\), up to the common vertex phase. In our contraction this gives \(\kappa_g(z\cdot p)^2/(1-\xi)^2\).

The mass-weighted center motion factors out of both the free and tidal terms. At equal shares the reduced longitudinal mass is \(\mu=1/(2R_-)\). In the physical relative displacement \(Y=\sqrt2\,\ell x\) and time \(u=\ell^2t/R_-\), its Hamiltonian is \(-\Delta_Y/(2\mu)+\mu Y^t {\cal H}(u)Y/2\). Taking \({\cal H}(u)=(R_-/\ell^2)^2 k^4 K(k^2R_-u/\ell^2)\) and using \(s=k^2t,\ y=kx\) gives exactly \(h+V(s)\) in \eqref{eq:driven}. The parent and daughter center have the same total mass and the same quadratic propagator, so this comparison is entirely in their relative coordinate.

For a general trace-free profile the measured polarizations can also have components in a direction with shear. In the transverse light-front gauge \(h_{v\mu}=0\), the transverse field \(h_{ij}=e_i e_j\Phi\) is obtained from a scalar plane-wave solution. The divergence constraints determine \(h_{ui}\) by one transverse derivative divided by \(\partial_v\), and \(h_{uu}\) by two such derivatives divided by \(\partial_v^2\). Nonzero longitudinal momentum makes these inverses harmless. In particular the Hessian acting on the curved wave phase includes the shear term of Ref.~\cite[Eq.~(3.27)]{ACMN}. In the Brinkmann coordinates and gauge of the published calculation, Eq.~(4.20) of Ref.~\cite{ACMN} reduces the covariant cubic to ordinary derivatives before any choice of in or out solutions. The surviving terms contain only transverse and \(v\) derivatives on these lifted modes because a derivative with a lower \(u\) index would contract with a vanishing \(h^{u\mu}\) or differentiate that component.

In a transverse Fourier transform on a fixed light front the lifts therefore have the ordinary flat polarization symbols at the three instantaneous momenta. Their cyclic contractions contain no light-front energy, and transverse translation in the local vertex enforces the same momentum sum as in flat space. For the measured \(w_0,\bar w_0,z\) this gives the same relative polynomial \(\kappa_g(z\cdot p)^2/(1-\xi)^2\) between the three scalar waves, even where their momenta have been mixed by the background. Keeping the Hessian in the polarization lift thus retains the shear in this comparison.

With the external legs normalized, denote the local cubic by \(M\). Fixing the common external-state phase gives the incoming virtual splitting wave \(a_{\rm in}=-h^{-1}M\), whose spatial dependence in the measured component is proportional to \((z\cdot y)^2|y|^{-11}\) by the traceless second derivative of the nine-dimensional Newton kernel. We can compare its coefficient in the two theories using the unitary nine-dimensional Fourier convention, in which
\[
 a_{ij}=\tfrac1{63}(\partial_i\partial_j-\delta_{ij}\Delta/9)|y|^{-7},
 \qquad \widehat a_{ij}(p)=-\frac{Q_{ij}(\widehat p)}{945\sqrt{\pi/2}} .
\]
The Fourier coefficient follows from \(-\Delta |y|^{-7}=7|S^8|\delta\). On the gravity side the on-shell leg measure is \(\dd p^+\dd^9p/[2p^+(2\pi)^{10}]\). Removing a normalized center packet leaves the squared splitting wave per \(\dd\xi\,\dd^9 p\) equal to \(|M_{\rm cov}/h_{\rm rel}|^2/[8(2\pi)^{10}(P^+)^2\xi(1-\xi)]\), where \(M_{\rm cov}=\kappa_g(z\cdot p)^2/(1-\xi)^2\) and \(h_{\rm rel}=|p|^2/[2P^+\xi(1-\xi)]\).

The change from the two longitudinal momenta to \(P^+,\xi\) has Jacobian \(P^+\). At equal shares the spacing \(\Delta\xi=1/2\) and the identical-particle factor \(1/2!\) in the measure give \(1/4\) together. Squaring the normalized symmetric combination of the two orthogonal spin assignments supplies a factor of two. Collecting these factors gives the same coefficient of \(|z\cdot\widehat p|^4\) in the physical momentum density on the two sides,
\begin{equation}
 \underbrace{\frac{1}{8}
 \left|\frac{A_{11}}{945\sqrt{\pi/2}}\right|^2
    (\sqrt2\,\ell)^9}_{\text{Matrix theory}}
 =\frac{\ell^9}{16\pi^5}
 =\underbrace{\frac{2}{4}\,
 \frac{\kappa_g^2}{2(2\pi)^{10}}\,
 \frac{1/2}{(1-1/2)^3}}_{\text{Einstein gravity}} .
 \label{eq:legmeasure}
\end{equation}
The factor \(1/8\) on the Matrix-theory side is the square of the spin coefficient in Eq.~\eqref{eq:spinW}. The pole normalization fixes the remaining coefficient through Eq.~\eqref{eq:fixedtail}.

It remains to propagate this normalized splitting wave through the tide. Write \(D=h^{-1}M\). Splitting before, during, or after the prescribed wave gives at its exit the sum
\begin{equation}
 -U(S,0)D-\ii\int_0^S U(S,s)hD\,\dd s+D
 = \ii\int_0^S U(S,s)V(s)D\,\dd s .
 \label{eq:beforeafter}
\end{equation}
At positive relative energy the past and future Abel regulators give \(h/(\epsilon+\ii h)\) and \(h/(\epsilon-\ii h)\) with opposite limiting signs. Differentiating \(U(S,s)D\) in \(s\) now gives \eqref{eq:beforeafter}, first for a heat-smoothed cubic paired with Schwartz packets. The quadratic evolution preserves Schwartz space, so the identity also holds in tempered distributions. For the physical mixed incoming and outgoing waves the flat time-independent virtual contribution cancels, leaving the \(L^2\) wave of \eqref{eq:uk} in this component. The matrix evolution in Theorem~\ref{th:pulse} also controls the relative polarizations outside this gravity measurement.

\subsection{Evolution through a pulse train}\label{app:repeat}

The next pulse in a train encounters both the surviving dimer and the daughters of the previous pulse. Confining the drive to two transverse directions leaves the daughters free to escape in the other seven. We choose the profile so that, at switch-off, it also restores the position and momentum in the two active directions.

\subsubsection{A smooth pulse with a nonzero breakup amplitude}\label{app:cyclic-pulse}

Let \(q\) be a nonzero smooth real function of period one with \(q(s+1/2)=-q(s)\) and support away from the ends of the half-periods. We apply \(K=\eta\,\mathrm{diag}(q,-q,0,\ldots,0)\) for \(2m\) periods and set it to zero outside. A half-period shift interchanges the two active equations, so their real, unit-determinant maps over one period are conjugate. It therefore suffices to tune the trace for \(x''+\eta q x=0\), which is
\[
 2-c_q\eta^2+O(\eta^3),\qquad
 c_q=\sum_{n\ne0}\frac{|\widehat q_n|^2}{(2\pi n)^2}>0 .
\]
Variation of constants about \(x''=0\) gives a vanishing linear coefficient \(-\int_0^1q=0\). The quadratic coefficient is the integral of \(q(t)q(s)(t-s)(1-t+s)\) over \(0<s<t<1\). Symmetrizing the square and inserting the nonzero Fourier coefficients of \(u(1-u)\) on \(0<u<1\) gives \(-c_q\). Thus for every sufficiently large integer \(m\) we can choose a small positive \(\eta\) with trace \(2\cos(2\pi/m)\). The two one-period maps then have \(m\)-th power equal to the identity. A second cycle of \(m\) periods removes the possible sign in its quantum lift. At \(S=2m\) the center-free relative propagator is exactly \(\exp(-\ii S h_{\rm sp})\), where \(h_{\rm sp}=-\Delta_{\rm sp}/2\) acts on the seven spectator coordinates.

A pulse with this simple endpoint can still break up a dimer. Contract its tail with the polarization for which \(a_P=(y_5^2-y_6^2)|y|^{-11}\), up to a nonzero constant. Take its distributional extension \(a_P=(\partial_5^2-\partial_6^2)|y|^{-7}/63\). Then \(h a_P\) is supported at the origin. Differentiating \(U(S,s)a_P\) gives
\[
 (u_K)_P=(e^{-\ii S h_{\rm sp}}-1)a_P+
                  \ii\int_0^S U(S,s)h a_P\,\dd s .
\]
We test this identity with a Schwartz packet of nonzero integral translated to \(R e_5\) and symmetrized with its reflection. The source \(h a_P\) is supported at the origin, while spectator translations commute with \(U\) and the evolved tests are uniformly Schwartz throughout the fixed interval. The integral term therefore decays faster than any power of \(R\).

In the first term we can expand the tail about \(R e_5\) in the pairing with the translated test. The zeroth and first moments of the difference of the two test packets vanish, and the second moments give \(\ii S\Delta_{\rm sp}a_P(R e_5)/2\) times the conjugate test integral in \(\langle\text{test},(u_K)_P\rangle\). Schwartz decay bounds the remainder by \(O(R^{-12})\), including the region containing the distributional singularity. Away from zero \(a_P\) is harmonic in all nine coordinates, and each of its two active second derivatives at \(Re_5\) equals \(-11R^{-11}\). The spectator Laplacian therefore gives \(\Delta_{\rm sp}a_P(Re_5)=22R^{-11}\). The translated test thus proves \(\|u_K\|>0\) for the pulse that restores both active directions.

\subsubsection{An already released pair}

Fix \(k>0\). Denote the physical pulse propagator over \(\tau=S/k^2\) by \(S_p\) and the projector onto the two-particle channel by \(G_{\rm out}=\Omega\Omega^*\). A pulse can give a released packet momentum of order its distance, so a small error coefficient in the physical Hamiltonian can still contribute if it multiplies enough slow derivatives. We count those derivatives in the Cartesian coordinates \((x,q)\), writing \(r=|x|\), \(\omega=\sqrt2 r\), and \(\phi\) for the normalized Gaussian times the occupied fermion state.
For the rank-two chart the normal metric is exactly flat and the mixed
metric vanishes, since \(B=0\) in the tangent form. The slow inverse
metric differs from the identity by \(O(q^2/r^2)\), and the coefficient
of a slow derivative times a gauge generator is \(O(q/r^2)\).
These orders follow directly by squaring the longitudinal covector
in Ref.~\cite[Eqs.~(A.5), (A.14)]{QiPieces}. The inverse longitudinal
matrix is \(O(r^{-1})\), \(C=O(q)\), and \(E=O(q/r)\). The pure
gauge square and the density potential are \(O(r^{-2})\). Putting
these squares in differential-operator order differentiates the indicated
coefficients and gains one further power of \(r^{-1}\) per
slow derivative. On the fast Gaussian, \(q=O(r^{-1/2})\).
The normal quartic is then \(O(r^{-2})\), and the remaining Yukawa
multiplier \(B_q=V_1(q)\) has norm \(O(r^{-1/2})\) on that column.

The two leading excited terms in \(H_2(\phi f)-\phi hf\) are
\(B_q\phi f-(\nabla_i\phi)\partial_i f\). The first creates one
normal boson and one fast fermion. In the second, the radial derivative
of \(\phi\) creates two bosons and its tangential derivative creates an
occupied-to-empty fermion pair. Each excitation has energy \(2\omega\), while
the component in the fast ground space vanishes by normalization and the Berry
phase choice above. The corrected insertion is consequently
\[
 J_c f=\phi f+C_0 f+\sum_i C_i\partial_i f,\qquad
 C_0=-(2\omega)^{-1}B_q\phi,\qquad
 C_i=(2\omega)^{-1}\nabla_i\phi .
\]
Here the two correction operators include the spatial cutoff and the reconstruction on the physical slice.
Their coefficients obey \(C_0=O(r^{-3/2})\), \(C_i=O(r^{-2})\)
in every required fixed oscillator norm. Differentiating a Gaussian at
fixed \(q\) gives a polynomial in \(\sqrt r q\) times \(r^{-1}\).
The same derivative gain holds for its angular fermion frame and for
the rational metric coefficients in a fixed tube. A cap in the normal
coordinate at \(|q|/r\) small and fixed changes these estimates only
by exponentially small errors.

After this cancellation, write
\(H_2J_c-J_ch=\sum_{d=0}^3D_d\partial^d\), summing also over
multi-indices of length \(d\). At order zero the largest terms are the
density and gauge potentials, the quartic term, \(\Delta\phi\), and
\(B_q C_0\), each \(O(r^{-2})\). At first order the gauge coefficient,
\(\nabla C_0\) and \(B_q C_i\) are \(O(r^{-5/2})\). At second order
the slow metric correction and \(\nabla C_i\) are \(O(r^{-3})\).
Commuting the flat kinetic energy through \(C_i\partial_i\)
differentiates its coefficient and leaves at most two slow derivatives.
The only third derivative comes from the slow metric correction acting
on \(C_i\partial_i\), with coefficient \(O(r^{-5})\). These statements
apply in the normal-fiber norm after inserting the packet. They include
a fixed inner switch in \(r\), whose derivatives are supported at
bounded radius.

Consider a smooth packet with compact momentum support away from zero spectator velocity, entering the fixed pulse after free flight for time \(T\). Such packets are dense because the excluded velocity set has measure zero. Free spectator evolution keeps the packet at spectator distance at least \(cT\), up to errors smaller than any inverse power of \(T\), by integration by parts in spectator momentum uniformly throughout the pulse. The active momentum can reach order \(T\), but linear propagation of position and momentum by the quadratic Hamiltonian bounds derivatives of order \(d\) by \(C_d(1+T)^d\) in norm, including after spectator localization. Combining these derivative bounds with the decay of \(D_d\) shows that every \(D_d\partial^d\) acting on the packet tends to zero in norm over the fixed pulse interval.

The tidal interaction contributes two more errors. Its fast quadratic coordinate has norm \(O(r^{-1})\) on the inserted oscillator states, and commuting the differential insertion through the slow potential gives \(C_i\partial_i V=O(r^{-1})\). Both vanish on the same rays, with negligible errors on the fixed inner switch.

At the pulse endpoints the active momenta return to their original values, so the difference \(J_c-J_0\) on the free packets tends to zero. Duhamel's formula and the outgoing wave operator now give, by density, for any \(c\) in the two-particle channel,
\begin{equation}
 \|(S_p-L)e^{-\ii H_2 T}c\|\longrightarrow0,\qquad
 L=\Omega e^{-\ii\tau h_{\rm sp}}\Omega^*
 \quad\text{on }G_{\rm out}.
 \label{eq:late}
\end{equation}
The limiting map is unitary on the two-particle channel and commutes with its free flight. We shall choose the waiting times after fixing \(k\), precisely the limit in \eqref{eq:late}.

\subsubsection{Choosing the intervals between pulses}

Let \(P=1-G_{\rm out}\). After one pulse write \(S_pb_2=a_0 b_2+c+e\), with \(c\) in the two-particle channel and \(e\) orthogonal to both \(b_2\) and that channel. Put \(p=\|c\|^2\), \(q_0=\|e\|^2\) and \(s_0=|a_0|^2=1-p-q_0\). The pulse constructed above has \(\|u_K\|>0\). Equations~\eqref{eq:fixedtail} and~\eqref{eq:waveP} therefore give a positive coefficient of \(k^9\) in \(p\), while Theorem~\ref{th:pulse} gives \(q_0=o(k^9)\).

Fix a sequence \(W\) of later pulses and free intervals. For an already released wave \(e^{-\ii H_2 T}c\), replace its first pulse by \(L\) using \eqref{eq:late}. We may commute the long free flight through \(L\) and repeat the comparison a finite number of times, leaving \(\|PW e^{-\ii H_2 T}c\|\to0\).

It remains to choose \(T\) to control interference with the remainder \(e\). The cross term between \(W b_2\) and \(W e^{-\ii H_2 T}e\) after projection has vanishing average over \(D<T<2D\) as \(D\to\infty\), because the spectral theorem gives strong convergence of the time average of the free evolution to the zero-energy projector, which annihilates \(e\). The contribution of \(e\) alone to the failure probability is at most \(q_0\). We can therefore choose arbitrarily long waits for which prepending one pulse to the \(m\)-pulse sequence gives
\[
 F_{m+1}\le s_0 F_m+q_0+\epsilon_m,\qquad
 F_m=\|PW b_2\|^2 ,
\]
with any chosen positive tolerance \(\epsilon_m\). Starting with \(F_0=1\) and iterating gives \(F_M\le s_0^M+q_0/(p+q_0)+\sum_{m<M}\epsilon_m\). We first take \(k\) small enough to control both the fraction \(q_0/(p+q_0)\) and the peak curvature. With \(k\) fixed, we can suppress \(s_0^M\) by choosing a finite number of pulses, then make the sum of the tolerances small by choosing the intervals between them. The resulting pulse train gives Corollary~\ref{cor:pulse-train} in a single coherent evolution.

\section{Interactions of three separated particles}\label{app:cartanproof}

The three-particle Hamiltonian depends on all three pair separations. Any interaction that decayed more slowly than the gravitational \(r^{-7}\) would dominate the breakup coefficient. We use the sixteen supercharges to determine which apparent interactions can be removed by a change of channel coordinates, retaining \(\hbar\) to distinguish terms with the same radial power.

\subsection{The long-range force in the three-particle channel}

\paragraph{The physical vacuum.}
On the labeled Cartan cover the slow degrees of freedom are the two orthonormal Jacobi vectors \(x_a\) and their real Majoranas \(\theta_{a\beta}\), with \(\{\theta_{a\beta},\theta_{b\gamma}\}=\delta_{ab}\delta_{\beta\gamma}\) at \(\hbar=1\). We write \(A=(a,i)\) for a coordinate index and \(p_A=-\ii\partial_A\). The transverse root oscillators and their occupied fermions have a product vacuum line. Tensoring this line with the full slow Clifford space gives the vacuum space with projection \(P\). On each root the stabilizer \(\spin(8)\) has trivial determinant character on the eight occupied states, so the ground line admits a rotation-equivariant section. The channel identification uses the tensor product of these sections with the physical volume density and the induced Weyl action.

Suppose first that the ratios of the three root lengths stay in a compact subset of the regular region. With \(x=\mathcal R\,\xi,\ \tau=\mathcal R^{-1/2}\) and the transverse oscillators scaled to unit width, the slow momentum on a fixed test in \(\xi\) is of order \(\tau^2\). The fast Hamiltonian vanishes to leading order on \(P\) and starts at \(\tau^{-2}\) with positive coefficient \(H_f\) on \(1-P\). We use this gap to decouple the vacuum in a common frame for the Hamiltonian and all sixteen charges. At each order we cancel an off-diagonal coefficient \(E\) mapping \(P\) into \(1-P\) by taking \(-H_f^{-1}E\) as the corresponding block of an even skew generator, with its negative adjoint in the reverse block. Expanding the conjugation and its inverse to the same finite order gives a column isometric to that order. This gauge-equivariant construction retains the derivatives of \(P\), the orbit density and the Gauss constraint in the conjugated operator. Once the off-diagonal Hamiltonian remainder is of order \(\tau^M\), we can estimate the off-diagonal blocks of all sixteen charges in this frame from \([H,Q_\alpha]=0\), whose off-diagonal block reads
\[
 H_{\perp\perp}(Q_\alpha)_{\perp P}-(Q_\alpha)_{\perp P}H_{PP}
 =(Q_\alpha)_{\perp\perp}H_{\perp P}-H_{\perp P}(Q_\alpha)_{PP}.
\]
An unprojected charge starts at \(\tau^{-1}\), so division by the leading fast gap gives \((Q_\alpha)_{\perp P}=O(\tau^{M+1})\). By taking \(M\) larger than the retained orders and expanding the isometry to the same accuracy, we can compress both \([H,Q_\alpha]=0\) and \(\{Q_\alpha,Q_\beta\}=2\delta_{\alpha\beta}H\) to the vacuum space through those orders. The mixed anticommutators thus hold in one frame for all sixteen charges.

When one root is much shorter than the other two, the estimates must be uniform in the shortest length \(\ell=\min_{i<j}|r_{ij}|\). For a root of length \(r_e\), the coordinate and momentum of an oscillator with unit rescaled moments have sizes \(r_e^{-1/2}\) and \(r_e^{1/2}\). For a cubic normal-potential term the triangle inequality gives \((r_e+r_f+r_g)/\sqrt{r_e r_f r_g}\le C\ell^{-1/2}\) even when two of the roots are much longer than the third. The same inequality bounds the Gauss term with coordinate and momentum on different roots by \(\sqrt{r_g/r_f}/r_e\le 2/\ell\). The quartic and mixed Yukawa terms cost \(C\ell^{-2}\) and \(C\ell^{-1/2}\), respectively.

The normal metric is Euclidean before the momenta along the gauge orbits are eliminated. The inverse vertical tangent matrix is obtained by writing its leading root-diagonal part \(B_0\) and its part \(B_1\) linear in the normal coordinates. Expanding \((1+B_1B_0^{-1})^{-1}\), each new factor costs \(C\ell^{-3/2}\) in fixed oscillator norms. The physical half-density has the same expansion by the determinant formula. On a fixed relative normal tube where the inverse is bounded, Taylor remainders are controlled by moments of the Gaussian polynomials. For the tube cutoff take a product of functions of the physical normal coordinates, equal to one for \(|W_e|<c\ell\) and zero beyond \(2c\ell\), with a smooth scale comparable to the minimum. In a commutator with the \(e\)-th fast kinetic energy, the differentiated cutoff lies on a Gaussian tail bounded by \(C\exp(-c^{\prime}r_e\ell^2)\). The Gaussian decay absorbs the frequency of that root even if it is much longer than the shortest root. The other leading root Hamiltonians commute with this cutoff factor.

A slow derivative of the coefficient or the rescaled frame costs \(C/\ell\). For carrier momenta of magnitude at most a fixed \(p_*\), commuting the free kinetic energy past a corrected column costs one such derivative times the carrier, or two coefficient derivatives. After division by the gap the gain is \(O_{p_*}(\ell^{-2})\). Thus with finitely many more corrections every unretained off-diagonal term is bounded on the packet by \(C_M\ell(\ell^{-3/2}+C_{p_*}\ell^{-2})^{M+1}\) times finitely many packet derivatives. Reorderings and finite normalization products have at least the same gains. We choose \(M\) once, large enough for an inverse twelfth-power remainder.

\paragraph{Which coefficients can contribute.}
In the unscaled variables restore \(p=-\ii\hbar\partial_x\) and physical fermions \(\sqrt\hbar\,\theta\). Their engineering weights are \([x]=1,[p]=2,[\hbar]=3\), so \([H]=4\) and \([Q_\alpha]=7/2\). A term of momentum degree \(d\), homogeneous inverse spatial degree \(s\), and power \(\nu\) of \(\hbar\) obeys
\[
 s=3\nu+2d-4\quad(H),\qquad s=3\nu+2d-7/2\quad(Q_\alpha).
\]
The residual color action excludes a vertex linear in a single charged normal variable on the diagonal Cartan fields. Thus \(k\) normal vertices joined by \(k-1\) oscillator inverses have total normal valence \(2E\ge2k\). The normal variables contribute \(\hbar^E\), the inverses \(\hbar^{1-k}\), and \(F\) uncontracted slow Majoranas in the exterior Clifford symbol contribute \(\hbar^{F/2}\). Since \(E-k+1\ge1\) and normal ordering and further derivatives add only nonnegative powers, each generated interaction obeys \(\nu\ge1+F/2\).

Pure density and orbit terms with no displayed fast operators have explicit contractions or ordering powers. In particular the underlying half-density derivative is proportional to \(\hbar\), and the induced scalar potential to \(\hbar^2\). A generator after division by the gap has \(\nu\ge F/2\). In a commutator with the free slow charge its highest product cancels, leaving a bosonic derivative or a slow Clifford contraction and restoring the one extra power. The same counting therefore applies to generated charge terms.

At fixed commuting slow symbols the quadratic fast operator is a sum on independent roots, so its normalized vacuum evolution is a tensor product and its scalar generator is additive. Restoring noncommutation of two slow symbols adds a derivative or Clifford contraction. Consequently a term saturating \(\nu=1+F/2\) is a root sum in this quadratic representation, with only that root's relative momenta and Majoranas. We use this additivity for the first change of coordinates and for the surviving terms with \((d,F)=(4,0),(3,2)\).

We can identify the leading charge in this counting directly on test waves. In the \(\xi\) variables at \(\hbar=1\), let \(q_\alpha=(\gamma_i)_{\alpha\beta}\theta_{a\beta}p_{ai}\). For the all-singleton partition, the corrected test lifts of Ref.~\cite[Prop.~5.2]{Zero} at zero mass and \(h=\mathcal R^3\) have the same leading physical vacuum as our finite column. On each compactly supported regular test \(f\), the scaled charge of the cited lift tends in norm to the insertion of \(q_\alpha f\). Our column differs from the leading insertion by \(o(1)\), and the counting above gives a bounded scaled charge with a limiting low coefficient. Pairing the two lifts on opposite sides of the self-adjoint charge and passing to the limit identifies that coefficient with \(q_\alpha\) on the test core. By \(\spin(9)\) covariance the comparison holds for the charge associated with any unit spinor. The common leading slow charge is therefore \(\tau^{2}q_\alpha\), whose square in the common algebra gives the leading Hamiltonian \(\tau^4 H_0\), with \(H_0=p^2/2\).

\paragraph{Removing the lower forces.}
The next two orders in \(H\), on fixed \(\xi\)-tests, are \(\tau^{10}\) and \(\tau^{16}\), since \(s+d=3(\nu+d)-4\) and \(\nu+d\) is integral for an even symbol. At either order after removing the earlier correction, the first perturbations \(V,C_\alpha\) of \(H,Q_\alpha\) obey
\[
 [q_\alpha,V]+[C_\alpha,H_0]=0 .
\]
In simultaneous Weyl ordering of momenta and Majoranas the first commutator has symbol
\[
 \sum_{ai\beta}(\gamma_i)_{\alpha\beta}
 \left(p_{ai}\partial_{\theta_{a\beta}}V
       -\ii\,\theta_{a\beta}\wedge\partial_{ai}V\right).
\]
The mixed Clifford and spatial contractions cancel in the commutator. The second commutator has symbol \(\ii p_A\partial_A C_\alpha\). Thus the integer \(n=d+F/2\) separates \(V_n\) from every charge component except \((C_\alpha)_{n-1/2}\). At the two orders \(\nu+d=3,4\), respectively, the bound on \(\nu\) gives \(n\le2,3\).

\begin{lem}[Clifford equations on the slow coordinates]\label{lem:clifford-wedge}
For one or two nine-dimensional Jacobi vectors \(x_a\), put
\[
 D_\alpha=\sum_{ai\beta}(\gamma_i)_{\alpha\beta}
       \theta_{a\beta}\wedge\partial_{ai}.
\]
If an exterior tensor \(u\) of degree \(f<8\) satisfies \(D_\alpha u=0\)
for every \(\alpha\) on an open set, then \(u\) is locally polynomial.
In particular, a solution homogeneous of negative degree on an open cone vanishes.
\end{lem}
\begin{proof}
For a nonzero complex covector \(\zeta=(\zeta_a)\), choose a nonzero component
\(v=\zeta_a\). If \(v^2\ne0\), \(\gamma(v)^2=v^2\one\) gives full rank.
If \(v^2=0\), choose \(w\) with \(2v\cdot w=1\). Then
\(\gamma(v)\gamma(w)+\gamma(w)\gamma(v)=\one\) gives
\(\ker\gamma(v)=\operatorname{im}\gamma(v)\), of dimension eight.
Thus at least eight of the row one-forms of the combined symbol are
independent. A tensor annihilated by wedge multiplication by each of
these forms must contain their entire exterior product and is zero
in degree \(f<8\). The joint symbol has full column rank off the origin.
By the Nullstellensatz, its maximal minors generate an ideal containing
a power of each coordinate \(\zeta_j\). Multiplying the associated square
submatrices by their adjugates expresses each
\(\partial_j^{N_j}u\) in terms of derivatives of the \(D_\alpha u\).
All these pure derivatives vanish, so the distribution is polynomial
on each coordinate box. Dilation then excludes negative homogeneity.
\end{proof}

At fixed \(n\), the part of \(V_n\) independent of momentum is a tensor \(b\) of exterior degree \(2n\le6\). The highest Clifford component of the conservation equation gives \(D_\alpha b=0\), hence \(b=0\). If a term \(a_Ap_A\) remains, the next equation has \(D_\alpha a_A=\partial_A c_\alpha\) for a charge multiplication tensor \(c_\alpha\), up to the common real convention for the charge coefficients. Taking its configuration curl and applying the same argument gives \(\partial_Aa_B=\partial_Ba_A\). For homogeneous degree \(k<-1\), the primitive \(g=x^A a_A/(k+1)\) is Hermitian and obeys \(\partial_Ag=a_A\). The common conjugation generated by \(g\) removes \(a_Ap_A\), since \(\ii[g,H_0]\) is exactly \(-\partial_Ag\,p_A\) in Weyl order. The charge multiplication term is then constant and vanishes by negative homogeneity.

For the quadratic term \(h_{AB}p_Ap_B/2\) the next equation reads \(D_\alpha h_{AB}=\partial_A M_{\alpha B}+\partial_B M_{\alpha A}\). The linearized curvature annihilates the symmetric gradient on the right and commutes with \(D_\alpha\). The curvature of \(h\) therefore satisfies the Clifford equations in exterior degree \(2n-4<8\), so its negative homogeneity forces it to vanish. The compatibility equations for a symmetric gradient now give \(h_{AB}=\partial_Au_B+\partial_Bu_A\). Locally one can integrate \(\partial_C(\partial_Au_B-\partial_Bu_A)=\partial_A h_{BC}-\partial_Bh_{AC}\), which is compatible precisely by the vanishing curvature, and then integrate \(\partial_Au_B\). An explicit primitive common to overlapping charts, with \(k=\deg h\), is
\[
 u_B=\frac{x^A h_{AB}}{k}
       -\frac{\partial_B(x^Ax^C h_{AC})}{2k(k+1)} .
\]
This formula follows by contracting the strain equation with \(x^A\) once and twice and using homogeneity. The Hermitian Weyl generator \(u_Ap_A\) removes the quadratic term.

\begin{lem}[Parity of a scalar Weyl symbol]\label{lem:scalar-parity}
Let a real, rotation-invariant scalar Weyl symbol depend on at most eight
spatial vectors in \(\mathbb R^9\), consisting of positions and momenta.
Suppose the physical antiunitary \(\Theta\) acts in the chosen frame by
position inversion and complex conjugation, leaving the momenta fixed.
A \(\Theta\)-even symbol is even under simultaneous reversal of the momenta.
\end{lem}
\begin{proof}
At each configuration, minus the identity on the span of the vectors
extends to a proper rotation of \(\mathbb R^9\) by choosing its
determinant on the orthogonal complement. Rotation invariance reverses
every vector. Applying \(\Theta\) reverses the positions once more.
Since the symbol is real, its value is unchanged.
\end{proof}

The only possible cubic at these two orders has \(n=3,F=0\). Cartesian complex conjugation followed by position inversion preserves the BFSS Hamiltonian, and the rotation-equivariant real root vacua transform into their inverted sections up to a constant phase. The scalar cubic depends on only four vectors, the two positions and their conjugate momenta, so Lemma~\ref{lem:scalar-parity} excludes it in this frame.

The Hermitian generators above may be replaced by their odd parts under the antiunitary symmetry, retaining this realization at the second order. After eliminating \(V\), the charge equation is \(p_A\partial_A C_\alpha=0\). For each of its momentum tensors the symbol of the symmetric-gradient equation is multiplication by \(\zeta\cdot p\) and has trivial kernel at every nonzero complex \(\zeta\). The same minor argument forces a polynomial, which vanishes by homogeneity. When passing from the first order to the second the complete conjugation, including its second commutator with \(H_0\), is retained.

The first change of coordinates also has the form needed at the binary boundary. Its metric is a sum over roots, since its scalar principal symbol has \((\nu,d)=(1,2)\). The vector primitive is therefore a sum of multiples of \(r_e/|r_e|^3\) in the corresponding relative vectors. Its possible quadratic-Clifford multiplication generator comes from the one-loop two-fermion connection and is likewise a root sum. A single unit root direction admits no invariant in \(\Lambda^2{\bf16}=\Lambda^2{\bf9}\oplus\Lambda^3{\bf9}\), since the antisymmetric two- and three-index gamma matrices span its \(120\) dimensions and neither tensor can be made from one vector. The spin generator thus vanishes. A remaining real scalar phase, being an odd generator under the antiunitary symmetry and rotation invariant, also vanishes.

The scalar coordinate displacement can be continued through the binary chart in the same frame. If \(K_i=R_i\one-Y_i\) and \(M=\sum_i K_i^2\), put \(f_i=(K_iM^{-3/2}+M^{-3/2}K_i)/2\). In the region \(|Y|<\eta R\), the positive matrix \(M\) is bounded below by \((R-|Y|)^2\one\), so \(f_i\) is analytic in \(Y/R\). On diagonal \(Y\) it gives exactly \(r_{ei}/|r_e|^3\) on each outer root. For example, if the displacement for each outer root assigns \(c f_i\) to the singleton and \(-c f_i\) to the other endpoint, the induced displacement of the singleton relative to the pair center is \((3c/2)\Tr f_i\), and that of the internal traceless matrix is \(-c(f_i-\one\Tr f_i/2)\). The intrinsic short-root displacement belongs to the dimer insertion. The extended displacement fixes the common leading convention on the shell where the two charts meet.

To bound the same changes of coordinates when the shortest root has length \(D\ll R\), first move its endpoints radially apart about their midpoint, keeping the other two lengths comparable with \(R\). Once the short root reaches a fixed small fraction of \(R\), continue along the resulting ray. Integrating a closed form of norm \(C\ell^{-j}\), \(j>1\), back from infinity bounds its decaying primitive by \(C_j(D^{1-j}+R^{1-j})\), with one contribution from each segment. For the strain we integrate first the equation for the antisymmetric gradient and then the gradient itself. Applying the same equations to derivatives bounds the required finite jets. It is only on the final ray of comparable lengths that the largest length alone controls the radial integral. On the smooth packet core we take finite Taylor polynomials for the conjugations, with their isometric normalization. Their coefficients vanish as all roots separate, preserving the free three-singleton endpoints.

\paragraph{The first surviving terms.}
The fourth-order momentum term of inverse degree seven saturates the one-loop bound and hence is a sum over roots. We evaluate one summand along a free straight line, writing \(\omega=|r|\) and \(\vartheta\) for its angle in the plane of the line. In canonical Jacobi variables \(x=r/\sqrt2,\ s=|x|\), the slow inverse metric on normal coordinates \(W_1,W_2\perp x\) changes the kinetic energy by \(3\sum_c(p_\perp\cdot W_c)^2/(2s^2)\) at quadratic normal order. With \(E=-W^t/s\) the longitudinal Gauss momentum is \(-Ep+O(W^3p/s^3)\). The square of this momentum adds one copy of \(|Ep|^2/2\), and the change \(p\mapsto p+E^tEp\) adds two. The only frequencies affected are those along \(p_\perp\), one in each normal color. There are fourteen bosons of frequency \(\omega\) and two of frequency \((\omega^2+3\dot\vartheta^2)^{1/2}\). The filled fast fermions give eight two-level systems \(-\omega\sigma_3+(\dot\vartheta/2)\sigma_2\) in a rotating basis.

For a bosonic frequency \(w\), the normalized quadratic transport has phase energy \(\tfrac12\Re A\), with \(A_0=w\) and
\[
 2w A_j=\ii\dot A_{j-1}-\sum_{i=1}^{j-1}A_iA_{j-i}.
\]
At second and fourth order, integration by parts gives the densities \(-\dot w^2/(16w^3)\) and \(-\ddot w^2/(64w^5)+15\dot w^4/(256w^7)\), respectively, in addition to \(w/2\). For one occupied fermion put \(a=\dot\vartheta/2\). Successive rotations through \(\arctan(a/\omega)\) and its derivative connection give the energy through fourth order
\[
 -\omega-\frac{a^2}{2\omega}+\frac{a^4}{8\omega^3}
 -\frac1{8\omega}\left(\frac{\dot a}{\omega}
                    -\frac{a\dot\omega}{\omega^2}\right)^2 .
\]
The next off-diagonal connection has derivative order three and first affects the energy at order six. Adding the bosons and fermions, using \(\ddot\omega=\omega\dot\vartheta^2\), \(\ddot\vartheta=-2\dot\omega\dot\vartheta/\omega\), gives the fourth-order density \(15(\dot\omega^4/\omega^7-3\dot\omega^2\dot\vartheta^2/\omega^5-\dot\vartheta^4/\omega^3)/16\). Since \(|\dot r|^2=\dot\omega^2+\omega^2\dot\vartheta^2\), this equals
\[
 -\frac{15}{16}\frac{|\dot r|^4}{|r|^7}
 -\frac5{16}\frac{\dd}{\dd t}\left(\frac{\dot\omega^3}{\omega^6}\right).
\]
At the saturated scalar grade the only derivative that can act on a fast coefficient is the free material derivative \(p\cdot\nabla\). The quadratic transport and the off-diagonal Hamiltonian construction therefore solve the same inverse oscillator equations for the same normalized column, up to free derivatives in the scalar phase. The integrations by parts above, including the final total derivative, have smooth local primitives polynomial in momentum and decaying at the separated endpoints. Since the Weyl commutator of such a primitive with \(H_0\) gives precisely the free derivative, we may use the isotropic representative in the packet calculation.

At inverse degree eight only \((\nu,d)=(4,0),(2,3)\) are possible. The multiplication term has already vanished at order \(\tau^{16}\). The scalar cubic vanishes by the same antiunitary symmetry, while its two-fermion part saturates the one-loop bound and is root specific. To see how the coordinate changes act, recall that the first family has scalar first-order principal symbol and multiplication terms of degree at most two in the fermions. Conjugating any operator of order at most two by these generators preserves that bound on differential order. The only earlier cubic would have been scalar and has vanished. The second family acts linearly on \(H_0\) at the orders relevant here, a commutator of order at most two. Reordering the root quartic differentiates its own root coefficient only. The complete inverse-degree-eight contribution on the short root consequently has slow relative derivatives or additional inverse short-root lengths. The slow derivative or additional decay supplies the extra power in the measured matrix element.

\subsection{Free flight with angular momentum in a pair}\label{app:free-shell}

A pair with orbital angular momentum has little probability at small separation even after its wave packet spreads. We estimate this probability on a shell in the relative coordinate, allowing an arbitrary common free evolution in the remaining coordinates. Appendix~\ref{app:collision} then applies the estimate to close encounters between the outgoing gravitons.

\begin{lem}\label{lem:free-shell}
Let \(g\) be a Schwartz wave on \(\R^9\) with values in a Hilbert space, and suppose its spherical harmonics in the relative coordinate have degrees at least \(l\). For initial length \(L>0\) put \(S_t=L(1+|t|/L^2)\). On a shell \(|x|\asymp d\), every Cartesian derivative of order \(m\) satisfies, for any \(M\ge0\),
\[
 \big\|\one_{|x|\asymp d}\,\partial^m e^{\ii t\Delta/2}D_{1/L}g\big\|
 \le C_{m,M}L^{-m}\left(\frac d{S_t}\right)^{9/2}
 \min\!\left\{1,\left(\frac d{S_t}\right)^{(l-m)_+}\right\}
 \left\langle\frac d{S_t}\right\rangle^{-M}.
\]
Here \(a_+=\max(a,0)\), and the constant is uniform on bounded sets of Schwartz data. A unitary acting only in the other coordinates leaves the estimate unchanged.
\end{lem}

\begin{proof}
Scale the initial length to one and put \(s=t/L^2\). For \(|s|\le1\) the evolved Schwartz seminorms are bounded, and the free Hamiltonian preserves the angular restriction since it commutes with rotations. No Taylor polynomial of degree below \(l\) contains an allowed spherical harmonic. The wave therefore vanishes to order \(l\) at the origin, with an \(m\)-th derivative lowering that order by at most \(m\).

For \(|s|>1\), completing the square in the free kernel writes the wave at \(X=x/L\), up to a phase and a fixed normalization, as
\[
 |s|^{-9/2}e^{\ii |X|^2/(2s)}
     \widehat{e^{\ii |\cdot|^2/(2s)}g}(X/s).
\]
The Fourier transform on the right has the same angular restriction and uniformly bounded Schwartz seminorms. Derivatives falling on the outer phase produce polynomials in \(X/s\) with bounded coefficients, while each derivative acting on the transformed wave brings a factor \(1/s\). Thus the differentiated expression retains the required zero for \(|X/s|<1\) and arbitrary decay at infinity. Integrating its squared norm over the shell supplies the volume factor \(d^9\), and restoring \(L\) gives the stated bound.
\end{proof}

\Needspace{7\baselineskip}
\section{An extended dimer and a distant singleton}\label{app:binary-common}

An incoming dimer can be as large as its distance from the projectile. In the region \(\rho<\eta R\), with \(R\) the block-center separation and \(\rho\) the radius of the internal matrices, we retain the dimer and construct a vacuum for the oscillators connecting it to the singleton. Where all three roots separate, this description overlaps the three-particle channel. Matching the two vacua there lets us compare the incident supercharges and, in Appendix~\ref{app:incident-dimer}, bound the entrance-wave error at scaled time \(\tau=k^2t\) by \(o(k^{9/2})\langle\tau\rangle^{1/2}\). Both the elastic angular dependence and breakup into three resolved gravitons use this estimate.

\subsection{The physical binary slice and its boundary}\label{app:binary-geometry}

Write \(Rn\) for the vector between the centers, \(Y_i\) for the traceless
two-by-two internal matrices and \(W\) for the outer transverse coordinates.
The mass matrices on an outer color column depend on
\(K_i=Rn_i\one-Y_i\). We take \(\eta\) sufficiently small and use the residual
block gauge action on the slice data.

On the physical slice let \(T\) denote its tangent map and \(G\) the
vertical tangent map of the independent off-block gauge directions. Set
\[
 M=G^tG,\qquad m=T^t(1-GM^{-1}G^t)T,\qquad
 {\cal A}=T^tG M^{-1}g ,
\]
where \(g\) is the fermionic gauge charge in those directions. Solving
\(T^t\Pi=p,\ G^t\Pi=g\) for the Cartesian momentum gives the divergence-form
quantization of
\[
 \tfrac12(p-{\cal A})^tm^{-1}(p-{\cal A})+\tfrac12g^tM^{-1}g .
\]
The physical density is \((\det M\det m)^{1/2}\). Changing to the
Riemannian slice density contributes the potential
\(\hbar^2(\Delta_m a/4+|\nabla a|_m^2/8)\), with \(a=\log(\det M)/2\)
\cite[App.~A.1--A.2]{QiPieces}.

At \(W=0\) we freeze the normal kinetic matrix, restoring force and fermion mass at their values for the given \(Y\) \cite[Eq.~(A.7)]{QiPieces}. In the variables \(Z=Y/R\), \(\zeta=\sqrt R\,W\), the boson frequencies stay positive and the occupied fermion space stays gapped on a fixed ball. Let \(J_0(Z,n)\) be the resulting normalized physical vacuum, of energy \(e_f=R e(Z,n)\). Diagonalizing the positive quadratic boson form and the finite fermion mass gives an inverse \(G_f\) for the frozen Hamiltonian on the vacuum complement after we subtract \(e_f\) and divide by \(R\). The inverse gains one power of the oscillator number operator uniformly on a smaller ball. Differentiating its defining identity yields the derivative bounds with a finite reserve of oscillator moments.

Slow derivatives of \(Z\) and \(n\) cost \(R^{-1}\). The inverse
longitudinal metric and the Gaussian have Taylor expansions in
\(R^{-3/2}\zeta\) on a buffered normal tube. Their finite-order coefficients
are real analytic in \(Z\), also in the oscillator norms of the Gaussian
and its polynomial multiples. The rescaled Gaussian precision
has positive real part on a smaller complex ball, where Cauchy estimates
control its derivatives. A smooth cutoff at \(|W|=R^{1/4}\) puts all
normal metric remainders inside this tube. Its differentiated Gaussian
tail is exponentially small.

The dependence of the kinetic energy on \(W\) in the normal block starts at quadratic order. In the tangent blocks of Ref.~\cite[Eqs.~(A.5), (A.14)]{QiPieces}, the bracket of two off-block matrices is block diagonal, so \(A_W=B_W=0\), \(B=B_0=O(\rho)\), \(C=O(W)\) and \(E=O(W/R)\). The inverse of the longitudinal map \(L=A_0-EC\) is \(O(R^{-1})\) and differs from \(A_0^{-1}\) by \(O(W^2/R^3)\). Substitution into
\[
 g_{WW}=I+BL^{-1}(I+EE^t)L^{-t}B^t
\]
gives \(g_{WW}-g_{WW}|_{W=0}=O(\rho^2W^2/R^4)\), which contributes at most \(O(R^{-2})\) even with two normal derivatives on the Gaussian. The mixed metric with one normal derivative contributes \(O(\rho/R^2+R^{-5/2})\) times a slow momentum, while the slow inverse metric changes by \(O(R^{-3})\). In the gauge terms the cross of the generator with a normal derivative costs \(O(\rho R^{-3/2})\). The remaining density and gauge squares are \(O(R^{-2})\), with the derivatives of the frame and physical half-density included in the exact cotangent squares. The same two-block bracket excludes a cubic normal potential, leaving the quartic and mixed Yukawa couplings of orders \(O(R^{-2})\) and \(O(R^{-1/2})\), respectively. All these bounds hold in each required Gaussian graph norm.

\paragraph{Matching the two channel insertions.}\label{app:binary-flag}
Fix \(\rho/R\asymp\alpha\) with \(\alpha>0\) where all three roots are separated. Equation~(A.24) of Ref.~\cite{QiPieces} compares the Gaussian changes of variables and physical half-densities of the two channels on this strict refinement flag. For the fermions, diagonalize \(Y\) in its color factor on the commuting locus and keep this frame along the radial segment from zero to \(Y\). The two outer masses then split into real symmetric single-root Clifford masses. Each occupied determinant has a real oriented section with zero phase derivative along the segment, so the orientations at \(Y=0\) fix the product orientation throughout the patch. Changing the residual torus frame acts trivially on this line because each root has eight occupied modes and vacuum charge shifted by minus eight. At zero normal coordinates the retained fermions likewise have the same Cartesian Clifford frame and orthonormal Jacobi map. These choices fix the degree-zero change of frame in the flag formula.

The inner Gaussian displacement is \(O_\alpha(R^{-1/2})\). The resulting variation of \(Y/R\) changes the outer states by \(O_\alpha(R^{-3/2})\), the same order as a slow displacement \(O(R^{-2})\) acting on an inner derivative of size \(O(R^{1/2})\). The cutoff current in each insertion is the Cartesian Clifford action on the horizontal gradient of the same scalar cutoff. At zero normal coordinates both that covector and its Clifford frame agree. By the differentiated strict-flag comparison, the dependence of the slow-coordinate change on the normals costs \(O(W/R)=O_\alpha(R^{-3/2})\) relative to the cutoff gradient. The two insertions therefore give the same leading cutoff current at fixed \(\alpha\), before the cone width is decreased.

\subsection{The charge on an extended, noncommuting dimer}\label{app:binary-charge}

Choose a real physical rank-three supercharge \(D\) with \(D^2=H_3\) after removal of the center. The incoming charge is \(D_2+q\), where \(D_2 b_2=0\), \(q^2=h_I\) is the center kinetic energy and \(\{D_2,q\}=0\). A Taylor expansion at fixed \(Y\) identifies which coefficients of the projected rank-three charge correct this incoming charge. To use it on the whole state we also need a norm bound when its radius grows with \(R\). We write \(d\ge1\) for the dyadic scale of \(\langle\rho\rangle\) on such a shell.

In a common normalized frame for the physical supercharges the reduced charge has the expansion
\begin{equation}
 D_2+q+\sum_{j\ge3} R^{-j} C_j(n,Rp_R),\qquad
 j=3\nu+3m+2e+N-\tfrac72,\quad \nu\ge1+F/2.
 \label{eq:binary-charge-orders}
\end{equation}
Here \(n\) is the direction of the centers, \(m\) counts their momenta, \(F\) counts uncontracted slow fermions, and the internal coefficient has \(N\) factors of position and \(e\) momenta or matrix commutators. Write \(U_h\) for a product of \(h\) internal momenta or commutators. Applied to the dimer on a shell \(\rho\sim d\), it has norm \(O(d^{h/2-9/2})\) by Lemma~\ref{lem:shell-words} and the calibrated shell norm of \(b_2\). The sum in Eq.~\eqref{eq:binary-charge-orders} denotes a finite-order expansion with a differentiated remainder. We use it on the bound state and three deformations of that state.

Each interaction with the eliminated oscillators is at least quadratic in their canonical variables. A connected contraction has at least one loop, hence \(\nu\ge1+F/2\). The grading follows by assigning weights \(1,2,3/2,3\) to a position, momentum, fermion and \(\hbar\), respectively, and counting a center momentum as one additional external soft power. The first two grades carry no center momentum. To determine their coefficients we use the charge square on the physical slice.

\paragraph{The first two charge coefficients.}\label{app:binary-spin-test}
The 128 real fermions of \(SU(3)\) admit real Clifford matrices. On Cartesian wavefunctions, complex conjugation followed by position inversion preserves the real supercharges and takes \(X\) to \(-X\) at fixed \(p\). On the oriented \(2+1\) cover choose the equivariant vacuum at \(Y=0\), then transport its occupied space along the segment from zero to \(Y\) as in Ref.~\cite[Appendix A.2]{QiPieces}. Since the spectral projector intertwines the two antiunitary-related segments, their unitary transports intertwine as well. The phase at the base point is constant by rotation covariance. This choice along radial segments allows curvature of the occupied determinant connection in the other directions. In this frame \(\Theta\) acts on the real Majoranas without an \(n\)-dependent rotation, and each of the sixteen corrected charges is \(\Theta\)-even. The bosonic Gaussian has its positive normalized section, so it introduces no phase in this comparison.

A term at one loop and inverse order one can only be \(M(n)\eta\), where \(\eta\) is the relative slow Majorana. The restriction of the real sixteen-dimensional spin representation to the stabilizer \(\spin(8)\) is \(\mathbf{8}_s\oplus\mathbf{8}_c\), so \(M=a\mathbf1+b\gamma(n)\). Invariance under \(n\mapsto-n\) gives \(b=0\). The symmetric spinor matrix in its bracket with the free relative charge is then \(2a\gamma(p_R)\). It has to be proportional to the identity for every \(p_R\), which gives \(a=0\).

At the next order the only dimer-dependent term is \(Y_j^a M_j(n)\theta^a\), with a contracted adjoint color \(a\). The alternative with a single adjoint multiplying \(\eta\) has zero invariant trace. To test the remaining term, set \(n=e_9\). The stabilizer-equivariant transverse matrices are spanned by \(\gamma_j,\gamma_{j9}\) and the longitudinal matrices by \(\mathbf1,\gamma_9\). In invariant notation the simultaneous sign reversal of \(Y,n\) leaves precisely \(M_j=c n_j\mathbf1+d_0\gamma_{jn}\). On a fixed color take \(Y_j\) and \(P_i\) in the same color direction, so the bosonic Gauss constraint vanishes, and evaluate the Clifford-scalar principal term of the bracket with the dimer kinetic charge. Its external-spinor matrix is
\[
 P_i^aY_j^a(\gamma_i M_j^t+M_j\gamma_i).
\]
For \(i=j\perp n\) the traceless part is \(-2d_0\gamma_9\), while for \(j=9,\ i\perp n\) it is \(2c\gamma_i\), so both coefficients vanish. In each case we have tested the bracket at a horizontal cotangent vector. Equivalently, approach each aligned pair by regular color data, subtract the component of the momentum tangent to the color orbit, and test on gauge-invariant packets localized about that orbit. At the aligned point the stabilizer has neutral spin states. Its fermionic gauge charge and lower momentum-ordering terms cannot supply the Clifford-scalar principal monomial tested above. Thus the one-loop charge first left undetermined is of inverse order at least three.

In particular the internal shell weight of a retained coefficient obeys \(N+e/2\le j-1-3m-3e/2\), since a charge has \(F\ge1\).

\paragraph{The charge defect on a growing shell.}
Normalize each internal momentum, matrix commutator and center momentum by \(\sqrt R\). In the charge defect of \(J_0\), the normal derivative, its longitudinal gauge correction and the linear term in \(W\) from the matrix commutator together give a term \(R^{1/2}B(Z,n)\) in scaled oscillator variables. This term appears to grow with separation. For commuting internal matrices, however, diagonalizing them splits the frozen outer charge into the two individual root charges in the transverse quotient metric of the slice. Each annihilates its supersymmetric oscillator vacuum, so \(B\) vanishes on all real commuting tuples, including \(Z=0\).

Write \(Z_i=z_{ia}T_a\) at rank two. Commuting tuples are precisely the \(9\)-by-\(3\) matrices \(z\) of rank at most one. We show directly that an analytic coefficient vanishing on this locus can be expressed in terms of the two-by-two minors, with analytic coefficients on a smaller ball. In each monomial order the spatial labels first, then sort the color labels. Each exchange produces a minor times a monomial of degree two less, and the number of exchanges is at most the square of the initial degree. On setting \(z_{ia}=v_i t_a\), the collected ordered monomials with distinct row or color multiplicities become distinct monomials in \(v,t\). Their coefficients must all vanish, leaving only the minors. The polynomial loss from sorting is summable after one fixed reduction of the convergence radius, also for Hilbert-valued coefficients and their finite derivatives. Each minor is a component of \([Y_i,Y_j]/R^2\) up to a fixed structure constant. Thus \(R^{1/2}B\) is \(R^{-1}\) times a sum of normalized internal commutators with bounded analytic coefficients.

All remaining terms of \(D_\alpha J_0-J_0(D_{2,\alpha}+q_\alpha)\)
are already \(O(R^{-1})\) on the normalized letters. In particular the
slow derivative of the vacuum costs \(R^{-1}\). In the longitudinal
covector the omitted gauge generator is divided by \(R\), and the term
\(C^t p_\xi/R\) with \(C=O(W)\) costs \(O(R^{-1})\) on a normalized
slow momentum. Multiplication of the leading longitudinal term by
\(E=O(W/R)\) has the same size. Quadratic normal terms in the charge
cost \(W^2=O(R^{-1})\). These terms exhaust the Cartesian first-order
charge after the cotangent substitution of
Ref.~\cite[App.~A.1--A.2]{QiPieces}. The principal internal
commutator and slow derivatives acting on the data are the displayed
\(D_{2,\alpha}+q_\alpha\).

\paragraph{The finite expansion shared by the charges.}

For smooth compactly supported internal data, expand \(J_0(Z,n)\) at fixed \(Y\) in inverse half-powers of \(R\), with \(p_R\) bounded. Subtracting the two retained kinetic energies and \(e_f\) leaves an excited remainder \(O(R^{-1/2})\) by the kinetic and potential estimates of Appendix~\ref{app:binary-geometry}. Here we measure the internal momenta, matrix commutators and center momenta in units of \(\sqrt R\). The leading excited inverse at \(Z=0\) costs \(R^{-1}\), so the first correction to the column is \(O(R^{-3/2})\) in the same norms.

At each subsequent fixed-coordinate power we cancel the excited coefficient
in the same manner, with its negative adjoint in the reverse block.
Conjugation by the exponential of this skew-adjoint correction preserves
the operator Gram matrix through the order retained in its Taylor expansion.
The equivalent column normalization uses the inverse square root of its operator Gram matrix.

On a growing shell, multiplication by the fast Hamiltonian and commutation of \(H_2\) through a product of normalized internal momenta and commutators each cost at most \(O(R)\) in oscillator norms. Indeed, \([H_{\rm bos},p]\) is linear in \(Y\) times a commutator, \([H_{\rm bos},[Y_i,Y_j]]\) is linear in \(Y\) times a momentum, and the fermion potential is linear in \(Y\). Commuting a momentum through a linear coefficient removes a factor, while a slow derivative of an analytic coefficient costs \(R^{-1}\). A commutator with \(e_f=R e(Z,n)\) likewise differentiates its bounded analytic coefficient. Thus an \(O(R^{-3/2})\) correction produces at worst an \(O(R^{-1/2})\) Hamiltonian remainder, and division by the gap gives another \(O(R^{-3/2})\) correction to the insertion. Taking a Taylor coefficient at fixed coordinates preserves these bounds because it selects a monomial in \(Y/R\) and the normalized factors. On compact data this recursion reaches any prescribed inverse power, since the nonconstant part of the fast operator is smaller than its leading gap by a positive inverse power, and \(H_2\) acts on fixed data. Only the fast operator is inverted at this stage.

Let \(J\) denote the finite insertion, taken beyond twelve inverse powers on compact data. As in the three-particle channel, \([H_3,D_\alpha]=0\) on the physical core makes every charge block diagonal to the required compact orders in these coordinates. In the excited--vacuum block, a first off-diagonal charge coefficient would be multiplied by the leading positive fast Hamiltonian. Terms involving the off-diagonal Hamiltonian have arbitrarily higher fixed-coordinate order by construction, even with the \(O(R^{1/2})\) uncompressed normal charge. Compressing \(\{D_\alpha,D_\beta\}=2\delta_{\alpha\beta}H_3\) therefore gives the mixed identities through external degree six on compact physical tests. Since they are identities of local differential expressions, they also hold distributionally on the physical slice.

On a growing shell the first correction to \(J\) is \(O(R^{-3/2})\). The fast charge costs \(O(\sqrt R)\), as does each unnormalized factor in the internal charge acting on the column or its data. Even when an internal momentum differentiates \([Y_i,Y_j]/\sqrt R\), the resulting \(Y/\sqrt R\) has the same bound. The corrected charge defect thus still has \(O(R^{-1})\) coefficients multiplying normalized factors, including the contributions from the physical density and the derivatives of the finite isometry.

We can now use the fixed-coordinate expansion and the shell bound together. A term of inverse power \(r\) at fixed \(Y,p_R\) with \(N\) coordinate factors, \(e\) internal momenta or commutators, and \(m\) center momenta has internal weight \(w=N+e/2\). The growing-shell bound gives \(r\ge1+w+m/2\). On the physical core the low off-diagonal coefficients vanish, and in the retained space we keep the terms of external degree \(j=r+m\le5\). Every remaining term has \(r+m>11/2\), since the diagonal grades are integers by the fermion and loop counting and the compact off-diagonal expansion was taken farther.

On the bare dimer at radius \(d\le L=\epsilon R\) the norm of such a term is bounded by \(C R^{-r}d^{w-9/2}\) times the indicated center derivatives. If \(w>9/2\), the largest shell dominates the dyadic sum and at the limiting power contributes the small factor \(\epsilon^{w-9/2}\). If \(w<9/2\), the inner shells dominate, where the strict gain in external degree gives decay in \(k\). That gain also absorbs the logarithm at \(w=9/2\). After one fixed reduction of the cone, the bounds remain summable over each analytic Taylor tail.

Appendix~\ref{app:incident-dimer} constructs the deformations \(R^{-i}X_i\) and bounds their norm on each internal shell in Eq.~\eqref{eq:collision-dimer-shell}. For a term acting on \(X_i\), the exponent of \(d/R\) becomes \(\alpha=w+i-9/2\). If \(\alpha>0\), the sum over \(d\le L=\epsilon R\) gains \(\epsilon^\alpha\). On the outer internal shells \(L<d\lesssim\eta R\), we can use part of the extra decay \((L/d)^{7/10}\) to retain a small factor. Indeed, for \(0<\gamma<\min(\alpha,7/10)\) the product \((d/R)^\alpha(L/d)^{7/10}\) is bounded by \(\epsilon^\gamma(d/R)^{\alpha-\gamma}\), whose dyadic sum is \(O(\epsilon^\gamma)\). For \(\alpha\le0\) the strict gain in external degree on compact internal shells suffices as for the bare dimer.

Of the center derivatives acting on the packet, at most \(i-3\) come from factors of \(R p_R\) already present in \(X_i\). A term with \(s\) such factors carries \(R^{-i+s}p_R^s\), which is of order \(k^i\) on the packet at separation \(R\asymp k^{-1}\). If a derivative hits a factor of \(R\) or its direction instead, it lowers the radial power by one. The finite expansion uses only finitely many derivatives of the smooth packet, and each new center momentum in the remainder enters as \(p_R/\sqrt R\). A center derivative on a coefficient costs an inverse radius, and a derivative on a slow cutoff is supported in the buffer where it varies. Appendix~\ref{app:incident-dimer} uses these same powers along the moving packet, where the center separation can grow beyond \(k^{-1}\).

The differentiated estimates follow from the equations for the
deformations. On a buffered shell write \(D_2u=F\), so \(H_2u=D_2F\)
locally. If \(\|u\|\lesssim a_d\) and
\(\|U_hF\|\lesssim d^{h/2-1}a_d\), each term in \(U_hD_2F\)
has at most \(h+1\) letters on \(F\). In particular its norm is
\(O(d^{h/2-1/2}a_d)\). Lemma~\ref{lem:shell-words} now gives
\(\|U_hu\|\lesssim d^{h/2}a_d\) on a smaller shell. For \(b_2\) use
\(F=0\). For successive \(X_i\), the sources have the preceding shell
bounds with one less power of \(d\), as computed below.
These estimates also extend the mixed identities from compact tests
to the reduced inverse states. The first uncut correction has shell
norm \(O(d^{-3/2})\), square-integrable Dirac derivative and vanishing
outer cutoff error. The higher corrections carry a finite radial cutoff.

\subsection{Propagation of the incident dimer}\label{app:incident-dimer}
The first three corrections \(R^{-j}C_j\), \(j=3,4,5\), in Eq.~\eqref{eq:binary-charge-orders} can drive the incident dimer out of its bound state. We cancel their perpendicular components by deforming \(b_2\) and use the charge identities below to treat the components along \(b_2\). On the finite set of rotation types generated at these orders, the reduced inverse needed for the deformations obeys
\begin{equation}
 \|\langle\rho\rangle^s D_{2,\mathrm{red}}^{-1}(1-P_b)F_0\|
       \le C_s\|\langle\rho\rangle^{1+s}F_0\|,
 \qquad 0\le s\le 11/5 ,
 \label{eq:collision-inverse}
\end{equation}
where \(P_b\) is the projection onto the dimer. In flat radial measure the least open-channel potential is \(6/\rho^2\). Completing the square against the gapped normal complement changes its exterior coefficient by \(o(1)\), so the exterior form dominates \((11/2)\rho^{-2}\) beyond a sufficiently large fixed radius. At \(s=0\) the global reduced Hardy bound gives the inverse by duality and polar decomposition. Apply the exterior bound to a capped weight \(\langle\rho\rangle^{1+s}u\) for \(D_2u=(1-P_b)F_0\). The leading commutator with \(D_2\) has norm bounded by \((1+s)/\sqrt2\) times the weighted inverse radius. Its square can be absorbed since \((16/5)^2/2<11/2\). The fixed inner cutoff uses the unweighted reduced bound of Appendix~\ref{app:ranktwo}. Removing the cap proves Eq.~\eqref{eq:collision-inverse}. Self-adjointness and interchange of the two shell cutoffs give a norm at most \(C\min(d,d')[\min(d,d')/\max(d,d')]^{11/5}\) for propagation from \(d'\) to \(d\).

\paragraph{Why the diagonal charge can be removed.}
First solve the uncut grade-three perpendicular equation for a chosen charge \(D_{2,*}\), with \(X_3=-D_{2,*,{\rm red}}^{-1}C_{*,3}b_2\). The source has shell norm \(O(d^{-5/2})\), enough for Eq.~\eqref{eq:collision-inverse} at \(s=0\). Its projection onto the singlet vanishes by the first spinor test of Appendix~\ref{app:binary-spin-test}, since the grade-three expectation still has at most one external Majorana and no center momentum. For another charge put \(E_\alpha=D_{2,\alpha}X_3+C_{\alpha,3}b_2\). All internal charges have the same square, so \(E_\alpha\) belongs to \(L^2\) and is perpendicular to the bound state. The mixed anticommutator on the corrected insertion gives weakly
\[
 D_{2,*}E_\alpha
   =D_{2,\alpha}C_{*,3}b_2+D_{2,*}C_{\alpha,3}b_2=0 .
\]
The perpendicular kernel of \(D_{2,*}\) vanishes. Thus the same \(X_3\) cancels the grade-three error for every charge.

On this corrected dimer line the charge leaking into the perpendicular space starts in grade four. Compressing the product of two charges to the line consequently loses a product of leaks only from grade eight onward. Through grades four to six the first interaction in the Hamiltonian obeys the sixteen free-center conservation equations, and has \(m+F_{\rm ext}/2\le2\) by Eq.~\eqref{eq:binary-charge-orders}. Two grade-three deformations can first enter in grade six and carry at most two external Majoranas. For the momentum-independent part these are the one-Jacobi-vector equations of Lemma~\ref{lem:clifford-wedge}, in exterior degree at most four and negative homogeneity. The coefficient therefore vanishes. Applying the same test to the curl of a linear momentum coefficient or to the strain compatibility tensor of a quadratic one gives, respectively, a gradient or a symmetrized gradient. Their decaying homogeneous primitives remove the terms by commutation with the free center Hamiltonian. The remaining charge obeys \(p_R\cdot\nabla C=0\), which for a coefficient polynomial in \(p_R\) gives a Killing tensor and hence a polynomial in position, again excluded by decay. The would-be spin generator of degree two has no invariant under \(\spin(8)\) in \(\Lambda^2{\bf16}\). The required coordinate changes are therefore spin independent. This argument removes the projected diagonal charge through grade five on the occupied internal states.

We now cut off the bare sources \(C_j b_2\) at \(\rho=\epsilon R\). For \(j=3,4,5\), the deformation \(R^{-j}X_j\) cancels their perpendicular component together with the terms from commuting \(q\) through earlier deformations. Since a new cutoff at \(\epsilon R\) would produce another boundary term, we include the inherited source on its entire support before taking the perpendicular inverse. The omitted diagonal tails contain two bound-state factors and are \(O((\epsilon R)^{j-10})\) before multiplication by \(R^{-j}\), by the bare shell bounds. We continue the inverse as far as \(\rho\sim\eta R\), where we differentiate its last cutoff once. With \(s_j=26/5-j\), summation of Eq.~\eqref{eq:collision-inverse} over the source shells gives
\begin{align}
 \|\langle\rho\rangle^{s_j}X_j\|&\le C(\epsilon R)^{7/10},\nonumber\\
 \|\mathbf1_{\rho\sim d}X_j\|
     &\le C d^{j-9/2}\min\{1,(\epsilon R/d)^{7/10}\}.
 \label{eq:collision-dimer-shell}
\end{align}
The bare source has shell norm \(O(d^{j-11/2})\), and the exponent \(1+s_j\) required for an inherited source equals \(s_{j-1}\). For \(d<\epsilon R\) the two geometric series at \(d'=d\) converge strictly, while for \(d>\epsilon R\) the first line supplies the extra decay. The buffered-shell estimate above gives the same bounds with a factor \(d^{h/2}\) for \(h\) internal momenta or commutators acting on \(X_j\). The charge construction thus asks for inverse powers only on the known rank-two orthogonal complement.

The remaining derivative of \(X_5\), and \(C_3X_3\), cost \(O(R^{-6}(\epsilon R)^{1/2})\). For example the norm of \(d^2 X_3\) on shells below \(\epsilon R\) grows as \(d^{1/2}\), whereas above that scale the extra factor in Eq.~\eqref{eq:collision-dimer-shell} makes the sum converge. A coefficient of greater internal weight uses \(\rho<\eta R\) on the excess over \(s_j\), giving \(O(\epsilon^{7/10}R^{-11/2})\) at the limiting power. The same estimate covers the last inverse cutoff. Beyond the switch of the bare sources at \(\epsilon R\), use the harmonic dimer tail in the separated coordinates. Its difference from the normalized internal wave on the joining shell has norm \(O_\epsilon(R^{-\beta})\), \(\beta>9/2\), and the derivative of the switch costs \(R^{-1}\). A wrong pair within \(\delta'R\) of coincidence removes a fraction \(O((\delta')^{9/2})\) of the smooth incident tail in norm, and its cutoff derivative costs \(O((\delta'R)^{-1})\). These bounds use the calibrated tail on fixed-ratio cones before either \(\epsilon\) or \(\delta'\) is decreased.

\paragraph{Propagation on both charge signs.}
To propagate the incident packet with the charge, separate its two signs by the free spectral projections \((1\pm q/\sqrt{h_I})/2\) on the fixed momentum band. Their angular factors lower a harmonic degree by at most one, so a packet of degree at least four retains degree at least three on either sign. At charge time \(\sigma\) the front has radius \(k^{-1}(1+|k\sigma|)\). Away from it the radial Fourier integral is nonstationary at large \(|k\sigma|\), while on an inner shell of radius \(R\) at bounded scaled time the packet carries the volume factor \((kR)^{9/2}\) and, after \(m\) derivatives, a further zero of order \((3-m)_+\). With these shell bounds the limiting terms have charge-time integral
\[
\int_{\mathbb R} k^m\big[k^{-1}(1+|k\sigma|)\big]^{-11/2+m}\,\dd\sigma=O(k^{9/2}).
\]
For \(m=0,1,2,3\), integrability at the dispersing front uses \(11/2-m>1\), while the inner shell sum converges because \(11/2-m<9/2+(3-m)_+\). The last commutator of \(X_5\) has at most three center derivatives, and each new center derivative in the analytic remainder gains \(R^{-1/2}\). At the borderline power the resulting terms have weight at most \(R^{-11/2+m_X-m_C/2}k^{m_X+m_C}\), where \(m_X\le2\) counts momenta already present in a deformation and \(m_C\) counts new derivatives. Each new derivative improves the power at the front. At bounded radius the differentiated packet still carries the factor \(k^{9/2+m_X+m_C}(kR)^{(3-m_X-m_C)_+}\), which absorbs the finitely many strictly higher compact orders. With the cutoffs first fixed, the integrated defect on the two signs, divided by \(k^{9/2}\), has upper limit bounded by \(C(\epsilon^{1/2}+(\delta')^{7/2})\). Choosing the cutoffs successively small gives \(o(k^{9/2})\).

Let \(J_{\rm in}\) denote the joined incident insertion and \(T_f(t)=J_{\rm in}e^{-\ii t h_I}f_k\). On a smooth signed band, Duhamel's formula gives a wave operator at either charge-time end intertwining \(q\) with \(D\). Its evolved wave differs from the inserted free wave by at most the integrated charge defect, hence by \(o(k^{9/2})\) uniformly in charge time. As the observation time \(\sigma\) approaches the chosen end, Duhamel's integral extends only over the remaining tail. At fixed \(k\) on a fixed band, the slowest front power \(11/2-3=5/2\) makes that tail \(O_k(|\sigma|^{-3/2})\).

We must combine the two charge signs at a single Hamiltonian endpoint. To determine which charge-time end contributes on each sign, write \(v=q/k\), \(\tau=k^2t\), and take a smooth cutoff \(\chi_\pm\) supported away from zero on the chosen signed band and equal to one on the packet. The Fourier kernel for \(e^{-\ii\tau v^2}\chi_\pm(v)\) is
\[
 K_{\tau,\pm}(s)=(2\pi)^{-1}
       \int \chi_\pm(v)e^{\ii sv-\ii\tau v^2}\,\dd v .
\]
The kernel multiplies \(e^{-\ii sv}\), with \(s=k\sigma\), and its phase is stationary at \(s=2\tau v\). As \(t\to-\infty\), the positive band therefore uses the incoming charge end and the negative band the outgoing charge end. For large \(|\tau|\) we enclose the stationary region in a slightly wider cone of the same sign, with \(|s|\asymp|\tau|\). Repeated integration by parts gives \(O_N((|s|+|\tau|)^{-N})\) off this cone, while Cauchy--Schwarz and Plancherel on the cone yield the full bound \(\int|K_{\tau,\pm}(s)|\,\dd s=O(\langle\tau\rangle^{1/2})\), also valid at bounded time by smoothness.

At fixed \(k\), the charge-error tail on the cone times the kernel norm is \(O_k(|\tau|^{-1})\). Off the cone the error tends to zero by the same integration by parts and the uniform charge bound. At the free incoming endpoint the centers separate, so the finite corrections decay and the norm of \(b_2\) outside the joining radius tends to zero. The sum of the two charge wave operators on their respective bands thus gives the incoming Hamiltonian state \(\Omega^-_{21}f_k\). At finite \(t\) we use the uniform charge error with the full kernel norm. The physical wave \(\Psi_f(t)=e^{-\ii tH_3}\Omega^-_{21}f_k\) then obeys
\begin{equation}
 \|\Psi_f(t)-T_f(t)\|
      \le o(k^{9/2})\langle k^2t\rangle^{1/2}.
 \label{eq:collision-in-time}
\end{equation}
Appendix~\ref{app:collision} uses this bound with the outgoing detector defect, which is integrable in time with the displayed weight.

\section{Pair factorization and the elastic angular law}\label{app:pairs}

By the time the soft pair in Eq.~\eqref{eq:realpairprobe} resolves the dimer, \(t\) is of order \(\epsilon^{-2}\) and the hard spectator has left every fixed ball in its own coordinate. We can therefore measure the binary amplitude by the flux through a sphere in the pair coordinate, provided we control the flux from the other two choices of pair. We then determine how the elastic amplitude depends on spin and, in the low-energy limit, on the deflection angle.

\subsection{Transverse zeros on the other trajectories}

In one fixed component of the pair spin write the angular factor as \(\hat p_i\hat p_j L_{ij}(q)\), including the hard packet in \(L\). The symmetric tensor \(L\) is smooth on its compact annulus, with \(L(q)q=0\) and \(\operatorname{tr}L(q)=0\). At fixed \(q\) the soft Fourier transform carries the angular tensor \(\hat x_i\hat x_j\), with a rescaled radial factor whose fixed-order spatial derivatives, as well as the factor itself, are uniformly bounded in time. For \(|t|>1\), stationary phase for the hard free motion gives, after removal of the quadratic phase and the factor \(|t|^{-9/2}\), the first two coefficients \(L(Y/t)\) and a constant times \(t^{-1}\Delta L(Y/t)\). The remainder is \(O(|t|^{-2})\) with rapidly decreasing bounds outside a buffered velocity support. The expansion follows directly from Fourier transformation of the free Gaussian, or by Taylor expansion of its reciprocal-time evolution on the smooth profile.

On a trajectory where either of the other pairs approaches coincidence, write \(x=\alpha Y+z\), with \(\alpha=\pm\sqrt3\) and \(z\) proportional to that pair's separation. Since \(L(Y/t)Y=0\), both factors of \(\hat x\) in the leading contraction must contribute a transverse displacement, giving \(O(|z|^2/|Y|^2)\) for \(|z|<c_0|Y|\) with small fixed \(c_0\). For the first stationary-phase correction, applying \(\Delta_q\) to \(Lq=0\) gives \((\Delta_q L)q=-2\sum_j(\partial_j L)e_j\). Since \(q^t\partial_j L=-e_j^t L\), contraction with \(q\) yields Eq.~\eqref{eq:realpair-first-spread}. At \(x=\alpha Y+z\) this correction gains a factor \(O(|z|/|Y|)\) in addition to its factor \(t^{-1}\), and \(|Y|\asymp|t|\) on the hard velocity support. A hard derivative replaces \(L\) by a momentum monomial times \(L\), preserving both identities. A soft derivative either preserves the directional zero or replaces a transverse zero by a factor \(1/|x|\). These observations give the bound \(C(1+|z|)^2\langle t\rangle^{-2}\) after the hard dispersive factor, for all fixed derivatives of the packet required by the comparison. At bounded times the scaled soft wave tends to zero locally, since a quadrupole has zero spherical mean.

Let \(h_3=-(\Delta_x+\Delta_Y)/2\). At a fixed large radius \(M\) we separate the region of three distant particles from the pair boundaries by a radial switch \(\chi_M\), zero below \(M\) and one above \(2M\). With \(\chi\) the product of the three pair switches, the current of the regular physical map \(J_3\) of Appendix~\ref{app:cartanproof} on \(f_t=e^{-\ii th_3}G_\epsilon\) is
\begin{equation}
 (H_3J_3-J_3 h_3)(\chi f_t)+J_3[h_3,\chi]f_t .
 \label{eq:pairregularcurrent}
\end{equation}
We divide the current by \(\epsilon^{9/2}\) throughout. Where the shortest root has length \(d\ge M\), Appendix~\ref{app:cartanproof} bounds the first term by \(C d^{-7}\) acting on finitely many packet derivatives at fixed hard speed, uniformly in the distance to the spectator.

Near an unintended short root the two transverse zeros leave \(\langle z\rangle^{2-7}\), whose square is integrable in the nine \(z\) coordinates. Integration over \(Y\) on the hard velocity support cancels the squared dispersive factor, leaving a norm of order \(O_M(\langle t\rangle^{-2})\). For \(|z|\ge c_0|Y|\), integrating \(d^{-14}\) from a distance comparable with \(|Y|\) instead gives \(O(\langle t\rangle^{9/2-7})\) in norm on this region. Nonstationary velocities give rapid decay, and the commutator at an unintended root is supported in a fixed shell. Dominated convergence proves that all these time integrals vanish as \(\epsilon\) tends to zero.

On the selected root put \(d=|x|\), \(\tau=\epsilon^2 t\). The rescaled soft wave and its first derivative vanish at \(x=0\) to orders two and one. Its second derivatives are bounded by \(C\epsilon^2\langle\tau\rangle^{-9/2}\), by free dispersion for the fixed annular momentum profile. For \(d\ge M\ge1\), Taylor expansion up to \(d=\epsilon^{-1}\) and the global dispersive bound beyond it consequently dominate each required derivative by \(C\epsilon^2 d^2\langle\tau\rangle^{-9/2}\). Taking the norm of the hard packet and integrating the first term of \eqref{eq:pairregularcurrent} in time, we obtain on a dyadic shell of radius \(d\), after division by \(\epsilon^{9/2}\),
\[
 C \int_{\mathbb R}\langle\tau\rangle^{-9/2}\,\dd\tau
       \; d^{\,9/2+2-7}=C' d^{-1/2}.
\]
Thus its entire exterior costs \(O(M^{-1/2})\). Only \(J_3[h_3,\chi_M(|x|)]f_t\) on the selected sphere can have a finite limit.

\subsection{The two ends of the time integral}

For each fixed \(M\) and \(\tau\ne0\) the spectator has escaped, while the soft wave in the shell, divided by \(\epsilon^{9/2+2}\), converges to its quadratic Taylor coefficient with an integrable envelope in \(\tau\). For a physical scattering state \(\Psi_t\) the outgoing decomposition at \(\tau>0\) and the incoming decomposition at \(\tau<0\) may therefore be inserted in the shell pairing. The error in the decomposition tends to zero in Hilbert norm by Ref.~\cite{QiPieces}. A smooth three-singleton packet whose relative speeds are bounded away from zero leaves this shell. A packet in a different binary channel also leaves it, as one sees by first restricting the internal state to a bounded set and then removing that restriction. In the selected binary channel the spectator moves freely, while an internal state of energy \(\lambda\) contributes the phase \(e^{-\ii\lambda\tau/\epsilon^2}\).

To justify this channel decomposition in the flux, hold the selected shell fixed while the other two roots diverge. The two long root frequencies have the form \(c|Y|+O_M(1)\) on this shell, with the same positive \(c\). After oscillator dilation their Gaussian widths and filled fermion projections differ from the binary outer vacuum by \(O_M(|Y|^{-1})\) on a smooth angular patch. In the finite normal expansion any excitation of a long root introduces a denominator at least of order \(|Y|\), while the oscillator matrix elements remaining in the numerator are bounded at fixed \(M\) by the root-triangle and Gauss estimates in Appendix~\ref{app:cartanproof}. If the long-root energy acts at the following order it restores at most that single power, and another inverse gap is required for an excited final oscillator.

Thus the outer excited component vanishes, including after the fixed number of slow derivatives used by the current. At each finite order the other coefficients are finite oscillator contractions, derivatives of normalized root directions and inverse sums of positive root frequencies. After outer oscillator dilation they have limits on this shell along \(Y=t v\) with \(v\) in a compact hard cap. The two long lengths there have common leading magnitude, and the short length stays between \(M\) and \(2M\), so each inverse frequency sum either tends to its short-root value or gains an inverse long length. Finite-order coordinate changes can be taken by integrating the decaying closed coefficient on paths that first separate the short pair, as in Appendix~\ref{app:cartanproof}. Dominated convergence gives the corresponding limits for these primitives. Hard derivatives act at leading order by multiplication by the spectator momentum. Thus at fixed \(M\) the only rapid oscillation left in the shell pairing is \(e^{-\ii\lambda\tau/\epsilon^2}\), whose coefficient converges in \(L^1(\dd\tau)\). For each nonzero \(\lambda\) the Riemann--Lebesgue lemma removes the contribution. We return below to the possibility that such eigenvalues accumulate at zero.

For the zero-energy state the overlap reduces at leading order to the isolated dimer on \(|x|\asymp M\), where its norm is \(O(M^{-9/2})\). Acting on the quadratic polynomial, the shell current has norm \(O(M^{9/2})\) because a first derivative of the cutoff times a first derivative of the polynomial is \(O(1)\), as is a second derivative of the cutoff times the polynomial. Every decaying correction to the common vacuum or to the leading dimer tail consequently costs \(o_M(1)\) in the pairing.

We can now compute the coefficient on each half-line from the isolated pair. For any free quadratic harmonic with the scaled radial profile, its overlap at time zero with the switched tail, divided by \(\epsilon^{9/2}\), tends to its pairing with the Fourier coefficient \(-2g_3Q\). Changing the inner switch on a fixed ball costs \(O_M(\epsilon^2)\). At either time infinity the overlap tends to zero by absolute continuity of the free motion. Differentiating the overlap in time gives the cutoff current and a regular defect costing \(O(M^{-1/2})\). Hence the positive and negative half-line currents have opposite signs, with the positive one pairing the outgoing binary packet against \(2g_3Q\). The angular integral in Eq.~\eqref{eq:realpairprobe} gives exactly \(b_G\).

On the full labeled cover the stabilizer of the selected unordered pair is \(S_2\), and the pair's internal wave already has unit norm on its even two-particle cover. The three-singleton packet is the sum over the three elements of \(S_3/S_2\) with coefficient \(1/\sqrt3\), including their unitary spin actions. The binary channel is induced from the same stabilizer and has the same coefficient because its three assignments are asymptotically orthogonal at large spectator separation, each having the norm of the isolated dimer times that of the spectator packet. In the current pairing only matching assignments survive. The identical contributions therefore carry a total factor \(3(1/\sqrt3)^2=1\).

The normalized half-line functionals on \(\Psi_0\) have a common bound in \(\epsilon\) at one large fixed radius \(M_0\). The regular defect has the integrable majorants just derived. On this fixed shell the differentiated cutoff applied to the rescaled degree-two wave has norm at most \(C(M_0)\epsilon^2\langle\epsilon^2 t\rangle^{-9/2}\), whose time integral is independent of \(\epsilon\). At another fixed \(M\) their difference is the time-zero overlap with \(J_3(\chi-\chi_{M_0,\mathrm{all}})G_\epsilon\), since both identifications have the same free endpoint. On each changed root shell one has \(|x|\le C(M+M_0+|Y|)\), and the time-zero hard packet is Schwartz. The quadrupole zero makes this difference \(O_{M,M_0}(\epsilon^2)\) after normalization. The resulting uniform bound on the limiting upper operator norm lets us start with finitely many smooth channel data, take the soft limit and then send \(M\) to infinity. Removing the finite approximation last allows for positive internal eigenvalues accumulating at zero. Subtracting the two time ends proves Proposition~\ref{prop:realsplit}.

Summing over orthogonal transverse receivers also bounds the spin-inclusive probability. Apply Bessel's inequality to finite orthonormal families of radial and hard profiles before taking the limit, then exhaust the unit soft momentum ball. For a binary entrance \(a\) and a hard aperture \(U\) disjoint from its support the result is
\begin{equation}
 \liminf_{\epsilon\downarrow0}\frac{P_A(|p|<\epsilon,q\in U)}{\epsilon^9}
 \ \ge\ \frac{\sqrt{2}}{2673\pi}\,
       \|\mathbf1_U T_{BB}a\|^2 .
 \label{eq:pair-inclusive-transverse}
\end{equation}
The coefficient is \(4g_3^2(70/99)\mathrm{Vol}(B^9)/(2\pi)^9\). At fixed nonzero hard energy the three soft-pair assignments are disjoint in this physical bin.

\subsection{Two soft pairs at the same resolution}\label{app:simultaneous-pairs}

When the two pair widths decrease together, the incoming state itself varies as we take the limit in Eq.~\eqref{eq:realpairrow}. We therefore need norm convergence of the integrated shell currents to evaluate their mutual overlap. There is also a direct overlap between the three-singleton comparisons, where the decisive condition is the nonzero momentum transfer to every possible spectator.

\paragraph{Time averages of the physical current.}
Put \(J_M=J_3\chi\) with the three masks of Eq.~\eqref{eq:pairregularcurrent}, and \(j_G(t)=e^{\ii tH_3}J_M e^{-\ii th_3}G_\epsilon\). On each half-axis integrate \(\epsilon^{-9/2}\dot j_G(t)\,\dd t\) over a fixed interval of \(\tau=\epsilon^2t\). Contributions from an unintended short root vanish in integrated norm. The integrated regular defect on the selected root costs \(O(M^{-1/2})\). After the selected shell current is written in \(\dd\tau\), each term on that shell takes the form, up to an error vanishing in \(L^1(\dd\tau;\mathcal H_3)\) at fixed \(M\),
\[
 e^{\ii tH_3}\mathcal J_0\bigl(F_\tau\otimes e^{-\ii th_Y}g_0\bigr).
\]
Here \(\mathcal J_0\) is the bounded principal insertion of the binary outer vacuum. The Gaussian comparison on the fixed shell gives the \(L^1\) bound needed to approximate the coefficients by finite sums of products in the hard momentum and the inner variables. In each product the hard packet \(g_0\) stays supported in the original cap.

For compact smooth internal data \(u\) we use a corrected insertion \(\mathcal J_c\) satisfying
\begin{equation}
 \|(H_3\mathcal J_c-\mathcal J_c(H_2+h_Y))
           (u\otimes e^{-\ii th_Y}g_0)\|\longrightarrow0
       \qquad (|t|\to\infty).
 \label{eq:compact-pair-primitive}
\end{equation}
The correction \(\mathcal J_c-\mathcal J_0\) tends to zero in norm on \(u\) and \(H_2u\), also with a fixed derivative of the smooth hard packet. On bounded internal configurations and \(|Y|=R\to\infty\), the transverse oscillator has gap \(\gtrsim R\). In the frozen quadratic form the vacuum energy has no constant correction from a term linear in the internal matrices because their color trace vanishes. The next Taylor term in this energy is \(O_u(R^{-1})\). Differentiating the normalized outer vacuum on the compact set costs \(O_u(R^{-1})\), and the cubic terms in the normal coordinates cost \(O_u(R^{-1/2})\) on fixed oscillator moments. A bounded remaining off-diagonal term is canceled by its negative complementary oscillator inverse, of order \(R^{-1}\). The same inverse-gap estimate applies to \(H_2u\) and to derivatives of the annular hard packet, while commuting the internal Hamiltonian through the correction differentiates only smooth compact data or the bounded oscillator coefficients. These orders follow by expanding the frozen metric, fermion mass, half-density and nonquadratic terms in the binary chart of Ref.~\cite[App.~A.1--A.3]{QiPieces}. Together with the rapid decay of the free hard wave outside its velocity cone, they give Eq.~\eqref{eq:compact-pair-primitive} for fixed compact internal data.

On an interval where \(F_\tau=H_2u\), replace \(\mathcal J_0\) by \(\mathcal J_c\) on \(H_2u\). Equation~\eqref{eq:compact-pair-primitive} then expresses the integrand as \(1/\ii\) times the \(t\)-derivative of \(e^{\ii tH_3}\mathcal J_c(u\otimes e^{-\ii th_Y}g_0)\), up to a norm error tending to zero. Its primitive is bounded, so integrating in \(\dd\tau\) costs \(O(\epsilon^2)\) at the endpoints. Since the range of \(H_2\) on its core is dense in \((\ker H_2)^\perp\), we can approximate \(F_\tau\) in \(L^1\) by step functions with values in that range and the span of \(b_2\). Boundedness of the principal insertion controls the approximation. Only the \(b_2\) component survives the average, and the defining binary wave operator gives norm convergence to the outgoing or incoming binary wave with the shell coefficient calculated above. On a finite interval its limiting coefficient as \(M\to\infty\) exists because the quadratic jet against the homogeneous tail makes the shell integral scale independent. Its hard support stays in the original cap throughout this limit. On the entire positive and negative half-axes the integrals tend to \(+\Omega_B^+ b_G\) and \(-\Omega_B^- b_G\), respectively.

For use with two integrals one may keep a single radius \(M_0\) throughout. The difference of interval currents at \(M\) and \(M_0\) consists of boundary terms \(e^{\ii tH_3}(J_M-J_{M_0})e^{-\ii th_3}G_\epsilon\). After normalization the selected changed shell gives \(O_{M,M_0}(\epsilon^2)\). The other changed shells have the \(O_{M,M_0}(\langle t\rangle^{-2})\) transverse envelope and vanish on every bounded time interval. Thus the limiting interval vectors at \(M_0\) are approximated in norm to \(O(M^{-1/2})+o_M(1)\) by the binary vectors just evaluated. At the fixed radius the selected currents have a common integrable envelope in \(\tau\), and the unwanted short-root currents disappear in total variation.

\paragraph{The hard transfer in the direct term.}
Use \(j_H(t)\) for the incoming comparison built in the same way at width \(\delta\). The endpoint identity is
\begin{align}
 \langle G_\epsilon,T_{AA}H_\delta\rangle
 &=\int_{\mathbb R}\langle\dot j_G(t),j_H(t)\rangle\,\dd t
   -\int_{s<t}\langle\dot j_G(t),\dot j_H(s)\rangle\,\dd s\,\dd t .
 \label{eq:simul-time-order}
\end{align}
The second integral comes from substituting \(j_H(-\infty)=j_H(t)-\int_{-\infty}^t\dot j_H(s)\,\dd s\). The common incoming wave operator is isometric and supplies the identity subtraction at the lower endpoint.

In the first term of Eq.~\eqref{eq:simul-time-order}, time integration imposes the free energy delta. The spatial kernel that multiplies it is the Fourier transform of the finite, vacuum-contracted comparison \( (H_3J_{M_0}-J_{M_0}h_3)^\dagger J_{M_0}\), up to a common factor of \(\ii\). Let \(K\) denote the transfer. On each shortest-root cone the hard transfer component \(|K_{Y_j}|\) is bounded below, because it is proportional to the change in momentum of singleton \(j\).

With the short root held fixed and \(R=|Y_j|\) large, a long length is \(R\) times a smooth positive function of \(x_j/R,\widehat Y_j\). A denominator containing a long excitation frequency is inverted after factoring out \(R\), whereas denominators containing only the short frequency are constant under this differentiation. Each \(Y_j\)-derivative of the finite contracted coefficient consequently saves a power of \(R\) against its initial polynomial growth. The same estimate holds for the normal metric and cutoffs after oscillator dilation, by differentiation of the bounded normalized inverse and Gaussian moment bounds. For a primitive of a decaying coefficient one can integrate along a ray separating both the short and long roots by distances at least \(c_0(d+s)\) and \(c_0(R+s)\). Differentiation under this integral gives the same gain. Where the root lengths are comparable, the same bounds follow from homogeneity and persist under a smooth partition into cones.

Because \(|K_{Y_j}|\) is bounded below, we can integrate by parts in its direction until the spatial kernel is absolutely integrable, even after multiplication by a fixed number of coordinate powers. The direct Fourier kernel is therefore smooth on the transfer supports, including at zero soft momenta. Integrating the energy delta in a hard radial variable is regular there. After dividing by \((\epsilon\delta)^{9/2}\), the limiting kernel is independent of both soft directions, and the quadrupole angular integrals vanish.

In the double integral the order condition becomes \(\tau_G>(\epsilon/\delta)^2\tau_H\). Since the fixed-radius product envelope is integrable and the limiting diagonal has measure zero, we may approximate the ordered domain by finite unions of rectangles. On each rectangle both time integrals converge separately in physical norm. Same-sign intervals occupy disjoint hard caps in the range of a single binary wave operator and have zero overlap. The surviving positive--negative pair of intervals gives \(\langle\Omega_B^+b_G,\Omega_B^-b_H\rangle\) because the minus sign in Eq.~\eqref{eq:simul-time-order} cancels the negative half-axis orientation. Since the disjoint binary caps also remove the elastic identity, the surviving overlap gives Eq.~\eqref{eq:simultaneous-six} at fixed hard energy.

\subsection{Spin transport in the elastic channel}\label{app:elastic-spin}

Factor out the center of mass, let \(Q_\alpha\) be a self-adjoint physical supercharge, and use \(J_0\) for the bounded principal insertion of the binary channel. In that channel the separated charge is \(Q_{2,\alpha}+d_\alpha\), where \(Q_{2,\alpha}b_2=0\) and \(d_\alpha=(\gamma_i)_{\alpha\beta}q_i\theta_\beta\) at Jacobi momentum \(q\). For a smooth compact internal vector \(u\) and a smooth hard packet \(f_t=\exp(-\ii t h_Y)f\) in an annulus away from \(q=0\),
\begin{equation}
 \|(Q_\alpha J_0-J_0(Q_{2,\alpha}+d_\alpha))(u\otimes f_t)\|
          \longrightarrow0\qquad (|t|\to\infty).
 \label{eq:elastic-asymptotic-charge}
\end{equation}
Freeze the compact internal matrices at size \(M\) and let \(R\) be the distance between cluster centers. The transverse boson coordinate has size \(R^{-1/2}\) in the binary vacuum, and the leading transverse charge of size \(R^{1/2}\) annihilates the vacuum for zero internal background. Turning on the background changes that vacuum by \(O_M(R^{-1})\) in fixed oscillator norms. A commutator of one internal and one outer matrix therefore costs \(O_M(R^{-1/2})\). Two outer coordinates or a derivative of the normalized vacuum cost \(O_M(R^{-1})\). The eliminated longitudinal momentum has an inverse orbit length \(O(R^{-1})\) multiplying at most one fast derivative of size \(O(R^{1/2})\) times a bounded internal coordinate. These estimates follow from the normalized physical slice and frozen metric in Ref.~\cite[App.~A.1--A.2]{QiPieces}, also after one derivative on the smooth hard envelope. Outside the hard velocity cone the freely propagated packet and its derivatives decay faster than any inverse time on bounded \(R\). Together these bounds give Eq.~\eqref{eq:elastic-asymptotic-charge} on fixed compact internal data.

To pass from compact data to the bound dimer, we approximate \(b_2\) by smooth compact physical vectors \(u\) in the graph norm of \(Q_{2,\alpha}\). Radial cutoff followed by local smoothing gives such an approximation because the commutator with the cutoff is a bounded first derivative of the cutoff. For any \(\psi\in\mathcal D(Q_\alpha)\) test the binary wave-operator limit against \(Q_\alpha\psi\). Replacing \(b_2\) by \(u\) in that pairing costs at most \(C\|Q_\alpha\psi\|\|b_2-u\|\). Move the charge onto the compact insertion, apply Eq.~\eqref{eq:elastic-asymptotic-charge} and take \(|t|\to\infty\). The internal charge term costs at most \(C\|\psi\|\|Q_{2,\alpha}u\|\), and replacing \(u\) by \(b_2\) in the remaining term costs \(C\|\psi\|\|d_\alpha f\|\|u-b_2\|\). The same argument applies at both endpoints. Self-adjointness now gives \(Q_\alpha\Omega_B^\pm f=\Omega_B^\pm d_\alpha f\). On a compact positive energy band the energy-normalized charges are bounded. Hence the elastic block and its identity subtraction intertwine all sixteen normalized charges, even in the presence of other open channels.

An orthogonal change of real Clifford generators by \(\gamma(n)\) has determinant one and a spin lift \(U(n)\), smooth on the sphere since \(S^8\) is simply connected. Choose the convention \(d_\alpha/|q|=U(n)\theta_\alpha U(n)^\dagger\). In this frame \(U^\dagger T_{BB} U\) intertwines the fixed Clifford generators. Irreducibility of their 256-dimensional complex module makes the elastic operator the identity on relative spin times an operator on orbital waves. The total center spin is separately conserved. The conclusion holds for bounded operators acting on packets, including when the hard amplitude has only a distributional kernel.

At \(c=n'\cdot n_0=\cos\theta\), \(\gamma(n')\gamma(n_0)\) has eight rotation planes of angle \(\theta\), with possible orientation signs. The common angle follows from the identity \(\gamma(n')\gamma(n_0)+\gamma(n_0)\gamma(n')=2cI\). Each plane contributes the sum of its two eigenphases to the ordinary trace, giving \(\cos^8(\theta/2)\) for the normalized trace of the lift continued from \(n'=n_0\). With chirality inserted, the difference of eigenphases enters in each plane and the trace becomes \(\sin^8(\theta/2)\) times a phase whose orientation sign stays constant by continuity on \(0<\theta<\pi\). Pairing the transported entangled state with \(e\) or \(e_\Gamma\) takes precisely these two traces. The bounds in Section~\ref{sec:elastic-spin} follow because the ratio in Eq.~\eqref{eq:elastic-spin-ratio} is the average of \(\tan^{16}(\theta/2)\) with weight \(w_+^2|g|^2\), supported at \(59^\circ\le\theta\le61^\circ\).

\subsection{Elastic scattering at two hard deflections}\label{app:elastic-angular}

By Appendix~\ref{app:elastic-spin}, the spin dependence on each positive energy sphere is \(U(n')U(n)^\dagger\). Rotational covariance then makes its scalar coefficient \(G_k(c)\) a distribution in \(c=n'\cdot n\). We test this coefficient on a smooth radial band dilated by \(k\) towards zero. Write \(\kappa\) for the physical magnitude of the dimer momentum, so the Jacobi momentum has length \(|q|=\sqrt{3/2}\,\kappa\). In the Jacobi plane-wave measure the common amplitude unit is \(\kappa^2G_*\), with \(G_*=-2^{3/2}\pi^4/\sqrt3\). When paired with the normalized packets, an amplitude of degree two contributes at order \(k^9\), since the two packet dilations give \(k^{-9}\), the momentum measures \(k^{18}\), and the energy delta \(k^{-2}\).

The two assignments of constituents contribute differently to the spin traces. Write \(V_{\rm dir}\) for the spin-completed quartic force from the two outer roots with both constituents moving at the dimer velocity, and \(V_{\rm ex}\) for the exchange in which the singleton joins the outgoing dimer. We take one trace with fermion parity inserted and the other against \(|z^2\rangle\langle\bar z^2|\), where \(z\) is a complex null vector with \(z\cdot\bar z=1\). This second test changes the angular weight of a graviton by four units. In these two measurements the current of a single interaction gives the leading amplitude, with error
\begin{equation}
 \left\langle {\cal D}_k g,\,
  \operatorname{tr}_{j}\!\left[T_{BB}-T(V_{\rm dir}+V_{\rm ex})\right]
   {\cal D}_k f\right\rangle=o(k^9),
 \qquad j=\mathrm{parity},\,z^2 .
 \label{eq:pair-spin-remainder}
\end{equation}
Here \(T(V)\) includes the common on-shell energy delta and scattering phase, \({\cal D}_k\) dilates the hard momentum, and \(f,g\) are smooth packets with orbital degrees at least four in the fixed spin frame. The estimates below use a fixed finite number of smooth packet seminorms, enough to pass from individual harmonics to smooth caps.

\subsubsection{The first interaction and its remainder}\label{app:elastic-first}

To resolve an order-\(k^9\) matrix element we need the error from repeated interactions to be \(o(k^9)\). The same current bound used for the incident dimer in Appendix~\ref{app:incident-dimer} controls both the incident and outgoing elastic packets. Let \(J\) be the same physical comparison at the entrance and exit and let \(D^2=H_3\), \(q^2=h_B\). On a fixed sign of \(q\) put \(j_f(\sigma)=e^{\ii\sigma D}J e^{-\ii\sigma q} f_k\). For smooth packets of orbital degrees at least four the bound reads
\[
 \limsup_{k\downarrow0} k^{-9/2}\int\|\dot j_f(\sigma)\|\,\dd\sigma
 \ \le C_f(\epsilon^{1/2}+\delta^{7/2})
\]
at fixed smaller cone aperture \(\eta\), where \(\epsilon R\) is the source cutoff and \(\delta R\) the radius excluded around a different pair. Constants may depend on \(\eta\) where the cutoffs meet. The double Duhamel identity used in Eq.~\eqref{eq:simul-time-order} bounds the ordered double integral by the product of the two current norms. Sending \(\epsilon\to0\) at fixed \(\delta,\eta\) and then \(\delta\to0\) makes its coefficient at \(k^9\) vanish. This bound includes propagation through all physical channels.

The remaining single current can be expressed as a weak matrix element of \(J^\dagger(DJ-Jq)\). On the shell \(q^2=E\) put \(a=\sqrt E\) and \(P^\pm=(1\pm q/a)/2\). The two charge-time orientations for Hamiltonian scattering have opposite signs. Their energy-delta Jacobian therefore changes a charge insertion \(B\) into
\[
 2a(P_f^+ B P_i^+-P_f^- B P_i^-)=q_f B+Bq_i .
\]
Using the derivative of the bra instead of the ket changes the expression by a free commutator with \(J^\dagger J\), whose pairing vanishes between equal charge eigenvalues. Recombining the two signs adds at most one external Majorana. We can now discard many terms by their Clifford degree. The parity trace sees only degree sixteen, while the transition from graviton weight \(-2\) to \(+2\) needs at least eight Majoranas, each of which can raise the weight by at most \(1/2\).

For the single current the local normal expansion is needed through total external degree ten, including its differentiated remainder. A bare coefficient with \(m\) center momenta and \(F\) uncontracted Majoranas has internal shell loss
\[
 N+e/2\le j+\tfrac12-\tfrac32 F-3m-\tfrac32e .
\]
The deformations \(X_i\), \(i=3,4,5\), have at most \(i-2\) external Majoranas. At order four the only bare term with three external Majoranas carries no internal variables and is removed by the perpendicular projection. Commuting the free charge through the preceding correction adds at most one external Majorana. If a single bare coefficient occurs with one deformation at total order at most ten, the respective maximal external counts are \(5+1,3+2,3+3\) for \((j,i)=(7,3),(6,4),(5,5)\). With two deformations the internal kinetic charge gives at most six external Majoranas. A free external charge consumes one further order, leaving at most six including that charge. A bare coefficient between two deformations requires \(j\ge3\) and \(j+i+i'\le10\), so also obeys this count.

The outer oscillator carries its physical Gram normalization. The corrected dimer vector approaches unit norm at both endpoints. Each \(X_i\) is orthogonal to \(b_2\) before the final cutoff, whose omitted diagonal overlap is \(O_\eta(R^{-9})\) after multiplication by \(R^{-i}\). The first uncut quadratic norm correction is \(O(R^{-6})\) from \(X_3\), whose contribution to the commutator with the center charge is beyond the required \(o(k^{9/2})\) integrated error. The possible skew part of the single insertion is accounted for by the free Gram commutator above. All these insertions vanish in the two traces after sign recombination.

The first bare coefficient that can survive the extreme-weight test after sign recombination occurs at \(j=10\) and contains seven external Majoranas. Its weight permits one normal loop with no internal fields or center derivatives. The two identical contributions, one from each outer root in the common normalized frame, are the spin-completed direct forces for constituents moving at equal velocities. On a commuting background the eight-fermion part of each rooted force is the polarized one-loop interaction of Refs.~\cite{PSW,SZ}. A free commutator has zero on-shell pairing and a contact of on-shell degree two vanishes on the chosen harmonics.

For terms of higher fixed-coordinate order we must still control the growth of the internal coordinate \(d\) relative to the cluster separation \(R\). Write \(r\) for the inverse power of \(R\) at fixed internal data, \(w=N+e/2\) for the internal weight and \(m_C\) for the count of new center momenta on the bare coefficient. The estimate in Appendix~\ref{app:binary-charge} gives \(r\ge1+w+m_C/2\). Setting \(i=0\) for \(b_2\), a representative term between deformations \(R^{-i}X_i\) and \(R^{-j}X_j\) has the shell bound
\[
 C R^{-r-i-j} d^{a}(Rk)^{m_X}k^{m_C},
 \qquad a=w+i+j-9,\qquad d<\eta R ,
\]
where \(m_X\le4\) counts center momenta already included in the deformations. The shell estimate is \(O(d^{i-9/2})\) on \(X_i\), and applying \(D_2\) to \(X_i\) costs \(O(d^{i-11/2})\) by its defining equation. A free charge or center derivative between two deformations can give one further momentum, with one more inverse power of \(R\) when that momentum is written \(R p_R\).

When \(a>0\), the dyadic sum is dominated by \(d=\eta R\). At \(R\sim k^{-1}\) the resulting bound is \(C\eta^a k^{10+3m_C/2}\). Every positive \(a\) is at least \(1/2\), and the Taylor majorant is summable on a single fixed larger cone, with a bound independent of the smaller aperture. When \(a\le0\), the shell sum is bounded or logarithmic, and the strict fixed-coordinate order \(r+i+j+m_C>10\) gives \(o(k^{10})\). Charge time integration costs \(k^{-1}\). On outer shells the new center momenta improve the inverse power of \(R\), while the momenta already in the deformations leave integrable decay.

On inner shells each packet, even after a charge-sign projection, has orbital degree at least three. After \(m_1,m_2\) center derivatives their product shell exponent is at least \(9+(3-m_1)_++(3-m_2)_+\), and multiplying by \(k^{m_1+m_2}\) bounds the compact endpoint by \(O(k^{14})\) in the integrated pairing. These inner and outer power bounds justify using the stated \(R\sim k^{-1}\) estimates at the borderline order. Derivatives of a joining cutoff on a deformation retain \((\epsilon R/d)^{7/10}\) and disappear by taking \(\epsilon\to0\) first. The physical density and slow Clifford transport on a fixed joining shell have their common separated limits before \(\eta\) is decreased.

For two distinct pair assignments the external Clifford degree need not be small. On the common support \(d\ge c\delta R\) for either pair, a deformation gains \(O((\epsilon/\delta)^{7/10})\) at fixed \(\delta,\eta\). On separated cones the regular interaction acting between the two extended tails has more powers of \(R^{-1}\) than the free charge. The remaining crossed current is therefore the free Dirac current of a dimer tail. In the variables of the selected pair the homogeneous extension is the traceless Hessian of the Newton kernel. The odd normal in the differentiated cutoff removes the constant Taylor term of the opposing smooth wave. The linear term has a finite pairing with the shell current, independent of the radius in the limit, and all higher terms vanish with \(\delta\). The spectator derivative of a cutoff at \(\delta R\) has no enhancement by \(\delta^{-1}\), and its zeroth angular moment vanishes against the quadrupole. These statements also follow by differentiating the homogeneous distribution.

Write \(B_i,B_f\) for the extended tail on the two assignments and \(D_X\) for the free three-singleton charge at the momenta fixed by the spectators. Integrating by parts at the final short-pair boundary gives \(q_f B_f^\dagger B_i-B_f^\dagger D_X B_i\). With \(d_j=D_X B_j-B_j q_j\), its two-sign recombination is exactly
\[
 B_f^\dagger(E-D_X^2)B_i+d_f^\dagger d_i .
\]
The inverse Fourier transform of the internal charge on the punctured harmonic tail vanishes off the pair coincidence. Its homogeneous degree \(-10\) makes its extension a first derivative of the delta function in nine dimensions. Each \(d_j\) is therefore linear in momentum, so \(d_f^\dagger d_i\) has degree two and vanishes in the high orbital tests. The surviving term gives one constituent exchange with the physical symmetrization and momentum Jacobian.

The packet estimates used for this identification involve finitely many derivatives of fixed annular envelopes. Integral Taylor remainders, free nonstationary-phase estimates and the fixed internal types generated by \(X_3,X_4,X_5\) give bounds in the same finite seminorms for both signs. These bounds give continuity on smooth packets and at most polynomial growth in the degree of a normalized harmonic. Since the harmonic coefficients of a smooth packet decay faster than any power, we can recover its matrix element on separated caps from the angular moments below.

\subsubsection{Reconstructing the angular dependence}
With the sign fixed at antipodal directions, the normalized parity character from Appendix~\ref{app:elastic-spin} is \((1-c)^4/16\). The direct quartic has at most eight external fermions and hence zero parity trace on the sixteen-generator module. For the exchanged contribution put \(h=5/4+c\), \(a=1+5c/4\). In physical momenta the two internal relative momenta are proportional to \(n'+n/2\) and \(n+n'/2\). They have squared length \(h\) and scalar product \(a\), and the off-shell energy difference is \(-\kappa^2 h\). Each amputated bound-state tail supplies \(2g_3 Q\) times its inverse propagator. Of the two inverse propagators from amputation, one cancels the intermediate propagator. The exchange amplitude therefore contains the product of the tails times the remaining energy difference.

For the normalization the off-diagonal Jacobi entry \(\sqrt3/2\) gives the momentum Jacobian \((2/\sqrt3)^9\), and each incoming pair assignment has two possible different outgoing assignments. The eight internal and eight external fermion oscillators transform pairwise by the same real Jacobi rotation \(R\) with \(R_{11}=R_{22}=-1/2\), \(\det R=1\). In a single internal mode the signed trace over its external partner is \(\mathrm{diag}(1-R_{22},R_{11}-\det R)=(3/2)(-1)^F\). The dimer tensor has even fermion parity. Including the factor \(1/256\) for a normalized spin trace, the signed exchange in units \(\kappa^2G_*\) is therefore
\[
 X_{\rm p}=\frac{81}{16}\frac{a^2-h^2/9}{h},\qquad
 \frac{(1-c)^4}{16}K(c)-X_{\rm p}
   =-\frac{9}{64}\bigl(23+48c+c^2\bigr).
\]
The second expression is invisible to the high orbital tests of \eqref{eq:pair-spin-remainder}.

For the graviton spin component put \(u=z\cdot n,\ v=z\cdot n'\), \(b=u^2+v^2-2cuv\). The charge frame acts on the graviton by two vector reflections, and squaring their \(z,z\) contraction gives \(b^2/64\) in the normalized trace. Coupling the eight-fermion part of the direct interaction to this polarization gives an eighth power of the external spin projection \(\sqrt3/2\). It cancels the factor \((3/4)^4\) relating the fourth power of the relative speed to the forward scalar normalization. One can evaluate the remaining matrix element from the spin interaction in Ref.~\cite[App.~E, Eqs.~(81)--(83)]{SZ}. About the transfer axis the graviton decomposes into a scalar, a transverse vector and a transverse traceless tensor under \(\spin(8)\). On these sectors the sum of squared rotation generators mixing the axis with its orthogonal complement has eigenvalues \(-18,-11,-2\), the differences of the quadratic rotation Casimirs. Projecting \(z\otimes z\) onto these three sectors and contracting without complex conjugation gives weights \(9/8,-2,7/8\) in units of \((z\cdot\widehat{n'-n})^4\). The transverse vector has \(z_\perp^2=-(z\cdot\widehat{n'-n})^2\), so extracting the transverse trace gives the scalar weight and the two mixed components give the vector weight. Weighting the squared eigenvalues by these three projections gives \(126\) in the same units, hence the transfer numerator \((v-u)^4\) in the last term of the cited interaction.

In the exchanged trace the four occupied raising pairs replace four of the ordinary one-mode trace factors \(1/2\) by \(3/2\). Contracting the two tail polarizations with their respective momenta gives
\[
 D_8=\frac{(v-u)^4}{64(1-c)},\qquad
 X_8=\frac{(v+u/2)^2(u+v/2)^2}{16h},\qquad
 \frac{b^2}{64}K(c)-D_8-X_8=-\frac{9u^2v^2}{64}.
\]
The last term has degree two in each angular variable, so it also disappears in \eqref{eq:pair-spin-remainder}.

To recover the kernel on separated caps, including its low orbital moments, write \(\Delta_k\) for the difference of the rescaled zonal kernel from \(K\), with the common radial and amplitude factors removed. Set \(\Lambda_k=(1-c)^4\Delta_k\) and \(w(c)=(1-c^2)^3\), the spherical weight in nine dimensions. The parity trace tests \(\Lambda_k\) against all Gegenbauer polynomials \(C_m^{7/2}(c)\) with \(m\ge4\). To determine the moments it misses, we use the second spin trace. Fix a reference axis \(n_0\) perpendicular to \(z\), and pair the outgoing variable with the harmonic \((\bar z\cdot n')^4 C_m^{15/2}(n_0\cdot n')\) of degree \(m+4\). In the incident variable the result has degrees from \(m\) to \(m+8\). Under simultaneous rotations this projection is the contraction of a degree-\(m+4\) harmonic with the rank-four tensor \(z^{\otimes4}\). Evaluation at \(n_0\) is consequently pairing with the sum of the spherical reproducing kernels for those finitely many degrees. For \(m\ge4\) these are smooth tests of Eq.~\eqref{eq:pair-spin-remainder}. At \(n=n_0\) one has \(u=0\) and \(b=v^2\). Averaging the eight transverse components of \(n'\) supplies \((1-c^2)^4\), and the resulting tests against \(\Lambda_k\) are \((1+c)^4 C_m^{15/2}(c)\) in weight \(w\).

The parity measurement leaves four low moments. A functional that annihilates all its Gegenbauer tests is integration against \(w(c)P(c)\) with \(\deg P\le3\). The second measurement on just the four outgoing degrees \(m+4\), \(m=4,\ldots,7\), distinguishes all four coefficients of \(P\). In the monomial basis its matrix and determinant are
\[
 M_{mj}=\int_{-1}^1 (1-c^2)^3(1+c)^4\,c^j C_m^{15/2}(c)\,\dd c,\qquad
 \det M=\frac{2^{40}}{22914760869},\quad 0\le j\le3 .
\]
The determinant follows by expanding the generating function \((1-2ct+t^2)^{-15/2}\) through \(t^7\) and integrating each even monomial \(c^{2s}\) to \(2/(2s+1)\). Since parity already fixes all higher moments appearing in these four tests, the nonzero determinant determines the remaining four. The bound by finitely many packet seminorms in Eq.~\eqref{eq:pair-spin-remainder} extends the reconstruction from finite sums of harmonics to smooth packets. On separated caps we can divide by \((1-c)^4\) to recover the angular law of Proposition~\ref{prop:hard-deflections}. For nonnegative scalar envelopes the monotonicity used in Eq.~\eqref{eq:pairsangularbounds} follows by writing the denominator as \(5-c-4c^2\), whose derivative is negative throughout the two angular intervals.

\section{Finite-angle breakup and its detectors}\label{app:collision}

\subsection{The force on the escaping tail}

The incident comparison of Appendix~\ref{app:incident-dimer} controls the dimer up to the region where its constituents separate, and Appendix~\ref{app:binary-common} identifies the physical vacuum and density there. For a breakup amplitude of order \(k^{27/2}\), we must pair the error in that comparison with the outgoing wave. We first estimate this pairing for incident orbital degree at least four and outgoing orbital degree at least \(L\) in each pair. Equation~\eqref{eq:torus-identity} then gives Theorem~\ref{th:finite-angle} for the spherical receiver.

Let \(J_F\) insert the three-singleton wave in the physical Hilbert space, switching it off smoothly at a bounded value of the shortest pair separation, and let \(h_F\) be the free channel Hamiltonian. The first term of \(B_F=H_3J_F-J_Fh_F\) is the sum of the spin-completed two-singleton forces by Appendix~\ref{app:cartanproof}. On a dyadic shell of shortest radius \(d\), its coefficients with \(m\) momentum derivatives have order \(d^{-s}\), where \(s\ge7\) and \(s+m=11\). For \(R_t=k^{-1}(1+|k^2t|)\) and \(d\le R_t\), Lemma~\ref{lem:free-shell} gives the shell norm after those derivatives as at most
\begin{equation}
       C k^m(d/R_t)^{9/2+(L-m)_+}.
 \label{eq:collision-out-shell}
\end{equation}
On each region of the partition by shortest pair we apply the lemma in that pair's nine coordinates, keep the other coordinate as spectator, and bound the inverse power of the radius by \(d^{-s}\). For \(L>s+m-9/2\) the inner shell sum converges, while the rapid spatial decay of the packet controls the region beyond \(R_t\). Combining them gives \(O(k^{11}(1+|k^2t|)^{-s})\). Raising \(L\) suppresses the finite remainder and the derivatives of the switch on bounded shells to the required order. Integrating on the time scale \(k^{-2}\) yields
\begin{equation}
 \int_{\mathbb R}\langle k^2t\rangle^{1/2}
       \|B_F e^{-\ii t h_F}g_k\|\,\dd t=O(k^9).
 \label{eq:collision-out-defect}
\end{equation}

Write \(\Psi_f(t)=e^{-\ii tH_3}\Omega^-_{21}f_k\), with the normalized dimer implicit in the channel notation, and let \(T_f(t)\) be the comparison from Appendix~\ref{app:incident-dimer}. The overlap of \(\Psi_f\) with the freely evolving three-singleton detector tends to zero in the past by orthogonality of the incoming channels and to the scattering amplitude in the future. Integrating its time derivative therefore gives
\[
 \langle g_k,S_{111,21}f_k\rangle
   =-\ii\int_{\mathbb R}
       \langle B_F e^{-\ii t h_F}g_k,\Psi_f(t)\rangle\,\dd t .
\]
The factor \(\langle k^2t\rangle^{1/2}\) in Eq.~\eqref{eq:collision-in-time} is exactly the weight in Eq.~\eqref{eq:collision-out-defect}. Replacing \(\Psi_f\) by \(T_f\) thus costs \(o(k^{27/2})\) after the entrance cutoffs are removed in the order specified there.

In the resulting integral we can isolate the harmonic tail by shrinking the region of small scaled pair separation. On a regular configuration whose shortest separation is \(d\), the original dimer is at least this large, and the corresponding norm of its wave is bounded by \(C d^{-9/2}\). Together with Eq.~\eqref{eq:collision-out-shell} this bounds the bare contribution from \(d<\epsilon R_t\) by \(C\epsilon^{L-11}k^{27/2}\) after the time integral. For each of the deformations \(R^{-j}X_j\), \(j=3,4,5\), use Eq.~\eqref{eq:collision-dimer-shell}. In its binary cone the internal pair is the shortest. With \(Y=kR\) and \(u=kd\), the bound at fixed nonzero scaled center has the dyadic sum
\[
 C_Y\sum_{0<u\lesssim |Y|}^{\rm dyadic}
 u^{j+L-11}\min\{1,(\epsilon |Y|/u)^{7/10}\}.
\]
At fixed \(Y\ne0\) dominated convergence makes this sum tend to zero with \(\epsilon\). Near \(Y=0\) the external factor \(R^{-j}\) costs at most \(C d^{-j}\), leaving the summable power \(u^{L-11}\). The incident packet gives its additional volume factor near zero and rapid decay beyond its propagation radius. At large times the shell sum retains the integrable envelope in Eq.~\eqref{eq:collision-out-defect}. On the remaining regular shells the two vacuum insertions and their physical densities agree to leading order by Appendix~\ref{app:binary-common}, and the dimer remainder has strictly faster decay than its tail. We are left with the pair force acting on the harmonic dimer and the freely propagating singleton.

\subsection{The two propagators and their normalization}\label{app:two-propagators}

To identify the packet coefficient in Eq.~\eqref{eq:collision-E}, we compare the pair force on the escaping tail with the poles of the Einstein tree that survive the angular projection. Consider first the assignment in which the constituent with momentum \(b\) keeps its momentum from the split and the projectile emerges with momentum \(c\). With \(w=P-2b\), \(z=P+c\) and full-cover plane waves \(e^{\ii p x}\), the Jacobi momentum on the dimer line is \(w/\sqrt2\) and its energy deficit is \(-|w|^2/4\). The unamputated dimer factor is therefore \(-2g_3Q(\widehat w)\) in the prescribed phase. The mean relative velocity of the struck pair is \(P+a\). The transform of its scalar quartic force is \(-2\pi^4|P+a|^4/|z|^2\), with the coefficient fixed by \(7|S^8|(15/16)=2\pi^4\), and the polarized terms come from the same single-root interaction~\cite[Eqs.~(10)--(11)]{PSW}.

Changing from the incident Jacobi center coordinate to the physical separation between projectile and struck constituent supplies a factor \((2/3)^{9/2}\). The spin indices transform with the orthogonal Jacobi coordinates. The force within the incident pair leaves the projectile momentum unchanged and hence misses the chosen supports. We sum the six ordered assignments in which the projectile strikes a constituent, with \(1/\sqrt3\) from the normalized entrance superposition of pair labels and the equal-daughter factor already included in \(g_3\).

To identify what part of the Einstein tree this integral measures, fix the external plus momenta and use local covariant vertices. Each term at five points has at most two disjoint pair propagators and a transverse numerator of degree at most six. A contraction of two external momenta has degree two, of a momentum and a physical polarization vector degree one, and of two polarization vectors degree zero. At fixed spectator momentum and energy, the invariant of an outgoing pair is independent of the direction of that pair. A mixed invariant, involving one incident and one outgoing particle, depends only on the momentum of that outgoing particle at fixed input. A term with one pole, or one with a pole in an outgoing pair and an allowed disjoint pole, therefore has bounded polynomial dependence in some complementary pair direction. Projection to degree at least \(L\) in every pair annihilates these terms and the contact terms. The only surviving double poles attach distinct incident particles to distinct outgoing particles.

For the assignment above these divisors are \(w^2=0\) and \(z^2=0\) on the complex energy shell. Their common residue is the finite-rank splitting cubic~\cite[Sec.~3.4]{HM} times the zero-plus-transfer pole of two-singleton graviton scattering~\cite{PSW}. The latter has the normalization of the four-point interaction, since the line of zero longitudinal momentum is internal. The dimer and force calculated above have this same joint residue.

Agreement on the common cut fixes the answer on the measured modes. To see this, write the energy equation as \(w^2/2+2z^2-(3P+w)\cdot z=0\). With \(h=3P+w\), the cut ideal is \((w^2,z^2,h\cdot z)\). The cut is the product of the irreducible \(w\)-cone with the variety of pairs \((z,h)\) satisfying \(z^2=h\cdot z=0\). Over the punctured null cone in \(z\) these pairs form a hyperplane bundle, whose closure also contains every \((0,h)\) because each \(h\) admits a nonzero null direction perpendicular to it. The resulting cut is irreducible of codimension three. As a complete intersection it has no embedded components, and smoothness at a generic point then makes its ideal reduced. The difference of the polynomial numerators can consequently be written as a sum of multiples of the energy equation and the two denominators. Homogeneity permits coefficients of degree no greater than that of the original numerator. On shell, division by \(w^2z^2\) therefore leaves at most single poles and polynomial terms in the difference. The angular projection annihilates each of them. Thus the residue comparison between the computed force and the Einstein tree fixes the measured coefficient in Eq.~\eqref{eq:collision-E} for packets at real momenta.

\subsection{Independence of two spherical detectors}\label{app:two-detectors}

For the two detectors of Section~\ref{sec:phase-control}, we need to prescribe both amplitudes by varying the same incident wave at fixed polarizations. We first distinguish the amplitudes at the centers of the detectors, where the two momentum triangles lie in planes with a common tilt axis \(e\). At \(|P|=1\) complete \(e\) to an orthonormal triple \(n,d,e\) and write the other unit vector in each plane as \(A_\sigma=Cn+\sigma S d\), where \(\sigma=\pm1\), \(C=\cos(\theta/2)\), \(S=\sin(\theta/2)\) and \(\sin\theta=9/(8\sqrt2)\), \(0<\theta<\pi/2\). The three outgoing momenta at the center of arm \(\sigma\) are
\[
 b_j^\sigma=(\cos\varphi_j A_\sigma+\sin\varphi_j e)/\sqrt2,
 \qquad(\varphi_a,\varphi_b,\varphi_c)=(0,2\pi/3,4\pi/3).
\]
They sum to zero and have total energy \(3/4\), the energy of the incident dimer and singleton. Taking the central incident direction \(S n+C d\) makes the minus arm perpendicular and tilts the plus arm by \(\theta\). Both arms must admit the same angular momentum selection on the incident wave. To construct three rotation planes with this property, choose five orthonormal vectors \(U,V,W_a,W_b,W_c\) among the remaining six spatial directions and set
\[
 v_i=\sqrt{2/3}\,[-\sin\varphi_i\,n+\cos\varphi_i(Ce+S U)]+V/\sqrt3,
 \qquad V_i=\mathrm{span}(v_i,W_i).
\]
The identity \(v_i\cdot v_j=(2/3)\cos(\varphi_i-\varphi_j)+1/3\) makes the three \(v_i\) orthonormal. Their contractions \(v_i\cdot b_j^\sigma=(C/\sqrt3)\sin(\varphi_j-\varphi_i)\) show why the same planes work for both arms. Rotation in \(V_i\) fixes its designated spectator but rotates the other two outgoing momenta.

Let \(K_\sigma(P)\) denote the polarized tree at the central triangle. All poles stay uniformly separated from real incident directions nearby because each outgoing momentum has magnitude \(1/\sqrt2\), different from the exceptional values \(1/2\) and 1 for the two mixed poles. To distinguish the two analytic functions of the incident direction, put \(w_0=(W_a+W_b+W_c)/\sqrt3\) and take
\[
 P_\sigma=\sqrt{3/2}\,e+t(-\sigma S n+C d)+\ii\sqrt{1/2+t^2}\,w_0 ,
\]
where the real parameter \(t\) is small and nonzero. In the bilinear complex Euclidean product \(P_\sigma^2=1\) and its dot products with the three outgoing momenta in the same arm are \(0,3/4,-3/4\). Precisely the two invariants \(u=(P_\sigma-2b_b^\sigma)^2\) and \(v=(P_\sigma+b_c^\sigma)^2\) vanish. Their gradients on the incident sphere are independent since \(\det{\rm Gram}(P_\sigma,b_b^\sigma,b_c^\sigma)=-3/32\). On the other arm \(H=P_\sigma\cdot b_a^{-\sigma}=-\sigma t\sin\theta/\sqrt2\) and its corresponding two invariants are \(2H,-H\), both nonzero. Its remaining invariants stay nonzero by continuity at small \(t\). The second tree is therefore regular at this cut.

We test both residues with the same polarizations. In all-outgoing order (incident dimer, incident singleton, final gravitons \(a,b,c\)), the five transverse graviton tensors are the squares of
\[
       (u_0,u_0,s_0,\bar u_0,\bar u_0),\qquad
       u_0=(U+\ii V)/\sqrt2,\quad s_0=(w_0+\ii U)/\sqrt2 .
\]
Each vector is null in the complex bilinear product and has unit Hermitian norm. Its light-front representative at each external leg has zero plus component and the minus component fixed by transversality. On the cut the terminal cubic vector currents are \(j_A=k_1-k_4,\ j_B=k_2-k_5\), since the terminal polarization vectors are perpendicular to all momenta and \(u_0\cdot\bar u_0=1\). The gravity currents are their tensor squares. For \(Q_A=k_1+k_4,\ Q_B=k_2+k_5\), the central cubic vector is
\[
 W=(j_A\cdot j_B)(Q_A-Q_B)
       +2(j_A\cdot Q_B)j_B-2(j_B\cdot Q_A)j_A .
\]
In the metric with \(k^2=|\boldsymbol k|^2-2k^+k^-\), the plus components are \((-2,-1,1,1,1)\) and the transverse momenta are \((-P,P,b_a^\sigma,b_b^\sigma,b_c^\sigma)\). Substitution gives \(W=-3k_1+3k_2-9k_4+9k_5\) up to the common sign convention for the cubic. Its transverse representative modulo \(k_3\) is \(6P-9b_b^\sigma+9b_c^\sigma-3b_a^\sigma\). Consequently the central contraction with the third tensor is \((W\cdot s_0)^2=-18(1/2+t^2)\). The nonzero contraction distinguishes this pole from the analytic terms in the other arm.

Let \(Z_i\) generate incident rotations in \(V_i\), and put
\[
 M=L+10,\qquad \mathcal D=\prod_{i=a,b,c}\prod_{m=-M}^{M}(Z_i-\ii m).
\]
The factors commute, so \(\mathcal D^\dagger\) applied to a compactly supported bump removes all its circle weights \(|m_i|\le M\) while preserving its support, as required in Section~\ref{sec:collision}. We must still check that this selection preserves the distinction between the two residues. Since rotations in \(V_b\) and \(V_c\) fix their respective spectators, \(Z_bu=Z_cv=0\) identically. The three derivatives \(Z_au,Z_cu,Z_bv\) are nonzero there because \(P_\sigma\cdot W_i\ne0\) and \(v_i\) has nonzero dot product with each of the other two outgoing momenta. In \(\mathcal D K_\sigma\) the highest pole order in \(u\) puts every \(Z_a,Z_c\) derivative on \(u^{-1}\). At that order the highest pole order in \(v\) puts every \(Z_b\) derivative on \(v^{-1}\). Its coefficient is the nonzero double residue times the displayed nonzero derivatives and factorials. The other arm is regular at this point. Repeating the argument at its own cut proves that \(\mathcal D K_+\) and \(\mathcal D K_-\) are independent. Since the real unit sphere is a uniqueness set for its complexification, the independence holds on any real open incident cap.

For receivers of positive width we use spherical caps on the scaled outgoing energy sphere as in Eq.~\eqref{eq:spherical-receiver}, with a common radial bump overlapping a fixed nonnegative incident radial bump. These caps preserve the spectator rotation invariances, so the same angular selection applies. Integration of Eq.~\eqref{eq:collision-E} over all variables except the incident direction now gives one function \(R_j(\hat P)\) for each arm. The denominators stay uniformly separated from zero on the real integration domain, so after division by the integral of the normalized angular bump, \(R_j\) and the derivatives entering \(\mathcal D\) converge to their central values as the cap shrinks, up to a common nonzero radial factor from homogeneity. The independence proved at the two centers thus persists at sufficiently small fixed width. To prescribe the two amplitudes, take \(\chi\ge0\) supported in the incident cap and positive on a smaller open set. With angular measure \(\dd\Omega\) absorbed into the rows \(R_j\), put
\[
 h_j=\mathcal D\overline{R_j},\qquad
 F_j^{\rm ang}=\mathcal D^\dagger(\chi h_j),\qquad
 G_{ij}=\int_{S^8}\chi\,\overline{h_i}h_j\,\dd\Omega .
\]
By integration by parts, \(G_{ij}\) is the amplitude on arm \(i\) for the incident angular wave \(F_j^{\rm ang}\). Since the Gram matrix is positive definite, the coefficients solving \(Gc=t'\) give the prescribed amplitudes \(t'\) on the wave \(\sum_j c_jF_j^{\rm ang}\) times the radial bump. Applying this construction with \(t'=(1,1)\) and \((1,-1)\) on disjoint subcaps gives Eq.~\eqref{eq:incident-phase}, including its normalization. The choice fixes the norm of each beam and hence the common coefficient in Eq.~\eqref{eq:collision-fringes}.

\paragraph{Varying shape and orientation.}
To vary the shape and orientation of the triangle with the beam fixed, we choose the rotation planes so that all three spectator constraints allow the same displacements. Embed the momenta \(j_0\) of a planar equilateral triangle in the nine transverse dimensions as \(j=(j_0,j_0,j_0)/\sqrt3\), and take \(V_i\) perpendicular to \(i_0\) in its own three-dimensional block. Displacements of \(b,c\) in \(W_\perp=(V_a+V_b+V_c)^\perp\) then preserve the spectator constraints, including that on \(a=-b-c\). The projections of \(b,c\) into \(W_\perp\) have coordinate ratios \((-1/2,1,-1/2)\) and \((-1/2,-1/2,1)\), so we can choose a unit incident direction \(e_0\) in this three-dimensional space outside their span. With \(e_0\) fixed, the independence of these three vectors makes the five differentials of \(b^2,c^2,b\cdot c,e_0\cdot b,e_0\cdot c\) independent under the allowed displacements. At fixed total energy we can therefore vary two energy shares and two relative tilts independently.

It remains to check that these variations are around a nonzero signal. Take \(P=(p_0,p_0,p_0)/\sqrt3\) with \(p_0=\sqrt{3/2}\,e_y+\ii e_z/\sqrt2\), where the planar angles of the three outgoing momenta are \(0,2\pi/3,4\pi/3\). The two dot products are again \(3/4,-3/4\). The required three derivatives are nonzero since rotations about the three distinct spectator axes rotate both complementary momenta. The central polarization tensor has a nonzero component by the same cubic contraction after orthogonal change of transverse frame on the complex cut. By analyticity the differentiated row has a nonzero pairing with some bump in any prescribed open real incident cap. Once we choose that bump and a sufficiently small fixed receiver width, continuity in the center preserves the nonzero coefficient throughout a neighborhood for the same incident beam. Throughout this variation the centers obey the six scalar spectator conditions in Eq.~\eqref{eq:spherical-receiver}.

\subsection{A lower bound for an inclusive angular counter}\label{app:inclusive}

For the inclusive counter in Corollary~\ref{cor:inclusive}, it suffices to find one mode of nonzero amplitude in each aperture. We first construct a mode in each member of a countable basis, allowing the incident test to vary. Only then do we choose a single incident wave that excites them all.

To produce a test with the required pair degrees \emph{inside} a prescribed aperture, rotate \(x_i\) in the plane \(V_i\) at fixed \(y_i\), with generator \(Y_i\). The three generators commute because their spatial rotation matrices have orthogonal supports, even though their pair coordinates are different. The adjoint of \(D_F=\prod_i\prod_{m=-(L-1)}^{L-1}(Y_i-\ii m)\) applied to a smooth labeled bump stays in the same window and removes all forbidden pair degrees. An incoming circle generator \(Y_0\) gives \(D_I=\prod_{m=-3}^{3}(Y_0-\ii m)\) in the incident variable. Both differential operators preserve the energy shell. By integrating by parts we may therefore look for a nonzero derivative of the known tree inside the prescribed aperture.

A pole at one complex momentum configuration suffices to show that \(D_FD_I\mathcal T_{\rm E}\) is a nonzero rational function for a fixed spin component. We take \(P=(1,0,0)\), \(b=(3/4,\ii/4,0)\) and \(c=(-3/4,-5\ii/4,\sqrt{3/2})\) and embed these three-vectors by \(v\mapsto(v,v,v)/\sqrt3\). For \(V_a\) we use the \(13\)-plane of the first block and for \(V_b,V_c\) the \(12\)-planes of the other two blocks, with \(Y_0\) generating a rotation in the first \(12\)-plane. The Gram matrix of \(P,b,c\) agrees with that at the equilateral cut (determinant \(-3/32\)), and the cut has the same graviton residue as above up to a complex orthogonal change of frame. Thus some fixed component in a physical transverse product basis has a nonzero contraction there. With \(u=(P-2b)^2,\ v=(P+c)^2\), orient the generators so that
\[
 (Y_a u,Y_b v,Y_c u,Y_0u)=(1/\sqrt6,\ii/2,\ii/2,-\ii/3).
\]
Here \(Y_bu=Y_cv=0\) identically. The highest joint pole survives for the same reason as for the two explicit arms. The real energy shell \(|X|^2=|y|^2\) is a nonsingular real hypersurface away from zero and is Zariski dense in its irreducible complex quadric. The differentiated rational function consequently has a nonzero value in every open product of incident and outgoing windows on that shell, even after excluding the exceptional magnitudes of the outgoing momenta, which form a set with empty interior.

Fix a closed angular ball \(B\) with nonempty interior inside the desired incident cap and a common incident radial factor positive on the interior of the measured band. Each member \(U_j\) of a countable basis of noncollinear output windows contains a smaller patch where all three momentum magnitudes avoid both exceptional values at that energy. On this patch the tree is smooth for every incident direction, and somewhere in its product with the interior of \(B\) the differentiated kernel is nonzero. We localize nonnegative incident and outgoing bumps near such a point, where either the real or the imaginary part has a strict sign. Homogeneity preserves that sign under radial smearing. After integration by parts the output, acted on by \(D_F^\dagger\), thus defines a nonzero tree functional on incident waves \(D_I^\dagger u\), \(u\in C^\infty_B(S^8)\). Projecting the output onto the symmetric channel and permuting its fixed spin along with its momenta preserves the pairing with the physical outgoing amplitude.

Each resulting complex linear functional is continuous on the Fr\'echet space \(C^\infty_B(S^8)\). Their kernels are proper closed subspaces, so by Baire's theorem one \(u\) lies outside all of them. With this same \(u\) we form the normalized incident wave \(f\) from \(D_I^\dagger u\), the radial factor and the fixed polarization. For every \(U\), one of the unit output tests \(g_j\) is supported inside \(U\), so Eq.~\eqref{eq:controlled-collision} for the projected packets and Cauchy--Schwarz give Eq.~\eqref{eq:all-aperture} with \(c_U(f)=|\mathcal A_{\rm E}(g_j,f)|^2\). The lower bound is pointwise in the choice of aperture.

\subsection{What the angular measurements leave open}\label{app:ambiguity}

The coherent measurements in Section~\ref{sec:phase-control} project the amplitude onto selected orbital harmonics. To see what those data and the ordinary pole residues say about a beam containing lower harmonics, consider a family of rational amplitudes that agrees on both. For the three choices of outgoing spectator \(i\) let \(x_i,y_i\) be the two Jacobi momenta, with \(s=|x_i|^2+|y_i|^2\). In a fixed transverse spin frame denote the ten two-leg mass invariants by \(s_{ab}\). A scalar deformation of a five-graviton tree \(M\) is
\begin{equation}
 M_\lambda=M(1+\lambda F),\qquad
 F=\frac13\prod_{a<b}s_{ab}\sum_{i=1}^3
 \frac{1}{[s^2+|x_i|^4+|y_i|^4]^5}.
 \label{eq:ambiguity}
\end{equation}
The dimensionless multiplier \(F\) is symmetric under permutations of the three outgoing gravitons and preserves the linear polarization identities. In the continuation to complex momenta, squared lengths denote bilinear contractions.

At generic points of each ordinary pole the ten factors cancel its propagator in the added term. For fixed \(y_i,|x_i|\), four of the ten invariants are independent of the pair direction and each of the other six is at most linear in \(x_i\). A two-derivative tree diagram with \(j\le2\) propagators has numerator of transverse degree at most \(2+2j\) in a fixed light-front frame. The degree bound counts the two derivatives at each vertex and uses the fixed longitudinal components in its polarization contractions. After cancellation the numerator has pair angular degree at most twelve, while the denominator in summand \(i\) is constant in that pair direction. Thus, for graviton polarizations, every wave of degree at least thirteen in all three pairs gives identical matrix elements for \(M_\lambda\) and \(M\).

Now take two unfiltered receivers for which \(F\) has distinct nonzero values at the centers, and choose fixed polarizations with nonzero tree values at both. The factor \(1+\lambda F\) can be set to zero at either center while it remains nonzero at the other. With smooth nonnegative angular envelopes, narrow the common incident cap and both receiver caps together, keeping the same nonzero radial overlap at each center. Dividing each coherent integral by the corresponding positive packet weight gives the central amplitude in the zero-width limit. The two choices then give opposite orderings already at sufficiently small positive widths. For example, when the outgoing momenta form an equilateral triangle, the product of invariants depends on the orientation of the triangle relative to the incident ray, although all three denominators in \eqref{eq:ambiguity} are equal.

Even a prescribed finite order of real soft-pair data leaves this freedom. In summand \(i\) multiply by \([1-(1-v_i)^n]^m\), where
\[
 v_i=\frac{(|y_i|^2-s)^2(|y_i|^2-s/4)^2}
              {(s^2+|x_i|^4+|y_i|^4)^2}.
\]
At a real pair boundary \(|x_j|/\sqrt{s}=u\to0\), the equal-mass Jacobi rotation gives \(|y_j|^2/s=1-u^2\) and \(|y_{i\ne j}|^2/s=1/4+O(u)\). The regular addition vanishes to order at least \(2m\) in \(u\). On compact apertures around the equilateral configuration, \(v_i\) stays strictly between zero and one, so the multiplier tends uniformly to one as \(n\to\infty\) at fixed \(m\).

The amplitudes in Eq.~\eqref{eq:ambiguity} give different narrow-packet orderings despite agreement of the ordinary residues, the measured harmonics and any prescribed finite number of real soft derivatives. They have additional poles at complex momenta, so a stronger analyticity condition derived from the physical Hamiltonian could exclude them.

\end{document}